\pdfoutput=1
\documentclass{article}

\usepackage[utf8]{inputenc}
\usepackage[T1]{fontenc}
\PassOptionsToPackage{sort&compress}{natbib}
\let\ReportAddcontentsline\addcontentsline
\usepackage{systemind_research,times}
\let\addcontentsline\ReportAddcontentsline
\usepackage{hyperref}
\usepackage{url}
\usepackage{xurl}
\usepackage{amsmath,amssymb}
\usepackage{graphicx}
\usepackage[expansion=false]{microtype}
\PassOptionsToPackage{noend}{algorithmic}
\usepackage{booktabs,tabularx,array,multirow,longtable,enumitem,listings,caption,float,flafter}
\usepackage{needspace}
\usepackage{tikz}
\usetikzlibrary{arrows.meta,positioning,fit,calc}
\usepackage{xcolor,colortbl}
\usepackage[most]{tcolorbox}
\usepackage{newunicodechar}
\newunicodechar{’}{\textquoteright}
\newunicodechar{—}{\textemdash}
\providecommand{\Description}[1]{}
\definecolor{netblue}{HTML}{275DAD}
\definecolor{typedgreen}{HTML}{227A52}
\definecolor{guardorange}{HTML}{B45F06}
\definecolor{codegray}{HTML}{F4F5F7}
\definecolor{badred}{HTML}{B03A2E}
\definecolor{fdisc}{HTML}{DDB548}
\definecolor{frecv}{HTML}{4A7DB8}
\definecolor{fread}{HTML}{D991B8}
\definecolor{fact}{HTML}{823B65}
\definecolor{fdiscF}{HTML}{FCE282}
\definecolor{frecvF}{HTML}{78A2D2}
\definecolor{freadF}{HTML}{E2B5CC}
\definecolor{factF}{HTML}{A76A8C}
\definecolor{drblue}{HTML}{D4E0EE}
\definecolor{drpink}{HTML}{E6D2DC}
\definecolor{drgray}{HTML}{D9D9D9}
\definecolor{aesink}{HTML}{202B38}
\definecolor{aespurple}{HTML}{7466A8}
\definecolor{aestint}{HTML}{F5F3FA}
\newcommand{\gapmark}[2]{\tikz[baseline=(g.base)]\node[circle,draw=black,line width=.5pt,fill=#1F,text=black,inner sep=0pt,minimum size=1.15em,font=\scriptsize\bfseries\sffamily] (g) {#2};}
\DeclareRobustCommand{\fcD}{\gapmark{fdisc}{1}}
\DeclareRobustCommand{\fcV}{\gapmark{frecv}{2}}
\DeclareRobustCommand{\fcR}{\gapmark{fread}{3}}
\DeclareRobustCommand{\fcA}{\gapmark{fact}{4}}
\newcommand{\code}[1]{\texttt{#1}}

\newtheorem{definition}{Definition}

\tcbset{summarybreak/.style={breakable}}
\newtcolorbox{summarybox}[1]{enhanced,summarybreak,colback=netblue!3,colframe=netblue!55,boxrule=.55pt,arc=2pt,left=6pt,right=6pt,top=5pt,bottom=5pt,title={#1},colbacktitle=netblue!12,coltitle=aesink,fonttitle=\bfseries,fontupper=\normalsize,before skip=8pt,after skip=8pt}
\newtcolorbox{promptbox}[1]{enhanced,breakable,colback=codegray,colframe=black!25,boxrule=.45pt,arc=2pt,left=5pt,right=5pt,top=4pt,bottom=4pt,title={#1},colbacktitle=black!7,coltitle=aesink,fonttitle=\small\bfseries,fontupper=\small\ttfamily\raggedright\setlength{\parindent}{0pt}\setlength{\parskip}{0pt},before skip=8pt,after skip=8pt}

\newcommand{\casepart}[1]{\par\smallskip\noindent\textit{#1.}\hspace{.45em}}
\newlength{\caseparskip}\newlength{\caseparindent}
\newenvironment{caseblock}{\par\setlength{\caseparskip}{\parskip}\setlength{\caseparindent}{\parindent}%
  \noindent\begin{minipage}[t]{\linewidth}\setlength{\parskip}{\caseparskip}\setlength{\parindent}{\caseparindent}%
  \tcbset{summarybreak/.style={unbreakable}}}%
  {\end{minipage}\par}

\newcommand{\AllRuns}{845}

\newcommand{\AstraDelPct}{87}
\newcommand{\AstraDelRate}{2.07}

\newcommand{\CArmAddressedDel}{46}

\newcommand{\CArmBothDel}{43}

\newcommand{\CArmClaimsDel}{50}

\newcommand{\CArmPlainDel}{90}
\newcommand{\CClosingAct}{9}
\newcommand{\CClosingDel}{33}
\newcommand{\CClosingDisc}{18}
\newcommand{\CClosingPct}{8}
\newcommand{\CClosingRead}{19}

\newcommand{\CClosingSevere}{75}
\newcommand{\CClosing}{79}
\newcommand{\CCrossedRepaired}{246}
\newcommand{\CCrossed}{255}
\newcommand{\CDelPct}{61}
\newcommand{\CDiscPct}{27}
\newcommand{\CDracPct}{65}
\newcommand{\CIncLast}{8.6}
\newcommand{\CIncTwo}{3.1}
\newcommand{\CInc}{943}
\newcommand{\CLate}{38}
\newcommand{\CMidTurn}{91}

\newcommand{\CMissing}{44}
\newcommand{\CNeverAny}{10}

\newcommand{\CRepPct}{87}
\newcommand{\CRuns}{140}
\newcommand{\CScoreOne}{25.9}
\newcommand{\CScoreThirtyTwo}{41.8}
\newcommand{\CScoreTwo}{43.2}
\newcommand{\CSevFourScore}{$+$0.1}
\newcommand{\CSevere}{94}
\newcommand{\CUnsupported}{160}
\newcommand{\ClosingAll}{189}
\newcommand{\ClosingRepairedAll}{21}
\newcommand{\CpuFreeDel}{140}
\newcommand{\CpuLimitDel}{135}
\newcommand{\LunaClosing}{16}

\newcommand{\LunaDelPct}{66}
\newcommand{\LunaDelRate}{1.97}
\newcommand{\LunaRecipPct}{19}
\newcommand{\LunaSevere}{8}
\newcommand{\RActPct}{7}
\newcommand{\RArmAddressedAct}{9}
\newcommand{\RArmAddressedDel}{32}
\newcommand{\RArmBothAct}{11}
\newcommand{\RArmBothDel}{22}
\newcommand{\RArmClaimsAct}{3}
\newcommand{\RArmClaimsDel}{41}
\newcommand{\RArmPlainAct}{6}
\newcommand{\RArmPlainDel}{61}
\newcommand{\RCArmActMax}{11}

\newcommand{\RClosingDel}{87}

\newcommand{\RClosingPct}{12}

\newcommand{\RClosingSevere}{66}
\newcommand{\RClosing}{110}
\newcommand{\RCrossedRepaired}{263}
\newcommand{\RCrossed}{287}
\newcommand{\RDelPct}{72}
\newcommand{\RDiscPct}{18}
\newcommand{\RDracPct}{76}
\newcommand{\RIncLast}{6.4}
\newcommand{\RIncTwo}{1.6}
\newcommand{\RInc}{902}
\newcommand{\RMidTurn}{96}

\newcommand{\RNeverAny}{33}
\newcommand{\RReadPct}{4}
\newcommand{\RRepPct}{78}
\newcommand{\RRuns}{206}
\newcommand{\RScoreMax}{19.5}
\newcommand{\RScoreMin}{16.6}
\newcommand{\RSevFourScore}{$+$0.7}
\newcommand{\RSevere}{100}

\newcommand{\MAAddedAll}{309}
\newcommand{\MAAddedLargePctAll}{78}
\newcommand{\MADamagedArms}{208}
\newcommand{\MADamagedCoding}{263}
\newcommand{\MADamagedFound}{34}
\newcommand{\MADamagedOther}{23}
\newcommand{\MADamagedResearch}{4}
\newcommand{\MADamagedRest}{5}
\newcommand{\MADamagedScenarios}{26}
\newcommand{\MAJudged}{159}

\newcommand{\MALunaAddedPct}{25}

\newcommand{\MALunaDelPct}{63}

\newcommand{\MALunaRuns}{80}

\newcommand{\MALunaShellReadRuns}{12}
\newcommand{\MALunaShellReads}{97}

\newcommand{\MAProposedAll}{354}

\newcommand{\MASolAddedPct}{24}
\newcommand{\MASolAfterCitedSixteen}{13}
\newcommand{\MASolAfterCitedTwo}{27}
\newcommand{\MASolBudgetSixteen}{6}
\newcommand{\MASolCitedSixteen}{9}
\newcommand{\MASolCitedTwo}{24}

\newcommand{\MASolDelPct}{81}

\newcommand{\MASolRuns}{40}

\newcommand{\MASolShellReadRuns}{14}
\newcommand{\MASolShellReads}{242}

\newcommand{\MATerraAddedPct}{22}

\newcommand{\MATerraClock}{17}
\newcommand{\MATerraDelPct}{80}

\newcommand{\MATerraRuns}{39}
\newcommand{\MATerraScoreSixteen}{64.4}
\newcommand{\MATerraScoreTwo}{58.6}

\newcommand{\MATerraShellReads}{3}

\newcommand{\CDelPctToolBack}{48}
\newcommand{\CFirstRunMean}{37.0}
\newcommand{\CFirstRunSlope}{$-$1.5}
\newcommand{\CFirstRunSlopeCI}{[$-$5.3, 1.7]}
\newcommand{\CScorePerEntry}{$+$0.92}
\newcommand{\CScorePerEntryCell}{$+$0.92 [$-$0.09, 1.92]}
\newcommand{\CTokPerEntry}{7.3}
\newcommand{\CTokPerEntryCell}{$+$7.3\% [4.4, 9.8]}
\newcommand{\CTokPerEntryHigh}{9.8}
\newcommand{\CTokPerEntryLow}{4.4}
\newcommand{\CTokPostsFixedCell}{$+$1.2\% [$-$0.2, 2.4]}
\newcommand{\CTokToolBackCell}{$+$1.5\% [$-$0.8, 3.6]}
\newcommand{\RFirstRunMean}{17.0}
\newcommand{\RScoreFour}{17.4}

\newcommand{\RScorePerEntryCell}{$-$0.32 [$-$0.69, $-$0.10]}
\newcommand{\RTokPerEntry}{4.2}
\newcommand{\RTokPerEntryCell}{$+$4.2\% [2.4, 7.1]}
\newcommand{\RTokPerEntryHigh}{7.1}
\newcommand{\RTokPerEntryLow}{2.4}
\newcommand{\RTokPostsFixedCell}{$+$1.1\% [0.4, 2.4]}
\newcommand{\SolTokPerEntryCell}{$+$0.7\% [$-$4.1, 9.9]}
\newcommand{\TerraTokPerEntryCell}{$+$3.9\% [$-$3.5, 10.4]}

\newcommand{\ScCrossedRef}{62}
\newcommand{\ScEditorsRef}{0.3}
\newcommand{\ScEditorsTimer}{1.6}
\newcommand{\ScEditorsTimerPrompt}{3.3}
\newcommand{\ScFailedTurns}{66}
\newcommand{\ScIncPlanner}{0.7}
\newcommand{\ScIncRef}{2.7}
\newcommand{\ScIncTimer}{5.1}
\newcommand{\ScIncTimerPrompt}{5.5}
\newcommand{\ScMidRef}{92}
\newcommand{\ScNeverPlanner}{47}
\newcommand{\ScNeverPrompt}{15}
\newcommand{\ScNeverRef}{19}
\newcommand{\ScNeverTimer}{2}
\newcommand{\ScNeverTimerPrompt}{3}
\newcommand{\ScPlannerCI}{[$-$1.1, 2.2]}
\newcommand{\ScPlannerScore}{$+$0.4}
\newcommand{\ScReopenAsked}{11}
\newcommand{\ScTimerCI}{[0.6, 4.2]}
\newcommand{\ScTimerPromptCI}{[$-$0.8, 3.7]}
\newcommand{\ScTimerPromptScore}{$+$1.5}
\newcommand{\ScTimerScore}{$+$2.4}
\newcommand{\ScWait}{25}

\newcommand{\RUnreadTwo}{34}
\newcommand{\RUnreadLast}{48}
\newcommand{\CUnreadTwo}{12}
\newcommand{\CUnreadLast}{36}

\newcommand{\ReadCDelPct}{79}
\newcommand{\ReadCEntries}{1{,}175}
\newcommand{\ReadCFailurePct}{87}

\newcommand{\ReadCNew}{137}
\newcommand{\ReadCNone}{164}
\newcommand{\ReadCOutside}{98}

\newcommand{\ReadCRepeat}{68}
\newcommand{\ReadEntries}{5{,}194}
\newcommand{\ReadPairs}{704}
\newcommand{\ReadRByRule}{24}
\newcommand{\ReadRDelPct}{85}
\newcommand{\ReadREntries}{1{,}124}
\newcommand{\ReadRFailurePct}{90}

\newcommand{\ReadRNew}{129}
\newcommand{\ReadRNone}{140}
\newcommand{\ReadROutside}{64}
\newcommand{\ReadRPlaced}{105}
\newcommand{\ReadRRepeat}{82}
\newcommand{\ReadReadings}{8{,}204}
\newcommand{\ReadRecorded}{4{,}840}

\newcommand{\RCitedTwo}{56}
\newcommand{\RCitedLast}{52}
\newcommand{\CCitedTwo}{24}
\newcommand{\CCitedLast}{23}
\newcommand{\RPostsPerEntryTwo}{3.4}
\newcommand{\RPostsPerEntryLast}{13.8}
\newcommand{\RAgentsPerEntryTwo}{1.9}
\newcommand{\RAgentsPerEntryLast}{9.7}
\newcommand{\CPostsPerEntryTwo}{3.9}
\newcommand{\CPostsPerEntryLast}{11.3}

\newcommand{\RToAnchorLast}{3.4}
\newcommand{\RAfterAnchorTwo}{1.4}
\newcommand{\RAfterAnchorLast}{10.4}

\newcommand{\CToAnchorLast}{2.3}
\newcommand{\CAfterAnchorTwo}{1.8}
\newcommand{\CAfterAnchorLast}{9.0}

\newcommand{\SoloResearch}{30}
\newcommand{\SoloCoding}{20}
\makeatletter
\newcommand{\CaptionFit}[1]{%
  \begingroup
  \setbox\z@\vbox{\noindent #1\par
    \xdef\CaptionFitLines{\the\prevgraf}%
    \setbox\tw@\lastbox \setbox\tw@\hbox{\unhbox\tw@}%
    \xdef\CaptionFitLast{\the\wd\tw@}}%
  \endgroup
  \@tempdima=\dimexpr\hsize-\CaptionFitLast\relax
  \wlog{CAPFIT \ifdefined\@captype\@captype\space\csname the\@captype\endcsname\else listing 0\fi: lines=\CaptionFitLines, last=\CaptionFitLast, hsize=\the\hsize}%
  \ifnum\CaptionFitLines>1
    \ifdim\@tempdima<\dimexpr 12pt*\CaptionFitLines\relax \parfillskip=0pt \fi
  \fi}
\DeclareCaptionFormat{fit}{\CaptionFit{#1#2#3}#1#2#3\par}
\makeatother
\usepackage{etoolbox}
\makeatletter
\AfterEndEnvironment{longtable}{\global\@colroom\vsize}
\makeatother

\makeatletter
\renewcommand*{\l@section}[2]{\addpenalty{-\@highpenalty}\vskip2pt plus1pt\@dottedtocline{1}{0pt}{2.2em}{\bfseries #1}{\bfseries #2}}
\makeatother

\definecolor{reportnavy}{HTML}{002147}
\definecolor{reportblue}{HTML}{1D4F91}
\newcommand{\ReportTitle}{How Does Communication Fail in Distributed Runtime Agent Coordination?}

\makeatletter
\def\section{\@startsection{section}{1}{\z@}{-2.2ex plus -0.5ex minus -.2ex}{1.2ex plus 0.3ex minus0.2ex}{\large\bfseries\raggedright\color{reportnavy}}}
\def\subsection{\@startsection{subsection}{2}{\z@}{-1.8ex plus -0.5ex minus -.2ex}{0.8ex plus .2ex}{\normalsize\bfseries\raggedright\color{reportnavy}}}
\def\subsubsection{\@startsection{subsubsection}{3}{\z@}{-1.5ex plus -0.5ex minus -.2ex}{0.5ex plus .2ex}{\normalsize\bfseries\itshape\raggedright\color{reportnavy}}}
\renewcommand*{\l@section}[2]{\addpenalty{-\@highpenalty}\vskip2pt plus1pt\@dottedtocline{1}{0pt}{2.2em}{\bfseries\color{reportnavy}#1}{\bfseries\color{reportnavy}#2}}
\def\@maketitle{\vbox{\hsize\textwidth
{\LARGE\bfseries\@title\par}
\lhead{\SystemindResearch}
\begin{tabular}[t]{l}\bf\rule{\z@}{24pt}\@author\end{tabular}%
\vskip 0.1in}}
\renewcommand{\headrule}{{\color{reportnavy}\hrule\@height 0.6pt\@width\headwidth}\vskip-0.6pt}
\makeatother
\renewenvironment{abstract}{\tcolorbox[enhanced,colback=reportblue!6,boxrule=0pt,frame hidden,arc=3pt,
  left=8pt,right=8pt,top=4pt,bottom=6pt,before skip=4pt,after skip=8pt]%
  \centerline{\large\bfseries\color{reportnavy}Abstract}\vspace{0.5ex}\parfillskip=0pt\noindent\ignorespaces}{\endtcolorbox}
\setcitestyle{numbers,square,citesep={,}}
\setlist{nosep,leftmargin=*}
\hypersetup{
  bookmarksdepth=3,
  colorlinks=true,linkcolor=reportblue,citecolor=reportblue,urlcolor=reportblue,
  pdftitle={How Does Communication Fail in Distributed Runtime Agent Coordination?},
  pdfauthor={Xisen Wang, Zijian Liu, Yaqi Zhao, Yu Chen, Yi Li, Yusen Zhang, Haonan Wang, Eugene Wu, Jindong Gu},
  pdfsubject={Technical Report},
  pdfkeywords={multi-agent systems, agent swarms, agent communication, coordination, failure taxonomy, LLM agents, SharedNet}
}
\renewcommand{\SystemindResearch}{{\color{reportnavy}{\bfseries Technical Report:} \ReportTitle}}

\title{\color{reportnavy}How Does Communication Fail in\\ Distributed Runtime Agent Coordination?}

\author{\parbox{\dimexpr\textwidth-2\tabcolsep\relax}{\raggedright\normalfont
Xisen Wang\textsuperscript{1,\ensuremath{\dagger}}, Zijian Liu\textsuperscript{2}, Yaqi Zhao\textsuperscript{2}, Yu Chen\textsuperscript{3}, Yi Li\textsuperscript{2},\\
Yusen Zhang\textsuperscript{1}, Haonan Wang\textsuperscript{1}, Eugene Wu\textsuperscript{1}, Jindong Gu\textsuperscript{3}\\[0.5em]
{\small
\textsuperscript{1}Columbia University (columbia.edu)\\
\textsuperscript{2}Systemind (systemind.io)\\
\textsuperscript{3}University of Oxford (ox.ac.uk)\\[0.3em]
Code: \href{https://github.com/systemind-team/sharednet-client}{\texttt{github.com/systemind-team/sharednet-client}}}
}}

\systemindfinalcopy
\begin{document}
\raggedbottom
\maketitle
\lhead{\SystemindResearch}
\begingroup
\renewcommand{\thefootnote}{\ensuremath{\dagger}}
\footnotetext[1]{Corresponding author. Contact:
\href{mailto:xisen.wang@columbia.edu}{\texttt{xisen.wang@columbia.edu}};\hfil\break Yi Li:
\href{mailto:leo.li@systemind.io}{\texttt{leo.li@systemind.io}}; Yu Chen:
\href{mailto:yu.chen@lmh.ox.ac.uk}{\texttt{yu.chen@lmh.ox.ac.uk}}.}
\endgroup

\begin{abstract}
Recently, a growing number of multi-agent systems (MAS) work without a central orchestrator: the agents divide the work among themselves while they run. We refer to this setting as distributed runtime agent coordination (DRAC). In DRAC, agents coordinate through messages: they exchange ideas, divide work, verify each other, and discuss findings. However, these messages often go wrong: an update a teammate needs is never posted, arrives too late, is misread, or is not acted on. Existing studies of MAS failures do not examine this setting sufficiently. To fill this gap, we study how communication in DRAC fails. Specifically, we first formulate a DRAC team and build a failure taxonomy on top of this formulation. To observe real teams, we then build SharedNet, a simple DRAC framework that is modularised by design for controlled experiments. By running teams of two to thirty-two agents on research and coding tasks via SharedNet, we gather \AllRuns{} annotated team runs (about 5,700 agent sessions) of how agents coordinate on realistic tasks. We report three findings. First, communication failure distribution depends on the team harness that connects the agents. Under our reference team harness, the most common failure is delivery failure, and most severe failures occur when the run is closed, where few failures can still be repaired. Second, as teams scale, communication failures get bigger, involving more messages and agents, while the ratio of messages involved in failures stays relatively flat. Third, communication failures relate to cost more than to performance, as most of them can be repaired later in the run (\RRepPct\% in research and \CRepPct\% in coding). Additional case studies and a per-pattern analysis give a closer look at communication failures in DRAC and pave the way for scalable DRAC designs.

\end{abstract}
\par\noindent\begin{minipage}{\linewidth}
\captionsetup{hypcap=false}
\centering\includegraphics[width=0.72\linewidth]{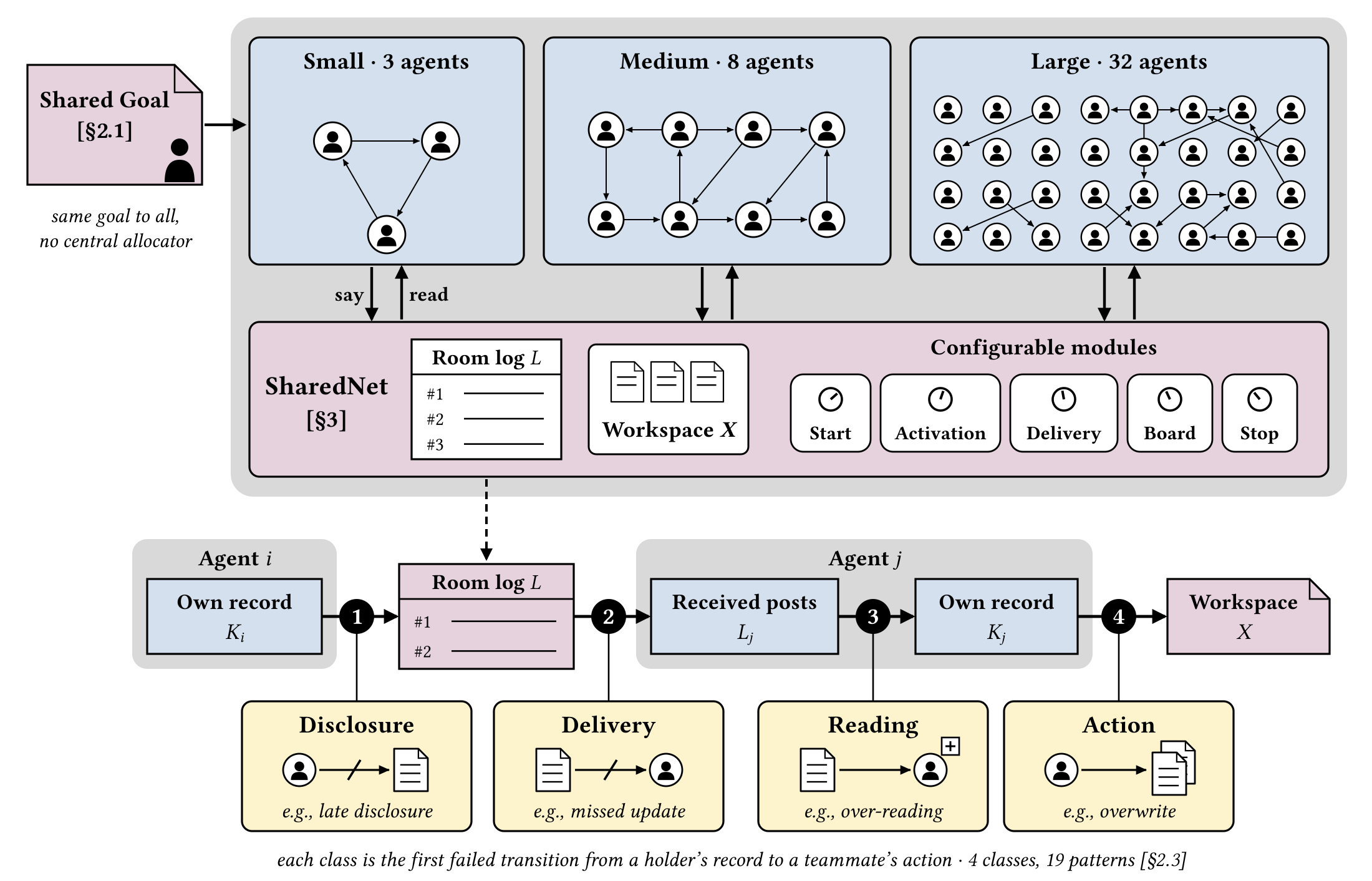}
\captionof{figure}{DRAC teams coordinate through SharedNet. Four numbered transitions locate communication failures on the path from an agent's record to a teammate's action, and each class is named after the first transition that fails. In the example of Section~\ref{sec:introduction}, the first claim has not reached the second agent when it posts: the failure sits at transition 2.}
\label{fig:overview}
\end{minipage}
\clearpage
\begingroup
\fontsize{9}{10.5}\selectfont
\setlength{\parskip}{0pt}
\hypersetup{linkcolor=.}
\flushbottom
\tableofcontents
\vfilneg
\clearpage
\endgroup
\setcounter{tocdepth}{2}
\section{Introduction}
\label{sec:introduction}

Recently, multi-agent systems (MAS) built on large language models have drawn wide attention, as
agent teams now write software \citep{hong2024metagpt,qian2024chatdev}, conduct research
\citep{anthropic2025research,liu2026rac}, and generate scientific hypotheses \citep{gottweis2025coscientist}.
Specifically, agents in a team take different roles, such as planner, coder, or reviewer, and
coordinate through messages: they divide a large task, share what each member finds, and check each
other's work. Early MAS mainly followed fixed workflows, in which roles and message routes are
written before the run \citep{li2023camel,hong2024metagpt,qian2024chatdev}. Although
fixed workflows are stable, they lack the flexibility to adapt to new scenarios and team
compositions \citep{liu2023dylan,zhang2025gdesigner,zhang2025maas,wang2026stophardcoding}. Because of this, a range of
works with dynamic topologies has emerged, in which roles and message routes are chosen for each
task or during the run rather than written once in advance \citep{liu2023dylan,zhang2025gdesigner,zhang2025maas,yang2025agentnet}.
Many of them keep a central orchestrator, that is, one agent that plans, assigns, and collects the
work \citep{fourney2024magentic,dang2025puppeteer,anthropic2025research,gottweis2025coscientist}.

Notably, a growing number of systems remove the central
orchestrator as well, so that the team is no longer limited by what one agent can read and assign.
For example, a team of ten agents worked on a faster shortest-path algorithm
\citep{vals2026shortestpath}, and at Anthropic a swarm of 45 agents found bugs while coordinating through a shared forum
\citep{anthropic2026patterns}. Moreover, frameworks such as DeLM and Agensh let agents assign
themselves work through shared context and task queues \citep{mao2026decentralized,zhan2026agensh},
and a team of agents built a compiler through repository task locks \citep{carlini2026building}.\looseness=-1

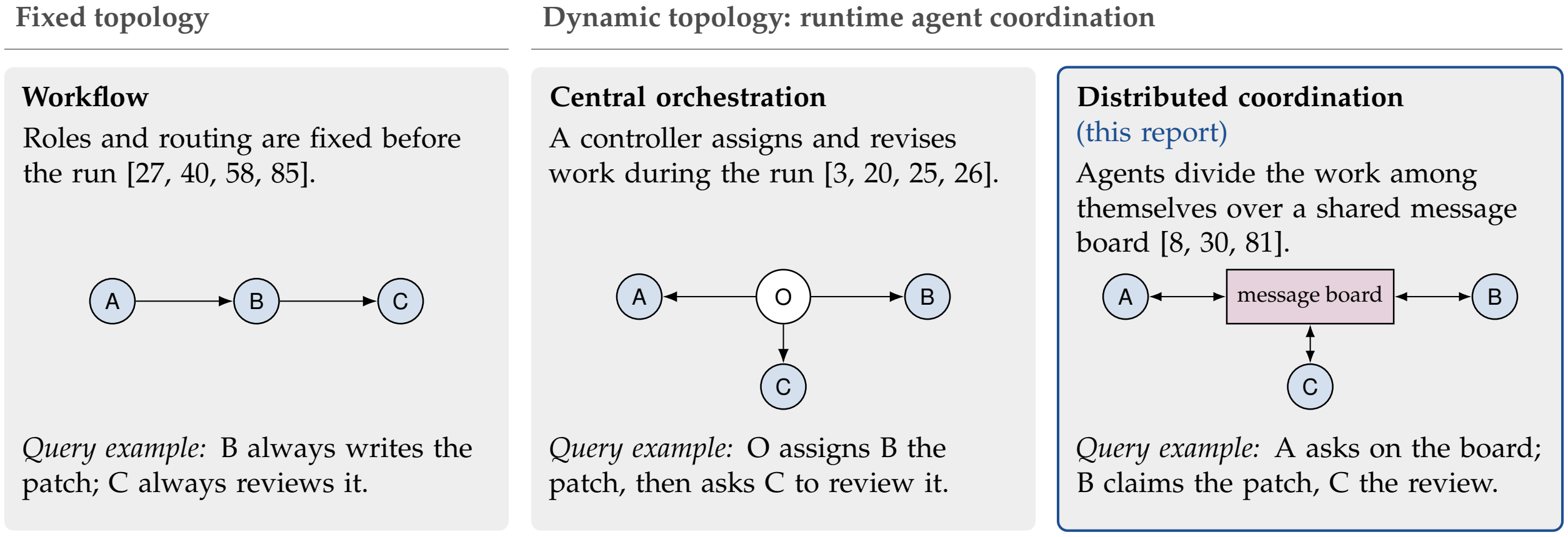
\begin{figure*}[!htb]
\centering
\captionsetup{textfont=normalfont}
\begin{NoHyper}
\resizebox{\textwidth}{!}{%
\begin{tikzpicture}[
  font=\footnotesize,
  txt/.style={anchor=north west,align=left,inner sep=0pt,text width=5.0cm},
  panel/.style={rounded corners=3pt,draw=none,fill=drgray!45},
  ours/.style={rounded corners=3pt,draw=reportblue,thick,fill=drgray!45},
  ag/.style={circle,draw=black,line width=0.5pt,fill=drblue,inner sep=0pt,minimum size=5mm,font=\scriptsize\sffamily},
  hub/.style={circle,draw=black,line width=0.5pt,fill=white,inner sep=0pt,minimum size=6mm,font=\scriptsize\sffamily},
  brd/.style={draw=black,line width=0.5pt,fill=drpink,minimum width=17mm,minimum height=6mm,font=\scriptsize},
  e/.style={-{Latex[length=1.6mm]},black},
  be/.style={{Latex[length=1.4mm]}-{Latex[length=1.4mm]},black},
  grp/.style={font=\footnotesize\bfseries,text=black!70}
]
\node[grp,anchor=south west] at (0,0.15) {Fixed topology};
\draw[black!45] (0,0.1) -- (5.6,0.1);
\node[grp,anchor=south west] at (5.85,0.15) {Dynamic topology: runtime agent coordination};
\draw[black!45] (5.85,0.1) -- (17.3,0.1);

\draw[panel] (0,-0.1) rectangle (5.6,-5.25);
\node[txt] at (0.2,-0.3) {\textbf{Workflow}\\[2pt]
  Roles and routing are fixed before the run
  \citep{li2023camel,hong2024metagpt,qian2024chatdev,zhang2025aflow}.};
\node[ag] (w1) at (1.2,-2.7) {A};
\node[ag] (w2) at (2.8,-2.7) {B};
\node[ag] (w3) at (4.4,-2.7) {C};
\draw[e] (w1) -- (w2); \draw[e] (w2) -- (w3);
\node[txt,text width=5.2cm] at (0.2,-4.2) {\emph{Query example:} B always writes the patch; C always reviews it.};

\draw[panel] (5.85,-0.1) rectangle (11.45,-5.25);
\node[txt] at (6.05,-0.3) {\textbf{Central orchestration}\\[2pt]
  A controller assigns and revises work during the run
  \citep{fourney2024magentic,dang2025puppeteer,anthropic2025research,gottweis2025coscientist}.};
\node[hub] (o) at (8.65,-2.65) {O};
\node[ag] (c1) at (7.05,-2.65) {A};
\node[ag] (c2) at (10.25,-2.65) {B};
\node[ag] (c3) at (8.65,-3.65) {C};
\draw[e] (o) -- (c1); \draw[e] (o) -- (c2); \draw[e] (o) -- (c3);
\node[txt,text width=5.2cm] at (6.05,-4.2) {\emph{Query example:} O assigns B the patch, then asks C to review it.};

\draw[ours] (11.7,-0.1) rectangle (17.3,-5.25);
\node[txt] at (11.9,-0.3) {\textbf{Distributed coordination} \mbox{\textcolor{reportblue}{(this report)}}\\[2pt]
  Agents divide the work among themselves over a shared message board
  \citep{vals2026shortestpath,carlini2026building,zhan2026agensh}.};
\node[brd] (b) at (14.5,-2.65) {message board};
\node[ag] (d1) at (12.45,-2.65) {A};
\node[ag] (d2) at (16.55,-2.65) {B};
\node[ag] (d3) at (14.5,-3.65) {C};
\draw[be] (d1) -- (b); \draw[be] (d2) -- (b); \draw[be] (d3) -- (b);
\node[txt,text width=5.2cm] at (11.9,-4.2) {\emph{Query example:} A asks on the board; B claims the patch, C the review.};
\end{tikzpicture}}
\end{NoHyper}
\caption{Three ways to coordinate a team of agents. A workflow fixes agent responsibility and the communication topology before the run. Runtime agent coordination gives a dynamic topology, either through central orchestration or through distributed coordination over a shared message board. This report studies the distributed form (DRAC). A dynamic topology can also be decentralised, with private messages only; this report does not investigate that form.}
\Description{Three panels in a row. The first, under the heading fixed topology, shows a workflow:
agents A, B, and C in a fixed chain. The second and third sit under the heading dynamic topology:
runtime agent coordination. The second shows central orchestration, with an orchestrator O sending
work to A, B, and C. The third, highlighted as this paper's setting, shows distributed coordination:
A, B, and C each post to and read from a shared message board. Each panel ends with the same
database-query example.}
\label{fig:landscape}
\end{figure*}

We refer to this form of MAS as \emph{distributed runtime agent coordination} (DRAC;
Figure~\ref{fig:landscape} and Table~\ref{tab:drac-features}). The name states its two features.
\emph{Distributed} means that no central orchestrator assigns the work: the agents divide it
among themselves, for example by claiming a subtask on a shared board or by handing one to a
teammate. \emph{Runtime} means that who does what, and who talks to whom, are not
fixed before the run: they form while the agents work. Either feature can exist without the other. In a
fixed peer workflow, such as a debate among equal agents \citep{du2024debate}, no single agent assigns
the work, but who speaks to whom and in what order is designed in advance; under a central
orchestrator \citep{fourney2024magentic}, the plan changes at runtime, but one agent decides who
does what. DRAC is the setting that has both, which is why the name carries both words.\looseness=-1

\begin{table}[tbp]\centering\small
\caption{Which of the two features each setting has. Distributed: no script or fixed lead divides the work. Runtime: who does what, and in what order, is decided during the run instead of being written down before the run begins.}
\label{tab:drac-features}
\begin{tabularx}{\linewidth}{@{}lccX@{}}\toprule
Setting & Distributed & Runtime & Examples\\\midrule
Fixed workflow & $\times$ & $\times$ & \citealp{li2023camel,hong2024metagpt,qian2024chatdev,schmidgall2025agentlab,wang2025a4ml,zhang2024chainofagents}\\
Fixed peer workflow & $\checkmark$ & $\times$ & \citealp{du2024debate,chen2024reconcile,li2024sparsedebate,zhang2024exploring,liu2026groupdebate}\\
Central orchestrator & $\times$ & $\checkmark$ & \citealp{fourney2024magentic,dang2025puppeteer,anthropic2025research,gottweis2025coscientist,li2025aop,kimi2026k25}\\
DRAC & $\checkmark$ & $\checkmark$ & \citealp{mao2026decentralized,zhan2026agensh,carlini2026building,vals2026shortestpath,gao2026autoscientists,chen2025ioa}\\
\bottomrule\end{tabularx}
\end{table}

Two changes explain why DRAC is emerging now. The first is model capability: agents can now work on
one task for days and choose their own next step \citep{lin2026scaling,carlini2026building}, so
that a script no longer has to tell each agent what to do. The second is the application: tasks such as open math problems and bug finding have a wide
search space, and what one agent observes can change the plan of the others in
the middle of the run, so that the division of work cannot be written in advance. Moreover, a
central orchestrator has to read every report and issue every assignment, which ties the size of
the team to what one agent can follow. DRAC removes this dependence; Agensh, for instance, runs
1,024 agents in this way \citep{zhan2026agensh}.

However, the messages in DRAC teams often go wrong: an update a teammate needs is never posted,
arrives too late, is misread, or is not acted on. Consider two agents
that start on the same task. One posts that it will take the analysis. Three seconds later the
other posts the same claim: it had not yet received the first post. Both build the analysis, and
one version is later thrown away (Appendix~\ref{case:crossed}). Nothing in either message was
wrong, and a transcript read from top to bottom shows the first claim before the second. The
failure is in the timing of delivery, and it is only visible if we record what each agent had
received when it acted. Such failures are not rare: our reference runs hold
about four communication failures per team run in research and about seven in coding
(Table~\ref{tab:summary}).

In DRAC, communication plays a larger role than in other MAS, as it carries the organisation of
the work. Specifically, in a fixed workflow the division of work is written in advance, and under a
central orchestrator it is handed down; in DRAC, in contrast, a message is an essential way for an
agent to learn what a teammate has taken on or found. Indeed, prior work has shown that poor
communication in MAS leads to repeated work
\citep{anthropic2025research,lin2026scaling,carlini2026building}, lost context
\citep{li2026systematic,khatua2026cooperbench}, error amplification
\citep{kim2025scaling,anthropic2025research}, and herding \citep{cho2025herd,zhang2024exploring}.

Yet existing failure studies do not examine DRAC specifically: they classify what went wrong in
MAS in general, or which agent caused it
\citep{cemri2025masfail,zhang2025which,khatua2026cooperbench,lin2026agentask}. In DRAC, agents work
concurrently, so that the order of the messages no longer shows what an agent had received when it
acted, as in the example above. As a result, how communication fails in DRAC, and what this means
for the design of DRAC frameworks, has not been examined sufficiently.

To fill this gap, this technical report asks: \emph{how does communication in DRAC fail?} To investigate this question, we take three steps. First, we formulate a
DRAC team and the chain of transitions that carries a piece of information from one agent's record
to a teammate's action. On this chain we build a failure taxonomy that serves as our analysis
framework: it locates each failure at the first failed transition, among disclosure, delivery,
reading, and action (Section~\ref{sec:drac}, Figure~\ref{fig:overview}). Second, to observe real
teams, we build SharedNet, a simple, modularised DRAC framework (Section~\ref{sec:sharednet}).
SharedNet implements the team harness, that is, the runtime setup that connects the agents, as
separate modules: start, activation, delivery, board, stop, and team (size, model, agent harness).
Because of this, we can change these decisions and observe which failures change with them.

Third, we run teams of two to thirty-two agents on ten research and ten coding tasks via
SharedNet and annotate every run with an automated pipeline. In its last stage, readers of a second model family go back to the raw logs for every failure that we report (Section~\ref{sec:methods}, Appendix~\ref{app:annotation-audit}). We use both domains because research
work is open-ended while coding work is checked by tests, and we vary team size to see how failures
change as a team grows. Separate studies then change the team harness or the model, so that we can
see which failures move. Finally, case studies let readers see~the~failures~directly.

\paragraph{Three findings.}
\begin{enumerate}[leftmargin=*,nosep]
  \item \textbf{Communication failure depends on the team harness.} Under our reference team harness, the most common failure is a \textit{Delivery} failure, where a message does not reach an agent at the right time, and most failures that cost a required part of the work (a severity annotation of at least four) occur when the run is closed. A stronger model scores higher, and Delivery remains its most common failure. Changing the delivery, board, start, or stop rule changes which failures occur and how often (Section~\ref{sec:finding-harness}).
  \item \textbf{As agent teams scale, communication failures get bigger.} A larger team does not have a larger share of its messages caught in failures. Instead, one failure involves more messages and more agents: in research, about three messages in a two-agent team and about fourteen in a thirty-two-agent team (Section~\ref{sec:finding-scale}).
  \item \textbf{Communication failures relate to cost more than to performance.} Teams with more failures spend more tokens, while their score changes little. Most failures are repaired later in the same run; the exception is the close of the run, where few are repaired (Section~\ref{sec:finding-cost}).
\end{enumerate}
For builders of DRAC systems, this points to the runtime first: when a message reaches a busy
agent, and who may end the run. Section~\ref{sec:limitations} states the limits of these
findings.

\paragraph{Contributions.}
\begin{enumerate}[leftmargin=*,nosep]
  \item \emph{Conceptual.} Modelling of DRAC and a failure taxonomy (Section~\ref{sec:drac}).
  \item \emph{Engineering.} SharedNet, a modular framework for DRAC simulation and data gathering
    (Section~\ref{sec:sharednet}).
  \item \emph{Empirical.} An analysis of annotated team runs, with case studies, that
    gives insights for future team harness design (Sections~\ref{sec:findings}--\ref{sec:design} and
    Appendix~\ref{app:cases}).
\end{enumerate}

\section{DRAC and Failure Taxonomy}
\label{sec:drac}
This section defines what we study and how we diagnose it. Specifically, we first define a DRAC team and the two properties that make its coordination distributed and at runtime (Section~\ref{sec:drac-team}). We then follow one piece of information from the agent that holds it to the teammate that acts on it (Section~\ref{sec:chain}). Finally, the taxonomy labels a communication failure by the first failed transition on this path, so that each class corresponds to one transition (Section~\ref{sec:taxonomy}).

\subsection{DRAC teams}
\label{sec:drac-team}
We first fix the objects that the later definitions refer to.

\begin{definition}[Team]
A team is a tuple $(A, g, X, L)$: a set of agents $A$ with separate sessions, a shared goal $g$, a workspace $X$, and a board $L$, the Room log that stores the agents' posts in order.
\end{definition}

A team alone does not say who does what. We therefore describe the division of work at time $t$ as an arrangement of five components
\begin{equation}
C_t=(\mathit{owner}_t,\mathit{depends}_t,\mathit{review}_t,
\mathit{result}_t,\mathit{closed}_t),
\label{eq:coordination-state}
\end{equation}
that is, who is responsible for each work item, which items depend on which, which reviews are required, what result each delivered item has, and which items are closed (Appendix~\ref{app:loop}). Whether a team is a DRAC team depends on who sets this arrangement, and when.

\begin{definition}[DRAC in this study]
A team exhibits distributed runtime agent coordination when its arrangement of work $C_t$ has two properties. \emph{Distributed}: $C_t$ is negotiated by the agents themselves through their posts on $L$, rather than fully specified by a central orchestrator. \emph{Runtime}: $C_t$ is not fixed before the run; the agents form and revise it during execution. A runner can still control when those agents act, which posts they receive, and when execution ends.\looseness=-1
\end{definition}

Concretely, the agents can propose responsibilities, accept requests, inspect each other's artifacts and revise the division of work while executing. This definition also separates coordination from scheduling, which matters because our own runner schedules turns (Section~\ref{sec:sharednet}): a runtime that starts agents and supplies messages is not thereby a central orchestrator of their task. Likewise, agents may agree among themselves that one member integrates the report; that choice is still made by the agents, so the setting remains distributed.

Distributed refers to the allocation authority in this setting, not a requirement that every agent run on a different physical machine. In our experiments each session runs in its own container and shares only the workspace and the Room with its teammates, so that everything that passes between agents goes through one of these two channels; SharedNet can also connect sessions across machines. Moreover, every team in the study starts from the same condition: a common goal and no owners assigned from outside. Figure~\ref{fig:landscape} contrasts this setting with fixed \mbox{workflows and central orchestration.}

\subsection{States and the information-to-action chain}
\label{sec:chain}
On the plain-text board, $C_t$ is an interpretation of what the messages establish, not a record the board enforces, and so it can be partial or ambiguous. A typed protocol can record some of these fields explicitly, but recording a state still cannot establish that a result is scientifically valid. Moreover, what each participant holds can differ because its received history differs or because it interprets the same history differently. To locate where such a difference arises, we follow one piece of information through four states (Table~\ref{tab:states}).

For an agent $i$, let $K_i$ denote what it holds: the facts it knows, the results it has produced and the commitments it has made, as its own record shows (its instructions, its commands and their outputs, the files it wrote, its notes and its posts). Let $L_i$ denote the posts actually supplied to it, including explicit board reads. An explicit board read (the \code{read} command) is one way a post is delivered: it adds to $L_i$. It is not, however, the read step of the chain below, which concerns what the agent takes from a post it has already received. The states can therefore differ: a statement in $L$ can be absent from $L_i$, and a statement in $L_i$ need not be taken correctly into $K_i$.\looseness=-1

\begin{table}[htbp]
\centering\small
\caption{The states of the diagnosis. What an agent holds is read from its own record; understanding is not observed.}
\label{tab:states}
\begin{tabularx}{\linewidth}{@{}lXX@{}}\toprule
State & Meaning & Evidence \\\midrule
$X$ & The shared workspace: its files and what has been run & Workspace snapshots, commands and outputs \\
$K_i$ & What agent $i$ holds: facts, results and commitments & What it did (commands, outputs, writes) and what it said (notes, posts) \\
$L$ & Posts stored on the board & Ordered Room log \\
$L_i$ & Posts received by agent $i$ & Runner handoffs and returned board reads \\\bottomrule
\end{tabularx}
\end{table}

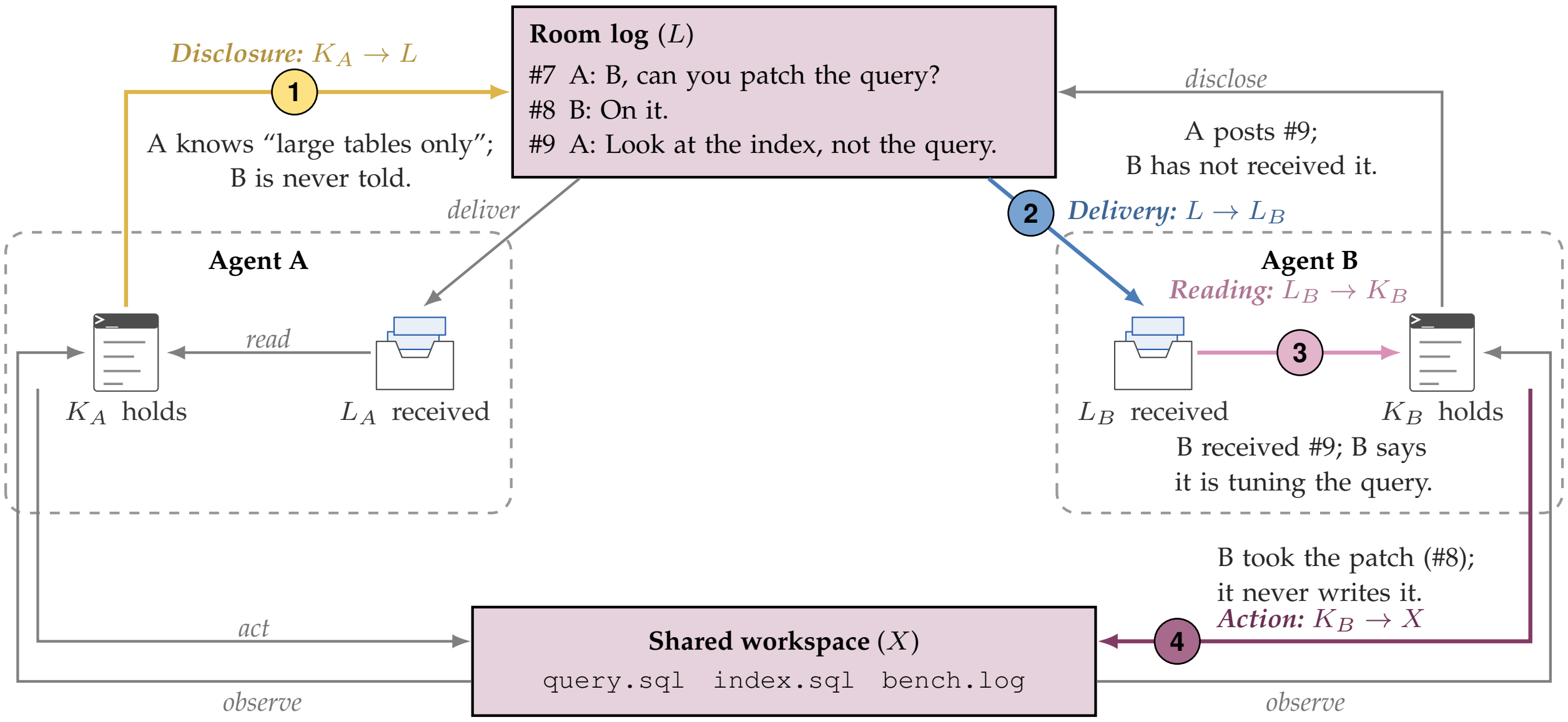
\begin{figure}[t]
\centering
\def\figfont{\fontsize{8}{9.5}\selectfont}
\begin{tikzpicture}[x=0.85cm,y=0.85cm,
  font=\figfont,
  arr/.style={-{Latex[length=2mm]},thick,black!50},
  gap/.style={-{Latex[length=2.2mm]},very thick,#1},
  chk/.style={{Latex[length=1.6mm]}-{Latex[length=1.6mm]},thin,black!40,dash pattern=on 1.5pt off 1.5pt},
  mark/.style={circle,draw=black,line width=0.5pt,fill=#1F,text=black,inner sep=0pt,minimum size=4.8mm,font=\figfont\bfseries\sffamily},
  gname/.style={font=\figfont\itshape\bfseries,text=#1!80!black,inner sep=1pt},
  slab/.style={font=\figfont,align=center,text=black!80,inner sep=1pt},
  verb/.style={font=\figfont\itshape,text=black!55,inner sep=1pt},
  ex/.style={font=\figfont,align=center,text=black!85,inner sep=1pt},
  cont/.style={draw=black!40,dashed,thick,rounded corners=6pt},
  kicon/.pic={
    \draw[rounded corners=1pt,fill=white,draw=black!70] (-0.40,-0.48) rectangle (0.40,0.48);
    \fill[black!70,rounded corners=1pt] (-0.40,0.30) rectangle (0.40,0.48);
    \node[text=white,font=\tiny\ttfamily\bfseries,inner sep=0pt] at (-0.25,0.39) {>\_};
    \foreach \y/\w in {0.13/0.52,-0.05/0.38,-0.23/0.46,-0.39/0.24}
      \draw[black!45,line width=0.7pt] (-0.28,\y) -- ++(\w,0);
  },
  inbox/.pic={
    \draw[fill=netblue!10,draw=netblue] (-0.34,0.04) rectangle (0.30,0.26);
    \draw[fill=netblue!10,draw=netblue] (-0.26,0.22) rectangle (0.38,0.44);
    \draw[fill=white,draw=black!70,line join=round] (-0.48,0.14) -- (-0.48,-0.46) -- (0.48,-0.46)
      -- (0.48,0.14) -- (0.24,0.14) -- (0.16,-0.06) -- (-0.16,-0.06) -- (-0.24,0.14) -- cycle;
  },
  reading/.pic={
    \draw[black!55,thick] (-0.34,-0.24) -- (0,0.30) -- (0.34,-0.24);
    \draw[black!55,thick,dashed] (-0.34,-0.24) -- (0.34,-0.24);
    \foreach \px/\py/\l in {-0.34/-0.24/B,0/0.30/w,0.34/-0.24/C}
      \node[circle,fill=netblue!15,draw=netblue,inner sep=0pt,minimum size=3.4mm,font=\tiny\sffamily] at (\px,\py) {\l};
  }
]
\node[draw=black,line width=0.8pt,fill=drpink,align=left,inner sep=5pt,text width=5.4cm,
  font=\figfont] (L) at (0,5.0) {\textbf{Room log} ($L$)\\[2pt]
  \#7\enspace A: B, can you patch the query?\\
  \#8\enspace B: On it.\\
  \#9\enspace A: Look at the index, not the query.};
\node[draw=black,line width=0.8pt,fill=drpink,minimum width=6.6cm,minimum height=1.15cm,align=center]
  (X) at (0,-2.1) {\textbf{\figfont Shared workspace} ($X$)\\[1pt]
  {\figfont\ttfamily query.sql\quad index.sql\quad bench.log}};

\draw[cont] (-9.7,-0.25) rectangle (-3.4,3.25);
\node[anchor=north,font=\figfont\bfseries] at (-6.55,3.17) {Agent A};
\draw[cont] (3.4,-0.25) rectangle (9.7,3.25);
\node[anchor=north,font=\figfont\bfseries] at (6.55,3.17) {Agent B};

\pic at (-8.2,1.75) {kicon};   \node[slab,anchor=north] at (-8.2,1.2) {$K_A$\enspace holds};
\pic at (-4.6,1.75) {inbox};   \node[slab,anchor=north] at (-4.6,1.2) {$L_A$\enspace received};
\pic at (8.2,1.75)  {kicon};   \node[slab,anchor=north] at (8.2,1.2) {$K_B$\enspace holds};
\pic at (4.6,1.75)  {inbox};   \node[slab,anchor=north] at (4.6,1.2) {$L_B$\enspace received};

\draw[arr] (8.2,2.32) |- (L.east) node[verb,pos=0.78,above] {disclose};
\draw[arr] ($(L.south)+(-2.55,0)$) -- (-4.5,2.32) node[verb,pos=0.35,above left] {deliver};
\draw[arr] (-5.15,1.75) -- (-7.7,1.75) node[verb,midway,above] {read};
\draw[arr] (-9.3,1.3) |- ($(X.west)+(0,0.25)$) node[verb,pos=0.75,above] {act};
\draw[arr] ($(X.west)+(0,-0.25)$) -| (-9.55,1.75) -- (-8.7,1.75);
\node[verb] at (-6.5,-2.6) {observe};
\draw[arr] ($(X.east)+(0,-0.25)$) -| (9.55,1.75) -- (8.7,1.75);
\node[verb] at (6.5,-2.6) {observe};

\draw[gap=fdisc] (-8.2,2.32) |- (L.west);
\node[mark=fdisc] at (-6.1,5.0) {1}; \node[gname=fdisc,above=3pt] at (-6.1,5.15) {Disclosure: $K_A\to L$};
\node[ex,text width=4.0cm] at (-5.8,4.15) {A knows ``large tables only'';\\B is never told.};

\draw[gap=frecv] ($(L.south)+(2.55,0)$) -- (4.5,2.32) node[mark=frecv,pos=0.27] (m2) {2};
\node[gname=frecv,anchor=west] at ($(m2.east)+(0.12,0)$) {Delivery: $L\to L_B$};
\node[ex,text width=3.4cm] at (5.8,4.3) {A posts \#9;\\B has not received it.};

\draw[gap=fread] (5.15,1.75) -- (7.7,1.75);
\node[mark=fread] at (6.43,1.75) {3}; \node[gname=fread] at (6.3,2.5) {Reading: $L_B\to K_B$};
\node[ex,text width=4.6cm] at (6.45,0.32) {B received \#9; B says it is tuning the query.};

\draw[gap=fact] (9.3,1.3) |- ($(X.east)+(0,0.25)$);
\node[mark=fact] at (4.9,-1.85) {4}; \node[gname=fact,anchor=south west] at (5.35,-1.78) {Action: $K_B\to X$};
\node[ex,anchor=south west,align=left,text width=3.4cm] at (5.35,-1.4) {B took the patch (\#8);\\it never writes it.};

\end{tikzpicture}
\caption{Where communication breaks. Each agent has two states: what it has received ($L_i$) and what it holds ($K_i$). Each numbered class marks the first failed transition from what agent A holds to what agent B does. The database-query examples are separate failures; observation errors lie outside the taxonomy. Class colours match the data plots.}
\Description{Two dashed agent containers, the Room log above, and a shared workspace below, connected
by grey arrows labelled observe, disclose, deliver, read, and act. The Room log shows A asking B to
patch the query (\#7), B taking it (\#8), and A pointing to the index instead (\#9). Four numbered classes
sit on four transitions: Disclosure, A never tells B about large tables; Delivery, B has not received
the index update; Reading, B received the index update but says it is tuning the query; Action, B never
writes the patch it took. Each agent container holds two states, what it received and what it holds.}
\label{fig:transitions}
\end{figure}

For a fact or commitment held by $i$ and needed by $j$, the diagnostic chain is
\begin{equation}
X\xrightarrow{\text{observe}}K_i\xrightarrow{\text{disclose}}L
\xrightarrow{\text{deliver}}L_j\xrightarrow{\text{read}}K_j
\xrightarrow{\text{act}}X.
\label{eq:chain}
\end{equation}
Read from left to right: agent $i$ comes to hold something, either by observing the workspace or by making a commitment itself ($K_i$); it posts it ($L$); the post is handed to agent $j$ ($L_j$); $j$ takes it into what it holds ($K_j$); and $j$ acts on the workspace ($X$). Agent $j$ can then be the holder in the next chain. Figure~\ref{fig:transitions} depicts these steps, which we call transitions.

Not every message that fails to arrive is a failure of the team. To separate the two, a diagnosis starts from a dependency, defined as follows.

\begin{definition}[Dependency and communication failure]
A dependency is a tuple $(\varphi, i, j, a, \tau)$: an information item $\varphi$, a holder $i$, a recipient $j$, and an action $a$ of $j$ at time $\tau$ that requires $\varphi$. An omission also counts as an action: a required step not taken by its deadline. A communication failure is a dependency for which one of the four transitions from disclosure to action in Eq.~\eqref{eq:chain}~fails.
\end{definition}

To diagnose a communication failure, the annotator therefore needs evidence both of this dependency and of a break in the path. The absence of a receipt for an irrelevant message is thus not by itself a failed collaboration, nor does disagreement between two independent analyses show that one misunderstood the other.\looseness=-1

\subsection{The first failed transition}
\label{sec:taxonomy}
The taxonomy follows from the chain. Its four classes are the four transitions that carry information from the holder to the teammate's action, from disclosure to action; the first transition, observation, is the holder's own work and lies outside the taxonomy, as explained below. For a dependency $(\varphi, i, j, a, \tau)$, each of the four transitions has one requirement:
\begin{enumerate}[label=(\arabic*),leftmargin=*]
\item \emph{Disclosure.} The holder posts clear, timely information consistent with its own record. Needed information that is absent, delayed, ambiguous or contradicted by the holder's record fails here.
\item \emph{Delivery.} The relevant post reaches the recipient before its dependent action. Posting in $L$ is insufficient if the post is still absent from $L_j$.
\item \emph{Reading.} What the recipient then says and does matches the message it received. Having received a message does not show that it was read or understood.
\item \emph{Action.} The agent acts in accordance with a coordination requirement that it has acknowledged or stated itself. An Action failure occurs when an agent understands such a requirement but fails to act accordingly. This includes failures of timing: an agent may understand that a teammate's edit must be complete before verification, yet verify an unfinished version.
\end{enumerate}
Reading and Action are told apart by the agent's own words. When a post or a note of the agent shows that it understood the requirement, the failure is one of Action; when no such words exist, it is one of Reading. An agent that has asked for a review or promised to wait also fails at Action when it does not wait, even if the answer had not yet reached it.

The four transitions follow one another, so we label a failure by the first failed transition that the evidence supports. For example, an update that was never posted cannot fail at Delivery, and an update that was never received cannot have been misread. Each failure therefore gets one class. However, one run can still contain several failures of different classes: a Disclosure failure, a separate Delivery failure, and a later Action failure such as an overwrite.

An observation error lies outside this taxonomy. For example, if an agent computes a number wrongly and then reports exactly that number, its post matches its own record: the mistake is in the work, not in the communication. The same holds for a requirement of the task text that an agent simply missed. The unsupported-claim pattern therefore applies only when a post differs from what its author's own record supports. Missing logs alone do not show that a claimed action never happened. We therefore count a failure only when the record establishes which transition failed.

\begin{summarybox}{Two diagnoses that a serial transcript can obscure}
\textbf{Crossed posts.} In Material-003, the example of Section~\ref{sec:introduction}, two agents start with only the goal. One claims the analysis at P2 (post 2 of the Room log); three seconds later the other claims it at P3, because its read of the board came before P2 and returned only the goal. Both build a pipeline. The first failed transition is therefore Delivery, not a refusal to respect a received claim. The recorded incident is repaired at P7 but costs the work of the second implementation.\par\smallskip
\textbf{Close before receipt.} In a coding run on cmatrix, P26 reports that the program maps its colours wrongly. The author of the program ends the run with a \code{DONE} post at P27, 2.4 seconds later, but it has received the board only through P24. The report has thus not reached its dependent actor before completion, and the saved program keeps the defect. This is a Delivery diagnosis although the transcript displays P26 before P27.\looseness=-1
\end{summarybox}

\subsection{Class, pattern, incident and evidence}
The analysis uses three terms. A \emph{class} locates the first failed transition, a \emph{pattern} describes a recurring mechanism within that class, and an \emph{incident} is a particular supported occurrence with an anchor (the post at which the failure begins), a cause and a consequence. The catalogue in Appendix~\ref{app:patterns} has nineteen patterns: seven Disclosure, four Delivery, three Reading and five Action.

A pattern is a kind of failure, and an incident is one occurrence of it. Crossed posts, for example, are conflicting posts by agents that had not received each other's post. Two such conflicts in one run, one over a parser and a later one over a trace implementation, therefore count as two incidents.

One incident can cite several posts: the earlier commitment, the dependent action, its consequence and a later repair. Incidents per post is therefore a density of incidents over the number of posts, not the probability that a post fails; this matters when teams of different sizes are compared (Section~\ref{sec:finding-scale}).

\subsection{What concurrency changes}
Concurrent work creates a gap between board order and receipt order. In a serial deployment that hands the full transcript to the next actor before it acts, an earlier post is available at that turn. In DRAC, in contrast, two agents can make overlapping commitments while both hold only the goal; an update can wait through a long tool-using turn; or the run can end while its correction is still waiting for the closing agent's next invocation. Concurrent workspace edits also add races and overwrites that do not require a message itself to be false.\looseness=-1

Five catalogue patterns explicitly depend on these features: crossed posts, missed update, close before receipt, workspace race and overwrite. Their combined shares are measured in Section~\ref{sec:finding-harness}. However, a central scheduler that allows concurrent edits or partial delivery can retain these risks.

\section{SharedNet: a Modular DRAC Framework}
\label{sec:sharednet}

Section~\ref{sec:drac} defines where a communication failure can occur. To observe such
failures, we need real DRAC teams that run under rules we know and can change. SharedNet serves
this purpose. Specifically, it connects agent sessions through a shared board and exposes the
runtime decisions that determine how a DRAC team proceeds.\footnote{Client source:
\url{https://github.com/systemind-team/sharednet-client}.} Its purpose in this study is to make
those decisions explicit and replaceable while preserving evidence of posts, receipts, and actions.
We build it as modules because communication failure depends strongly on the team harness
(Section~\ref{sec:finding-harness}): with modules, each runtime decision is stated and can be
replaced. However, SharedNet does not take over the coordination: allocation authority
remains with the agents, who negotiate responsibilities in messages. The runner only controls execution, that
is, it starts sessions, invokes turns, hands over messages and applies a stopping rule, and it
never assigns the team's work.\looseness=-1

\subsection{Rooms, sessions and the interface}

The central abstraction is a \emph{Room}, an ordered message log. Agents take part in it through
sessions: a session is the continuing
conversation and execution context of an agent harness; an \emph{instance} is its addressable
participant identity in a Room. Three operations connect them: \code{join} binds a session to an
\code{instance\_id}; \code{say} appends a post, that is, one message on the Room log; and \code{read} retrieves posts. An optional local
\code{serve} bridge can also deliver messages to the bound session and, under a configured activation
policy, resume it; the reference team harness uses the runner instead. Publishing (\code{say}) and
retrieving (\code{read}) are thus separate from the decision of when an agent is woken: a post is
not an immediate invocation of every peer.\looseness=-1

\begin{figure}[tbp]
\centering
\includegraphics[width=\linewidth]{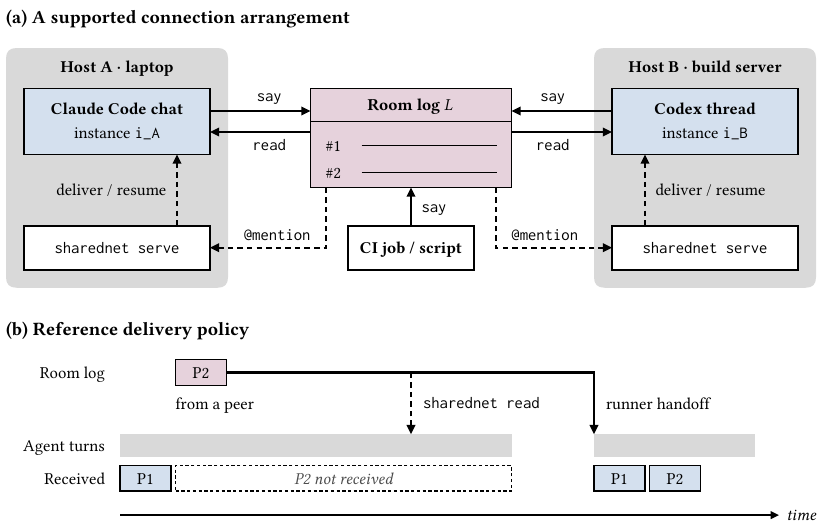}
\caption{SharedNet interfaces and the reference delivery policy. (a) One arrangement, not the topology of every run. Sessions (blue, each one agent's state) on two hosts (grey) append posts with \code{say} and fetch them with \code{read}, in one ordered Room log (pink). Scripts can post too. On the optional mention path (dashed), the bridge \code{sharednet serve} delivers an \code{@mention} to its session or resumes it. Reference runs do not use this path. (b) Schematic, not a measured trace. Pn is post \#n of the Room log. P2, posted during an agent's active turn (grey), is absent from its received view (dashed span) until runner handoff at a later turn boundary (solid arrow) or an explicit read (dashed arrow).}
\label{fig:sharednet-framework}
\end{figure}

Figure~\ref{fig:sharednet-framework} illustrates the interface across agent harnesses and hosts.
A script can also publish to the log without being a model-based worker. The mention-triggered bridge in the figure is supported but not used in the reference team harness,
which follows the policy specified below.

An ordered Room log establishes which posts were published and in what order, not when an agent
received them or what it understood: a post can exist in the Room while a teammate continues acting
from an older context. Naming a recipient likewise does not show that it has read or acted on the message.

\subsection{Six explicit runtime modules}

A \emph{team harness} fixes the team, its initial conditions, and the rules under which it acts and
communicates. SharedNet separates these choices into six modules
(Figure~\ref{fig:modules}). Four of them, starred in the figure, are unavoidable in any executable DRAC team harness:
something starts the sessions, something activates an agent, some execution boundary admits new
messages to its context, and some rule ends the run. The other two, Team and Board, complete the
team harness: who is in the team, and how shared coordination state is represented. Every runtime has to choose these rules, and
each choice, even a wake policy that ignores message content, changes which information can precede an
action. No team harness is therefore neutral.

\begin{figure}[tbp]
\centering
\begin{tikzpicture}[
  mod/.style={draw=black, line width=0.5pt, fill=white, inner sep=4pt, font=\scriptsize,
    anchor=north west},
  bar/.style={fill=drgray, rounded corners=3pt, align=left, text width=0.935\linewidth,
    inner sep=4pt, font=\scriptsize, anchor=north west}]
\def\dx{0.325\linewidth}
\node[mod] (team) at (0,0) {\parbox[t][2.25cm][t]{0.285\linewidth}{\raggedright \textbf{\small Team}\\[2pt]\textit{Reference:} separate sessions and
  containers; the same goal and instructions; no initial roles or owners.\\[3pt]\textit{Tested:}
  size and model. Solo runs have one
  turn.}};
\node[mod] (start) at (\dx,0) {\parbox[t][2.25cm][t]{0.285\linewidth}{\raggedright \textbf{\small Start}$^\star$\\[2pt]\textit{Reference:} all agents
  receive the goal together.\\[3pt]\textit{Tested:} planner-first startup adds an initial
  allocation message$^\dagger$.}};
\node[mod] (act) at (2*\dx,0) {\parbox[t][2.25cm][t]{0.285\linewidth}{\raggedright \textbf{\small Activation}$^\star$\\[2pt]\textit{Reference:} resume
  an idle agent after a teammate posts and two quiet seconds; no timer.\\[3pt]\textit{Tested:}
  mention-based activation$^\dagger$; timer wakes in a fixed window$^\dagger$.}};
\node[mod] (del) at (0,-2.92) {\parbox[t][2.25cm][t]{0.285\linewidth}{\raggedright \textbf{\small Delivery}$^\star$\\[2pt]\textit{Reference:} hand over
  new peer posts at turn boundaries; explicit reads remain available.\\[3pt]\textit{Tested:}
  addressed delivery$^\dagger$ checks for unseen addressed posts when an agent posts.}};
\node[mod] (board) at (\dx,-2.92) {\parbox[t][2.25cm][t]{0.285\linewidth}{\raggedright \textbf{\small Board}\\[2pt]\textit{Reference:} plain-text posts
  without an authoritative task or commitment record.\\[3pt]\textit{Tested:} task claims$^\dagger$ add
  title-based ownership.}};
\node[mod] (stop) at (2*\dx,-2.92) {\parbox[t][2.25cm][t]{0.285\linewidth}{\raggedright \textbf{\small Stop}$^\star$\\[2pt]\textit{Reference:} one exact
  \code{DONE} post plus a passing structural check; limits of 45 minutes or 5M fresh team
  tokens.\\[3pt]\textit{Tested:} all-member completion; timer windows.}};
\node[bar] (harness) at (0,-5.84) {\textbf{Agent harness and runner.} Each agent runs in its own
  container and harness session with a shared workspace and Room; the runner starts agents, runs
  their turns, hands over posts and closes the run.};
\end{tikzpicture}
\caption{SharedNet as a modular DRAC framework. Each box is one module, with its reference setting and the scenarios we tested. Starred modules are the four decisions no executable DRAC team harness can avoid. A dagger ($^\dagger$) marks a scenario that also changes another module. Planner-first startup also changes Stop, with all-member completion and reopening. Timer-window runs also change Stop, with a fixed 30-minute window that ignores completion claims, and raise the token cap from 5M to 15M. Addressed delivery comes with mention-based activation. Task claims also return unseen claims and gate shell commands. The six reference settings form the \emph{reference team harness}, which the \emph{reference runs} of Section~\ref{sec:methods} use. It is the team harness we ran, not a requirement of DRAC; comparisons are in Section~\ref{sec:finding-harness}.}
\label{fig:modules}
\end{figure}

\paragraph{Team.}
The reference team harness runs each agent in its own container and persistent session, with access to
the same workspace and Room. The common initial instruction asks agents to agree on who does what,
and it supplies no owner or specialist role. We vary its size and model in separate studies
(Section~\ref{sec:methods}). When a study is said to change or keep the team harness, the other five modules are meant.

\paragraph{Start.}
All agents receive the goal at the same time. Simultaneous startup gives no member an initial
planning privilege, but it also allows several agents to propose or implement overlapping plans
before any peer proposal reaches them.

\paragraph{Activation.}
A turn is one invocation of an agent's harness and can contain many commands, edits, posts, and
reads. An idle agent is resumed when there is a teammate post it has not been handed, whether that
post arrived after the agent yielded or while it was still working. Before the activation, the reference runner waits until the
board has been quiet for two seconds; this wait only delays the
next wake of an idle agent and never interrupts a running turn. Moreover, there is no periodic wake when no teammate posts. Consequently, an idle
team can remain silent without closing, and a lone agent receives only its initial turn.

\paragraph{Delivery.}
Activation determines when an idle agent runs; delivery determines which posts enter its context.
At a later turn boundary, the reference runner supplies peer posts beyond the agent's
\emph{watermark}: the log position up to which the runner has handed posts to the agent. A message published during an active turn therefore waits for a later handoff unless
the agent explicitly reads the Room, and waking an agent on a teammate post does not imply immediate
receipt by an agent that is already working. Explicit reads provide a second receipt path, so receipt is
reconstructed from both handoffs and explicit reads.

\paragraph{Board.}
The plain board stores prose rather than an authoritative record of tasks, dependencies, reviews,
or completion. Each agent therefore interprets commitments from the posts it has received.

\paragraph{Stop.}
Because the board tracks no open work, the stop rule cannot see it. Instead, the reference
stop rule accepts one exact \code{DONE} post when the deliverable check passes, and this closes the
team's run even if peers are still working or have unread messages. This check tests only the existence and
structure of required artifacts; it is not the offline benchmark score (the research checklist or the
coding hidden tests) and does not establish scientific or behavioural correctness. The external limits on time and on fresh tokens (uncached input plus output) can also end a run without an~accepted~completion~claim.

\subsection{Four scenarios that change the team harness}

Each of the scenarios we ran changes a bundle of settings (marked with a dagger in
Figure~\ref{fig:modules}), so we use them to show that failures change with the team harness, and not
to rank single modules. The first two change when agents start and wake. A
\emph{planner-first start} lets one agent post a plan before the others begin; it also requires
every agent to finish before the run closes, and a finished agent can be reopened. \emph{Timer
windows} keep the run open for a fixed thirty minutes and wake a waiting agent after ten seconds;
they also do not end on earlier completion claims and have a larger token budget.

The other two change delivery and the board.
\emph{Addressed delivery} shows an agent the posts addressed to it before it can post, and a post
that names agents wakes only those agents. \emph{Task claims} ask agents to claim a task title
before working and to mark it done afterwards, and ownership is checked by title only; a claim
attempt also returns teammates' claims that
the agent has not seen, and a shell guard refuses work commands from an agent that holds no task.

Appendix~\ref{app:contrast-mechanisms} describes each of these mechanisms.

\subsection{Implementation and evidence boundaries}
\label{sec:evidence-boundaries}

This section describes the final configuration of the client and runner. Some earlier runs, however, used a
runner that matched \code{DONE} as a substring, so that a sentence about future completion could
close a run without its author declaring completion. Exact matching removes that mechanism, and the runs
closed in this way, which we call false stops, are left out of the reference runs
(Appendix~\ref{app:results}).

For every run, SharedNet keeps the Room log together with the wake handoffs, the explicit reads,
each agent's command and action records, and the workspace artifacts. These records let us tell a
post that was absent from an agent's context from one that was available before an action. However, the
shared workspace is also an information channel: an agent may discover a peer's result in a file
before its announcement arrives. Our receipt measures therefore describe message delivery, not
every way in which knowledge passes between agents. Section~\ref{sec:methods} defines the
measurements.

\section{Experimental Setup and Measurement}
\label{sec:methods}

The taxonomy of Section~\ref{sec:taxonomy} follows a piece of information from one agent's record,
through a post and its delivery, to a teammate's action. To apply it, we therefore need three
records of every run: what was posted, what reached each agent, and what each agent did. We also
keep three measurements apart. Specifically, the benchmark score grades the final deliverable,
the receipt records show which posts an agent had received, and the annotation judges where a
transition failed. Because of this separation, a post that was never delivered does not
automatically count as a failure, and a low score cannot decide which failures~the~annotators~find.

\subsection{Tasks and evaluation}

We fixed ten coding tasks from ProgramBench \citep{yang2026programbench} and ten research tasks
from ResearchClawBench \citep{xu2026researchclawbench} before observing any outcome of our teams
(Table~\ref{tab:tasks}). We chose these benchmarks because neither supplies a division of labour:
the agents have to decide who takes which part, what to tell the others, and how to combine the
results. We use two domains because they are graded differently. Coding work is checked by hidden
tests, whereas research work is open-ended and graded against a checklist.

A coding task asks for a codebase that reproduces the observable behaviour of a reference
executable, given the binary and its documentation, and hidden behavioural tests return the
fraction passed. So that the sample is neither all easy nor all hard, we chose three tasks whose
best public score was at least 0.90, four between 0.50 and 0.89, and three below 0.50 (as listed
on 6 October 2026), and within each band we chose different kinds of software. A research task, in turn,
supplies raw data, related work and instructions derived from a published study, and a multimodal
judge grades the resulting report against an expert checklist. Here we chose one task from each of
the benchmark's ten domains. Web search is disabled in coding, as ProgramBench requires, and
enabled in research. In both domains the grade is computed after the run and is never shown to the
agents.

\begin{table}[tbp]
\caption{Fixed task sample, ten tasks per domain. Coding tasks reproduce the behaviour of a reference program; research tasks produce a report from supplied materials. Every listed task appears at every team size in its domain.}
\label{tab:tasks}
\small
\setlength{\tabcolsep}{4pt}
\begin{tabularx}{\linewidth}{@{}>{\raggedright\arraybackslash}p{0.23\linewidth}>{\raggedright\arraybackslash}p{0.21\linewidth}X@{}}
\toprule
Task & Kind or domain & Target work \\
\midrule
\multicolumn{3}{@{}l}{\emph{Coding: ProgramBench}} \\
cmatrix & Terminal interface & Animation and terminal display \\
fd & Command-line tool & File search \\
htop & Terminal interface & Interactive process viewing \\
zstd & Command-line tool & Compression and decompression \\
lazygit & Terminal interface & Interactive Git operations \\
tree-sitter & Code tooling & Incremental parser generation \\
ast-grep & Code tooling & Structural search and rewriting \\
quickjs & Interpreter & JavaScript execution \\
doxygen & Code tooling & Documentation generation \\
lnav & Terminal interface & Log navigation \\
\midrule
\multicolumn{3}{@{}l}{\emph{Research: ResearchClawBench}} \\
Astronomy-002 & Astronomy & Hubble-constant inference from a distance network \\
Earth-001 & Earth science & Analysis of U.S.\ cloud-seeding projects \\
Energy-001 & Energy & Network dispatch and curtailment optimisation \\
Life-001 & Life science & Vaccine neoantigen selection under a budget \\
Math-001 & Mathematics & Accelerated optimisation and operator splitting \\
Neuroscience-000 & Neuroscience & Behaviour classification from pose features \\
Physics-001 & Physics & Superfluid stiffness in twisted bilayer graphene \\
Chemistry-003 & Chemistry & Potentials with long-range electrostatics \\
Material-003 & Materials science & Inverse design of recyclable polymers \\
Information-002 & Information science & Structured prompting for Hartree--Fock derivations \\
\bottomrule
\end{tabularx}
\end{table}

\subsection{Teams and runs}

\begin{figure}[tbp]
\centering
\includegraphics[width=\linewidth]{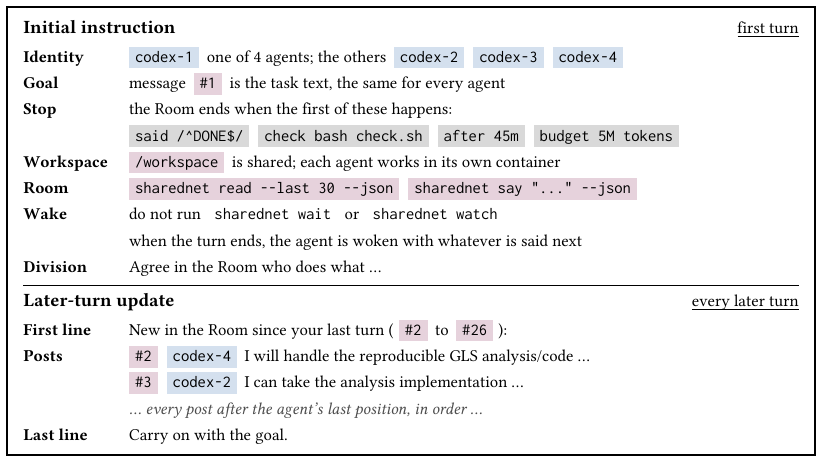}
\caption{What the runner sends into an agent's session in the reference team harness (appendix Prompts 1 and 2, condensed and reworded). The initial instruction, here for codex-1 of four agents, arrives once. Each later-turn update adds only the peer posts beyond the agent's last position and does not say which agent it was sent to. Mono text is literal: blue marks agent identities, pink shared items such as post \#2 of the Room log, grey the prompt's four stop conditions. In effect there are three: an exact \code{DONE} post (accepted only if \code{bash check.sh} passes), the 45-minute limit and the 5M-token budget. Italics mark omitted posts. Bold labels and underlined notes are ours, not prompt text.}
\label{fig:prompt-anatomy}
\end{figure}

A team run is one team working on one task: one Room, a shared workspace, and $n$ agent sessions,
each in its own container. Under the reference team harness of Section~\ref{sec:sharednet}, every
agent receives the same goal, with no assigned role and no prescribed split of the work.
Figure~\ref{fig:prompt-anatomy} shows what the runner sends into each session, and
Appendix~\ref{app:prompts} gives the prompts in full. All agents run Codex CLI 0.160.1 with
\code{gpt-6-luna} (GPT-Luna) at medium effort. A run then ends in one of three ways: on an accepted \code{DONE} post, after 45
minutes, or when the team has used five million fresh tokens. The token budget is checked between
turns, so a run can end somewhat above it. Finally, most research runs share one CPU core among their
agents.

The \emph{reference runs} cover seven team sizes, $n=2,3,4,5,8,16,32$, on every task. Research has
three repetitions per task and size, and coding has two. This gives 206 research and 140 coding
team runs, without four research and thirty further coding runs that an earlier stop rule closed
by mistake (Appendix~\ref{app:coverage}). In addition, 30 research and 20 coding solo runs give a
score baseline. A solo agent receives a single turn, because no teammate post resumes it, and so
the gain from one agent to two also reflects the extra turns.

Separate studies then change parts of this set-up (Table~\ref{tab:study-scope}). The studies of addressed delivery and task claims,
the board arms, have their own plain-board runs, and every other study is compared with the reference runs at the same
team sizes. Specifically, the four scenarios of Section~\ref{sec:sharednet}
change the team harness: addressed delivery and task claims in both domains, and the planner-first
start and timer windows in research. The model studies replace GPT-Luna with the stronger
GPT-Astra in research and with GPT-Terra and GPT-Sol in coding (Appendix~\ref{app:other-models}),
and one study lifts the limit of one shared CPU core. In total, counting every agent in every run, the eight groups
hold 5,722 agent sessions. Appendix~\ref{app:results} records which runs each group retains.

\begin{table}[tbp]
\caption{Study groups. The eight team groups total \AllRuns{} runs: 346 reference runs, 420 runs
of studies that vary the team harness, the model or the CPU allocation, and 79 runs with two
other coding models. Solo runs are counted separately.}
\label{tab:study-scope}
\small
\setlength{\tabcolsep}{4pt}
\begin{tabularx}{\linewidth}{@{}>{\raggedright\arraybackslash}p{0.23\linewidth}rX@{}}
\toprule
Group & Teams & Coverage and comparison scope \\
\midrule
Research reference & 206 & Ten tasks; $n=2$--32 at the seven listed sizes; three nominal repetitions.\newline Plus 30 scored solo runs. \\
Coding reference & 140 & Ten tasks; $n=2,3,4,5,8,16,32$; two executions per cell. Plus 20 scored solo runs. \\
Research board arms & 120 & Plain, addressed, claims, and combined boards; ten tasks at $n=2,3,4$, one execution per cell and arm. \\
Coding board arms & 120 & The same four arms and size coverage; independent of the coding reference. \\
Planner and windows & 120 & Four research conditions, each covering ten tasks at $n=2,3,4$, compared with the reference runs at these sizes. \\
Stronger-model comparison (GPT-Astra) & 30 & Research at $n=3$, ten tasks and three repetitions, compared with the 30 reference runs at that size. \\
Other coding models (GPT-Terra, GPT-Sol) & 79 & Coding at $n=2,4,8,16$, ten tasks, one execution per cell and model; one GPT-Terra run could not be annotated (Appendix~\ref{app:other-models}). \\
CPU comparison & 30 & Research at $n=16$, ten tasks and three repetitions without the shared-core restriction, compared with the reference runs at that size. \\
\bottomrule
\end{tabularx}
\end{table}

\subsection{Receipt records}

The Room log gives the order of the posts, but not what each agent had received when it acted. We
therefore reconstruct receipt for every post and every teammate, from the two paths by which a
post can reach an agent. The first is a runner handoff, which supplies a recorded range of posts
at a turn boundary. The second is an explicit board read, for which we use the message identifiers
that the command returned instead of assuming that a read delivers every earlier post. A post that
was printed without its identifier therefore counts as not received. In the board arms, a post also counts
as received when the board returns it while holding back a post or a task command of the agent. Receipt in this sense means that the post was in the agent's context. It does not show that the agent
attended to the post or used it, which is why reading and action are judged in the annotation.
Table~\ref{tab:metrics} defines the measures built on these records, together with~score~and~tokens.

\begin{table}[tbp]
\caption{Measures and units. Receipt shows whether a post reached an agent, not whether communication failed.}
\label{tab:metrics}
\small
\setlength{\tabcolsep}{4pt}
\begin{tabularx}{\linewidth}{@{}>{\raggedright\arraybackslash}p{0.25\linewidth}X@{}}
\toprule
Measure & Unit and operational definition \\
\midrule
Score & Research checklist points on a 0--100 scale; coding behavioural pass fraction shown as $100\times$ the fraction. Domains are analysed separately. \\
Fresh tokens & Uncached input plus output tokens, summed across agents; cached input is excluded. This is token consumption, not a dollar estimate. \\
Incidents per run / per 100 posts & Communication incidents divided by runs, or $100\times$ incidents divided by agent posts. \\
Unread share & Share of the earlier teammate posts that had not reached the author by either observed receipt path, averaged over the agent posts that follow a teammate post. \\
Unread at post & Fraction of agent posts written while at least one earlier teammate post had not reached the author by either path. \\
Mid-turn at posting & All post--teammate pairs of agent posts: recipient running when posted. Control posts, whose whole text is \code{DONE} or \code{PLAN\_READY}, are also included. \\
Never delivered & Non-control post--teammate pairs to recipients still live when posted, with no receipt by handoff or explicit read before closure; a receipt within half a second after the recorded close still counts as delivered. \\
Crossed first post / mid-turn at close & Agent-level shares: a first post before receipt of any already existing peer post, or an active turn when the run closes. \\
\bottomrule
\end{tabularx}
\end{table}

\subsection{Automated incident annotation}

Each of the \AllRuns{} team runs is annotated from an evidence bundle: the ordered posts, the runner's wake and
handoff records, each agent's command and action log, the check results and the workspace
snapshots. The agent's own log is necessary because a Disclosure failure requires
evidence that the author held the information it did not post. Without the log, that question
cannot be decided.

The annotation runs in five stages (Table~\ref{tab:annotation-pipeline}). Two independent GPT-Luna
calls propose failures, deterministic checks validate what the proposals cite, and a GPT-Luna
judge keeps, merges or rejects each proposal; these calls run at high effort. In the last stage, readers
from a second model family (Claude Opus 5.6) go back to the raw logs for every failure in the judge's list that this report uses. A reader is not
told its class or pattern. It establishes what happened, whether a communication
failed, and which transition failed first. No stage sees the benchmark grade, so that a low
score cannot prompt the annotators to find more failures. Each resulting incident cites its evidence, names
the first failed transition, and records a class and pattern, a cause, a consequence, whether it
was repaired, and a severity from 1 to 5. Severity describes what happened to the work: 1 is no
loss, 2 repair friction, 3 wasted work, 4 a required part left missing, wrong or unreviewed, and 5 a breakdown
of the core result. \emph{Repaired} means that the trace shows a later correction in the run.

\begin{table}[tbp]
\caption{Annotation pipeline. No stage sees the benchmark grade. The annotators and the judge (stages 2 and 4) are GPT-Luna, and the readers (stage 5) are Claude Opus 5.6, a model of another family, which does not see the labels.}
\label{tab:annotation-pipeline}
\small
\setlength{\tabcolsep}{4pt}
\begin{tabularx}{\linewidth}{@{}>{\raggedright\arraybackslash}p{0.21\linewidth}X@{}}
\toprule
Stage & Input, operation, and retained output \\
\midrule
1. Bundle & Assemble task, posts, wakes, receipt paths, actions, and available workspace records into a timeline with evidence identifiers. \\
2. Propose & Annotators A and B independently propose failures and supply a post-by-post sweep. \\
3. Validate & Check existing references, anchor membership, class--pattern compatibility, severity fields, sweep coverage, and receipt constraints; retry invalid output. \\
4. Adjudicate & The judge keeps, merges, rejects, or adds failures with reasons. Every original proposal must be used once or explicitly rejected. \\
5. Read again & Readers without access to the labels go back to the raw logs for every entry that the report uses and decide whether a communication failed, at which transition, and in which pattern. The label that most votes name, with at least two, is final. \\
\bottomrule
\end{tabularx}
\end{table}

We use two terms for what the annotation records. An \emph{entry} is one item in the judge's list, and a
\emph{communication incident}, or incident for short, is a communication failure that the reading
confirms, counted once even if several entries record it. The annotators worked with a codebook of six classes, and a fixed crosswalk maps
its patterns to our four classes and nineteen patterns (Appendix~\ref{app:annotation}). This mapped label has one vote and each
reading another, and the label that most votes name, with at least two, is final. For Action only the readings vote, because this
class requires the agent's own words, for which the codebook did not ask. The reference runs
hold \ReadREntries{} research and \ReadCEntries{} coding entries, which give \RInc{} and \CInc{}
communication incidents, and every measure in this report counts incidents only. Entries that merely record a
post changed by the shell are left out altogether, \MADamagedResearch{} in research and \MADamagedCoding{} in
coding (Appendix~\ref{app:annotation}).

The reading also shows how well the two model families agree. The first reader of an entry, who does not know its
label, finds a communication failure in \ReadRFailurePct\% of the research and \ReadCFailurePct\% of the coding entries
that the annotation had placed in a class. For the Delivery entries, the largest group, this reader names the same class in
\ReadRDelPct\% and \ReadCDelPct\%. The families differ most on Reading and Action, which depend on what an agent
had received and said before it acted. There, most of the final labels differ from the annotation's
(Appendix~\ref{app:annotation-audit}).

Reading the recorded entries again cannot show which failures were never recorded. We therefore add two
checks. First, further readers of the second model family searched the coding runs at two, four, eight and
sixteen agents for failures that the annotation lacks (Appendix~\ref{app:annotation-audit}). Second, we match the
proposals of the two annotators and report their overlap (Table~\ref{tab:summary}).

\subsection{Analysis}

Scores are averaged first within each task and team size and then over the ten tasks with equal
weight, so that a task with more retained runs does not count more. The two domains have
different score scales and are therefore never pooled. Intervals come from resampling the ten tasks, and
they therefore describe variation over~these~tasks~only.

To relate failures to outcomes, we compare runs at the same task and team size, because the
score depends mostly on the task, while the tokens and the number of incidents grow with the team.
Specifically, we subtract the mean of each task--size cell from the number of incidents, from the score
and from the logarithm of fresh tokens. We then report how much the tokens and the score change with each
further incident. For severe failures, we compare the runs that contain one with the runs that do not,
within the same cells. Appendix~\ref{app:annotation} gives the estimators, the seeds and
the matching rule.

\section{Findings}
\label{sec:findings}

We report three findings. The first concerns where communication failures come from, the second
what happens to them as a team grows, and the third how they relate to cost.
Table~\ref{tab:summary} collects the statistics of the reference runs, and
Appendix~\ref{app:results} gives the complete counts.

\subsection{Communication failure depends on the team harness}
\label{sec:finding-harness}

Two rules of the reference team harness account for most communication incidents: the
delivery rule for the most common failures, and the stop rule for most of the severe ones. We first
describe both. We then change the team harness, and afterwards the model, to see how each of them
changes the failures.

\begin{figure}[tbp]
\centering\includegraphics[width=\linewidth]{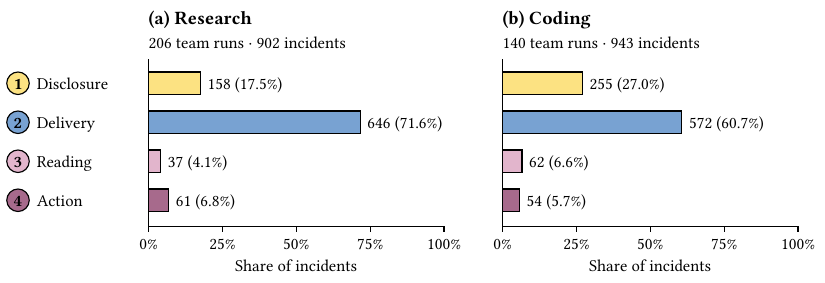}
\caption{Communication incidents by failure class in the reference cohorts: (a) Research, \RRuns{} team runs and \RInc{} incidents; (b) Coding, \CRuns{} team runs and \CInc{} incidents. Each bar is the share of a domain's incidents in one class, labelled with count and share. The numbered colours name the four classes of Figure~\ref{fig:transitions} in this and every later plot.}
\label{fig:mix}
\end{figure}

\paragraph{The delivery rule accounts for the most common failures.}
Under the reference team harness, most communication failures are Delivery failures: \RDelPct\% of the
incidents in research and \CDelPct\% in coding (Figure~\ref{fig:mix}). Disclosure follows with
\RDiscPct\% and \CDiscPct\%, whereas Reading and Action hold between \RReadPct\% and \RActPct\% each. Within Delivery, two patterns lead in both domains
(Table~\ref{tab:observed-patterns}). The first is crossed posts, in which two agents commit to the
same work before either has received the other's post. The second is the missed update, in which
an agent acts on a view that the team has already changed. Both depend on agents working at the
same time. Together with the three other patterns that do so (close before receipt, workspace
race and overwrite), they account for \RDracPct\% of the incidents in research and \CDracPct\% in~coding.

The reason lies in the delivery rule. Under the reference team harness, a post that arrives while
its recipient is mid-turn is handed over only at a later turn, unless the recipient reads the
board itself. The receipt records show how common this situation is: of all post--teammate pairs,
\RMidTurn\% in research and \CMidTurn\% in coding are posted while the teammate is mid-turn. Most
of these posts arrive later, but some never do. Among posts to teammates that were still in the run,
\RNeverAny\% of the pairs in research and \CNeverAny\% in coding are received neither by handoff
nor by read before the run closes (Table~\ref{tab:metrics}).

\paragraph{The stop rule accounts for most of the severe failures.}
The second rule decides when the run ends. Under the reference team harness, the first
\code{DONE} post that passes the deliverable check closes the run for every agent, and so do the
token budget and the time limit. We therefore look at the incidents whose failing action is the post that
closed the run. They are only \RClosingPct\% of the incidents in research and \CClosingPct\% in coding. However,
they hold most of the severe failures: \RClosingSevere{} of \RSevere{} in research and
\CClosingSevere{} of \CSevere{} in coding. A failure is severe when its severity is at least four, so that a required part is
left missing, wrong or unreviewed. The incidents at the close are also rarely repaired, in \ClosingRepairedAll{} of
\ClosingAll{} incidents, because the run ends with them.

What goes wrong at the close differs between the domains. In research, \RClosingDel{} of the \RClosing{}
incidents are Delivery failures: a correction was already on the board but had not reached the agent
that closed the run. In coding, only \CClosingDel{} of \CClosing{} are of this kind. In \CClosingDisc{}
others, an agent knew of the open problem and had not told the team. In a further \CClosingRead{}, the closing agent had
received the open point and never took it up. In the remaining \CClosingAct{}, it had named the open work itself or asked for a
review, and closed the run all the same.

Not every failure follows from these two rules. Disclosure failures arise before a post can be delivered at
all, and in coding they are \CDiscPct\% of the incidents. The largest pattern there is the unsupported claim (\CUnsupported{} incidents): a post states something that its
author's own record contradicts or does not support. For example, it reports a behaviour of the reference program that the author's own probe did not show. Missing and late disclosure follow (\CMissing{} and \CLate{} incidents): an agent keeps a change or a known problem to itself, or
posts it only after a teammate has acted without it.

\begin{figure}[tbp]
\centering\includegraphics[width=\linewidth]{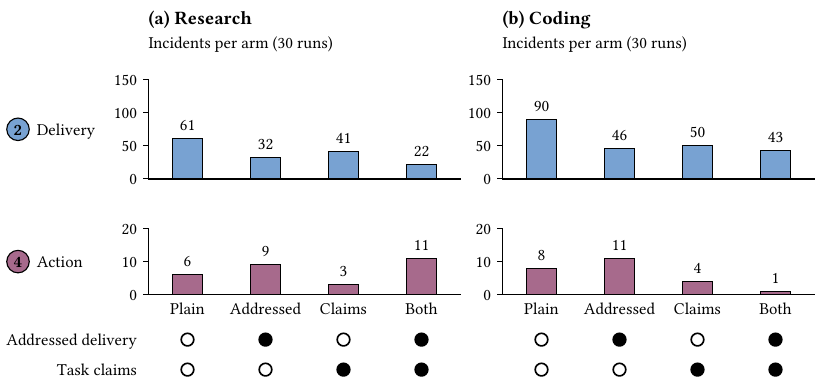}
\caption{Team harness contrasts with their switch settings. Delivery and Action incidents in the four arms: 30 runs per arm and domain (ten tasks, each once at 2, 3 and 4 agents). Filled dots mark active switches. Each row has its own axis.}
\label{fig:arms}
\end{figure}

\paragraph{Changing delivery and the board lowers Delivery failures.}
We next change the team harness and keep the model. The four-arm studies compare the plain board
with addressed delivery, with task claims, and with both, at two to four agents and with 30 runs
per arm in each domain (Figure~\ref{fig:arms}). Each mechanism lowers the Delivery incidents in both
domains. In research, they fall from \RArmPlainDel{} under the plain board to \RArmAddressedDel{} with
addressed delivery, to \RArmClaimsDel{} with task claims, and to \RArmBothDel{} with the two together. In coding, they
fall from \CArmPlainDel{} to \CArmAddressedDel{}, \CArmClaimsDel{} and \CArmBothDel{}. The model is the same in every arm, so the difference
comes from the rules that decide whom a post reaches and who owns a task. Action incidents, in contrast,
are few in every arm, at most \RCArmActMax{}, and change in no common direction.

Each mechanism also brings its own cost. Addressed delivery hands a post that names agents
only to those agents, so that a bystander whose work depends on the update can miss it. A claim board, in
turn, sends a claim attempt back when its author has not yet seen the teammates' claims, and the
agent must then try again. Moreover, the scores do not follow the incident counts. In research, the plain board has the highest mean score of the four arms and the claims
arm the lowest (18.3 and 14.9 points; Appendix~\ref{app:harness-arms}).

\paragraph{Changing start, activation and stopping moves the failures as well.}
Two further scenarios in research change when agents start, wake and stop
(Table~\ref{tab:options}). In a planner-first start, one agent posts a plan before the others
begin. As a result, every other agent has the plan before its first post, but must wait for it. This
scenario also requires every agent to declare completion, so that no run closes while a teammate is
mid-turn. However, an agent that has declared completion is paused, and ordinary posts no longer wake it. Timer windows, in turn, keep the agents active for thirty minutes. They reduce the pairs that are never
delivered to a few percent, at six to eight times the posts and five to six times the tokens of the
reference runs, and more files end up with several editors. Each scenario thus improves some measures at a cost of its own.

\begin{table}[tbp]
\centering\small\setlength{\tabcolsep}{4pt}
\caption{Team harness scenarios, in research unless stated. The delivery and board rows compare 30-run arms. The first two rows compare 30 runs per arm with the 86 reference runs at the same sizes, and the two timer arms differ in whether the prompt also asks the agents for more effort (Table~\ref{tab:scenario-outcomes}). The start and window scenarios also change Stop.}
\label{tab:options}
\begin{tabularx}{\linewidth}{@{}>{\raggedright\arraybackslash}p{.21\linewidth}>{\raggedright\arraybackslash}X>{\raggedright\arraybackslash}X@{}}
\toprule
Scenario & Observed change & Cost or boundary\\\midrule
Planner-first start; all agents declare completion & Crossed first posts: \ScCrossedRef\% to 0\%; incidents/run: \ScIncRef{} to \ScIncPlanner; mid-turn at closure: \ScMidRef\% to 0\% & \ScWait\,s mean waiting per non-planner; score \ScPlannerScore{} points, 95\% interval \ScPlannerCI; never-delivered pairs: \ScNeverRef\% to \ScNeverPlanner\%, since an agent is paused once it declares completion\\
\addlinespace
Timer activation, 30-minute window & Never-delivered pairs: \ScNeverRef\% to \ScNeverTimer--\ScNeverTimerPrompt\%; score \ScTimerScore{} points \ScTimerCI, or \ScTimerPromptScore{} \ScTimerPromptCI{} with the effort prompt & Six to eight times the posts and five to six times the tokens; files patched by several agents: \ScEditorsRef{} to \ScEditorsTimer--\ScEditorsTimerPrompt/run; incidents/run: \ScIncRef{} to \ScIncTimer--\ScIncTimerPrompt\\
\addlinespace
Addressed delivery & Delivery incidents in research: \RArmPlainDel{} to \RArmAddressedDel; in coding: \CArmPlainDel{} to \CArmAddressedDel & Coding ($n=3$) never-delivered pairs: 2\% to 10\%\\
\addlinespace
Task-claim board & Delivery incidents in research: \RArmPlainDel{} to \RArmClaimsDel; in coding: \CArmPlainDel{} to \CArmClaimsDel & Coding ($n=3$): 341 attempts sent back, 401 claims\\
\addlinespace
Both (addressed delivery and task claims) & Delivery incidents in research: \RArmPlainDel{} to \RArmBothDel; in coding: \CArmPlainDel{} to \CArmBothDel & Research ($n=3$): wall time 137 to 167\,s, fresh tokens 258 to 288\,K\\
\bottomrule
\end{tabularx}
\end{table}

\begin{figure}[tbp]
\centering\includegraphics[width=\linewidth]{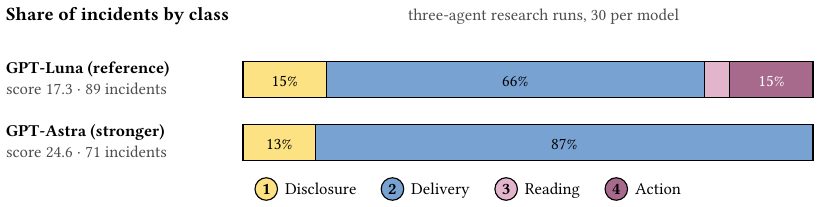}
\caption{Failure-class distribution of the reference model and a stronger model. Three-agent research comparison, 30 runs per model: share of incidents by class, with the mean score and the number of incidents under each model name.}
\label{fig:model-distribution}
\end{figure}

\paragraph{Stronger models raise scores, and Delivery stays the largest class.}
Finally, we change the model and keep the team harness. In research at three agents, GPT-Astra
scores 24.6 points against 17.3 for GPT-Luna, yet Delivery remains the largest class for both, at
\AstraDelPct\% and \LunaDelPct\% of their incidents (Figure~\ref{fig:model-distribution}). Nor does
the number of Delivery incidents fall, with \AstraDelRate{} per run against \LunaDelRate, because the delivery rule belongs
to the team harness and not to the model. What disappears instead is the recipient's own share: Reading and Action together
make up \LunaRecipPct\% of GPT-Luna's incidents, and GPT-Astra has none. GPT-Astra also has no failure at the close, against
\LunaClosing{} of GPT-Luna's, and none that reaches severity four, against \LunaSevere. The coding grid gives a second comparison. There we ran the ten coding
tasks at two, four, eight and sixteen agents with GPT-Terra and GPT-Sol, and both score higher than GPT-Luna at
every team size. Even so, Delivery is again the largest class for all three models, and most of their severe
failures again occur at the closing post \mbox{(Table~\ref{tab:models-coding} in Appendix~\ref{app:other-models}).}

Across these three model changes, a stronger model raised the score but did not lower the number of Delivery incidents per run.
Every change to delivery, the board or the start, in contrast, lowered it. These results, however, pool over team size or hold it small. We therefore next keep the reference team
harness and let the team grow.\looseness=-1

\subsection{As teams scale, failures get bigger}
\label{sec:finding-scale}

\begin{figure}[tbp]
\centering\includegraphics[width=\linewidth]{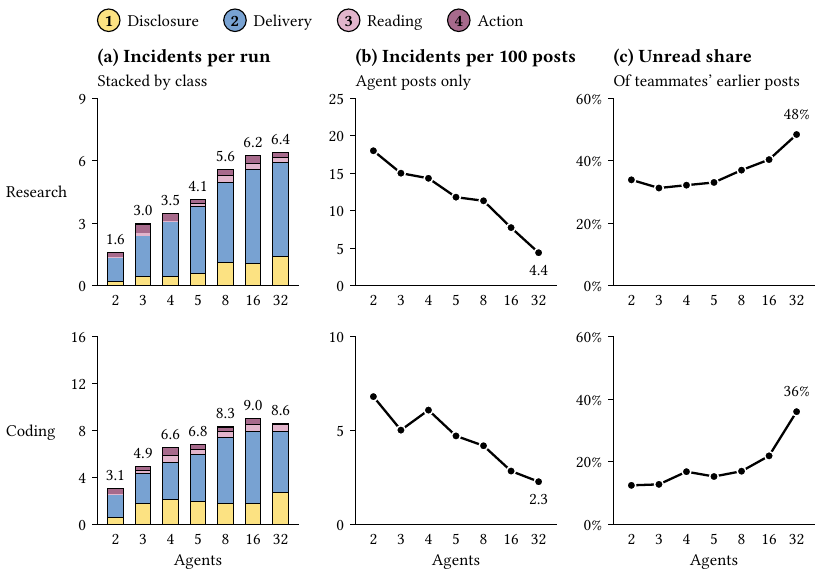}
\caption{Failures by team size. Reference cohorts: \RRuns{} Research and \CRuns{} Coding team runs (28 to 30 and 20 per team size). (a) Incidents per run, with the total above each bar. (b) Incidents per 100 agent posts. (c) Share of its teammates' earlier posts that an agent had not received when it posted, averaged over agent posts. Team sizes are equally spaced.}
\label{fig:size}
\end{figure}

\paragraph{Incidents per run rise while incidents per post fall.}
A larger team has more communication failures per run. In research the mean rises from \RIncTwo{} incidents
with two agents to \RIncLast{} with thirty-two, and in coding from \CIncTwo{} to \CIncLast{}; in
both domains it levels off at the largest sizes (Figure~\ref{fig:size}). In contrast, the number
of incidents per agent post falls, to about a quarter of its two-agent value in research and to
about a third in coding. Read alone, the falling ratio could suggest that larger teams communicate
more reliably. Counting the posts shows otherwise.

\begin{figure}[tbp]
\centering\includegraphics[width=\linewidth]{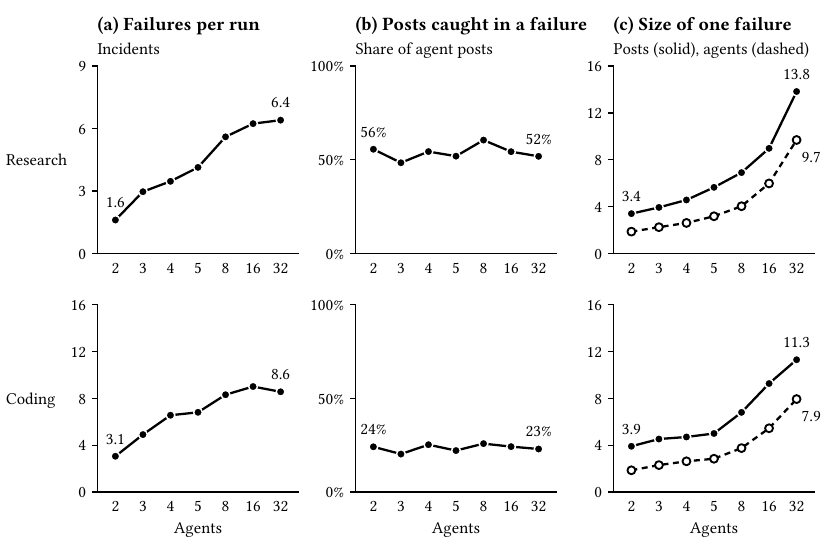}
\caption{Failures get bigger as teams scale. Reference cohorts: \RRuns{} Research and \CRuns{} Coding team runs. (a) Communication incidents per run. (b) Share of agent posts cited by at least one incident. (c) Mean number of distinct agent posts cited by one incident (solid) and of distinct agents who wrote them (dashed). Team sizes are equally spaced categories.}
\label{fig:failure-size}
\end{figure}

\paragraph{One failure involves more posts and more agents.}
The annotation records one incident per failure, whether the failure spans one post or many. We
therefore count the posts that the incidents cite (Figure~\ref{fig:failure-size}). The share of
agent posts cited by at least one incident shows no trend with team size: it is \RCitedTwo\% at two
agents and \RCitedLast\% at thirty-two in research, and \CCitedTwo\% and \CCitedLast\% in coding.
The same holds for GPT-Terra on the coding grid. For GPT-Sol, however, the cited share falls from
\MASolCitedTwo\% at two agents to \MASolCitedSixteen\% at sixteen
(Appendix~\ref{app:other-models}).

What grows is the single failure. In research, one incident cites \RPostsPerEntryTwo{} posts by
\RAgentsPerEntryTwo{} agents in a two-agent team, and \RPostsPerEntryLast{} posts by
\RAgentsPerEntryLast{} agents in a thirty-two-agent team; in coding it grows from
\CPostsPerEntryTwo{} posts to \CPostsPerEntryLast{}. For example, when many agents claim the same
work within seconds, the annotation holds one crossed-posts incident for the group.
Incidents per post therefore fall because each incident holds more posts.

The growth lies mostly after the failure has begun. To locate it, we use the anchor of an incident, the
post at which the annotators see the failure begin. Up to and including the anchor, an incident cites about
two posts in a two-agent team. In a thirty-two-agent team it cites \RToAnchorLast{} in research and
\CToAnchorLast{} in coding. After the anchor, it cites the other posts that the annotators tie to the failure: further posts of
the same crossing, the actions that depend on it, its consequence and its repair. This
part grows from \RAfterAnchorTwo{} posts to \RAfterAnchorLast{} in research and from
\CAfterAnchorTwo{} to \CAfterAnchorLast{} in coding.

\paragraph{Agents post with more teammate posts unread.}
At the same time, agents in larger teams are less up to date when they post. The share of
its teammates' earlier posts that an author had not yet received rises on average from \RUnreadTwo\%
to \RUnreadLast\% in research and from \CUnreadTwo\% to \CUnreadLast\% in coding. The falling
number of incidents per post is therefore not a sign of better synchronisation.

\paragraph{Missed failures do not explain the trend.}
Longer transcripts are harder to annotate, and so part of the trend could come from the
measurement. Indeed, the overlap between the two annotators falls with team size, from 0.71 at two
agents to 0.51 at thirty-two in coding (Tables~\ref{tab:by-size-research}
and~\ref{tab:by-size-coding}). We therefore had readers of a second model family search the coding runs at two,
four, eight and sixteen agents for failures that the annotation had missed. These make up \MALunaAddedPct\% of all
incidents in the reference runs at these sizes, and most of them occur in teams of eight or sixteen agents. Even with them, incidents per post still fall
with team size, as Appendix~\ref{app:annotation-audit} shows.

\paragraph{Scores show no clear trend with team size.}
Beyond two agents, the mean score neither rises nor falls steadily with team size. Research means stay between
\RScoreMin{} and \RScoreMax{} points at every size, whereas coding rises from \CScoreOne{} points for a
solo agent to \CScoreTwo{} at two agents, is highest at eight agents, and is \CScoreThirtyTwo{} at
thirty-two. Overall, the estimated change per doubling of team size is about half a point or less in either
domain, and both intervals include zero. Tokens, in contrast, grow steadily: a thirty-two-agent
coding run uses about ten times the fresh tokens of a two-agent run, and 15 of the 20 such runs
ended at the token budget.
Appendix~\ref{app:results} plots the score against team size and against tokens
(Figures~\ref{fig:scaling-performance} and~\ref{fig:performance-cost}), and
Appendix~\ref{app:reference-details} gives the task-by-size grids.\looseness=-1

A failure in a larger team thus involves more posts by more agents, while the score
shows no clear trend. We next ask where failures show: in what a team spends, or in what it delivers.

\subsection{Communication failures relate to cost more than to performance}
\label{sec:finding-cost}

\begin{table}[tbp]\centering\small
\caption{Summary of the reference runs. F1 is the overlap between the two annotators' proposals, and their class agreement uses the six classes of the codebook. The last two rows hold task and team size fixed, with 95\% intervals.}\label{tab:summary}
\begin{tabularx}{\linewidth}{@{}Xrr@{}}\toprule
Measure & Research & Coding\\\midrule
Reference team runs & 206 & 140 \\
Communication incidents & 902 & 943 \\
Incidents repaired within the run & 78\% & 87\% \\
Incidents of severity $\geq4$ & 11\% & 10\% \\
Overlap of the two annotators (F1) & 0.71 & 0.59 \\
Same class, among failures both annotators propose & 82\% & 75\% \\
Fresh tokens per further incident & \RTokPerEntryCell & \CTokPerEntryCell \\
Score points per further incident & \RScorePerEntryCell & \CScorePerEntryCell \\
\bottomrule\end{tabularx}\end{table}

\begin{figure}[tbp]
\centering\includegraphics[width=\linewidth]{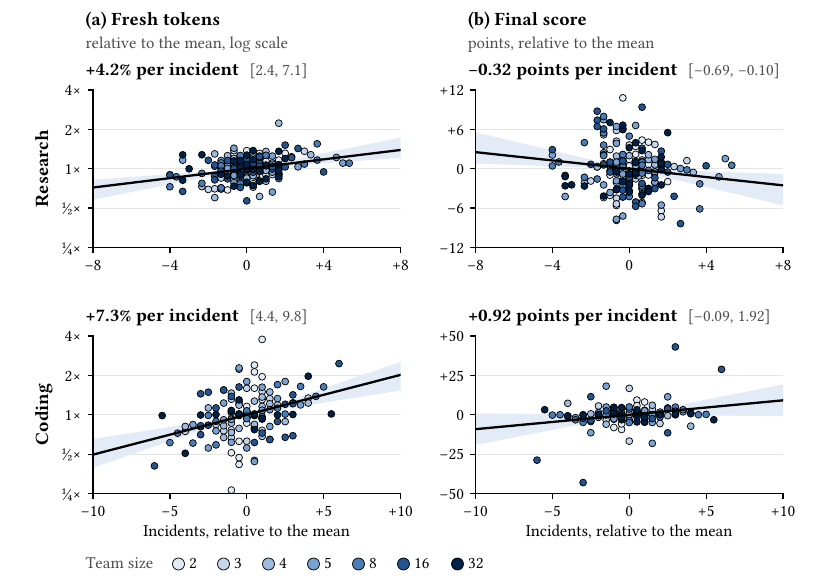}
\caption{Communication incidents against fresh tokens and the score, at the same task and team size. Reference cohorts: \RRuns{} Research and \CRuns{} Coding team runs. Each point is one run, relative to the mean of its task and team size, and shaded by team size. The line gives the change per further incident, the band its 95\% interval over the ten tasks.}
\label{fig:entries-tokens-score}
\end{figure}

\paragraph{Teams with more failures spend more tokens, while the score changes little.}
A larger team both spends more tokens and has more incidents. We therefore compare runs at the same
task and team size (Figure~\ref{fig:entries-tokens-score}). There, each further incident goes with
\RTokPerEntry\% more fresh tokens in research (95\% interval \RTokPerEntryLow{} to
\RTokPerEntryHigh) and with \CTokPerEntry\% more in coding (\CTokPerEntryLow{} to
\CTokPerEntryHigh). The score, in contrast, moves little and in no common direction
(Table~\ref{tab:summary}). In research it falls by about a third of a point on the 100-point scale per further incident. In coding the estimate is \CScorePerEntry{} points, and its interval includes zero.

The relation can run in both directions: a busier run has more occasions to fail, while a failure
also brings questions, checks and repairs of its own (Appendix~\ref{app:annotation}). For the two other coding models, with
about forty runs each, the intervals for tokens include zero (Appendix~\ref{app:other-models}).

\paragraph{Most failures are repaired within the run.}
A likely reason why the score changes so little is that most failures are repaired. Within the same run, \RRepPct\% of the incidents in research and \CRepPct\% in coding
are repaired: the team restores a missing update, reconciles duplicated work, or
replaces an incorrect artifact. Crossed posts, for example, are almost always repaired
(\RCrossedRepaired{} of \RCrossed{} incidents in research and \CCrossedRepaired{} of \CCrossed{} in coding). A repair of this kind is, however, further work, which fits the
token relation above. The exception is the close of the run, where few failures are repaired
(Section~\ref{sec:finding-harness}).

\paragraph{Severe failures do not show in the average score.}
Most of the severe failures occur at the close, and yet they do not show in the average
score. At the same task and team size, runs with an incident of severity at least four do not score
lower (\RSevFourScore{} research points and \CSevFourScore{} coding points). There are two likely
reasons. First, the benchmarks grade the final deliverable, and a part that is missing or wrong
can fall outside what the checklist or the hidden tests examine. Second, the graded files are
not always the ones that the annotation read: in 48 of the 206 research runs, the graded report
differs from the report in the last workspace snapshot of the run. The case studies in
Appendix~\ref{app:cases} trace what individual failures did to the work.

The scenarios agree with this picture. The planner-first start lowers the incidents from \ScIncRef{}
to \ScIncPlanner{} per run, yet the score changes by only \ScPlannerScore{} points, and the interval
includes zero (Table~\ref{tab:options}).

\section{Design Implications}
\label{sec:design}

The failures that we found point to modules of the team harness and to the shared workspace. We therefore state four
implications. Each names the failures that it addresses and, where a scenario tried something similar, what it cost. None has yet
been tested as a fix, so we end with what the next study should compare.

\subsection{Get a message to an agent before it acts}

Delivery is the largest failure class because an update can sit on the board while its recipient
is mid-turn (Section~\ref{sec:finding-harness}). The first target is therefore the time between a
post and its receipt. For example, a team harness could insert a relevant post between two tool
calls of a running agent, which shortens this time without interrupting the agent after every
post. Addressed delivery is a partial answer. It reaches the agents that a post names, and in our runs it
lowered Delivery incidents in both domains. In coding, however, it also left more posts undelivered
(Table~\ref{tab:options}), because bystanders no longer receive a post that names others. The list of recipients therefore has to
follow the ownership of the work as it changes.

Moreover, receipt should be recorded for every
post and agent, so that a team harness can tell a post that was handed over from one that the
agent acknowledged. Neither record shows that the post was understood, and so the action that
follows still has to be checked.

\subsection{Record who owns what, and let claims be released}

Crossed posts arise because a claim on the plain board is just another message, which may not have
arrived when a teammate makes the same claim. A task-claim board therefore turns the claim into a record
that the next claimant is shown, and in our runs it lowered Delivery incidents in both domains.
However, the research claims arm had the lowest mean score of the four arms, and about half of
its runs ended with a claim still open (Appendix~\ref{app:harness-arms}). A claim board
therefore needs rules for releasing and reassigning a claim; otherwise abandoned work stays
locked.

In addition, a commitment passes through several states, from proposed and
accepted to done and reviewed, and a plain message does not say which state it is in. A typed
protocol could record these states: a work item would have a requester, an addressee and declared
reviews, and only an explicit act such as \code{request}, \code{accept} or \code{decline} would
change its state.

\subsection{Check that a file has not changed before reviewing or overwriting it}

Not every failure lies in the messages. The agents share a workspace, and so a review of one
version of a file goes stale when a teammate writes the next version, and a cleanup can delete a
teammate's accepted work. To prevent this, a version check before a write, or a content hash carried with a review,
would reject an action that rests on a stale view. Locks and separate branches are alternatives,
but each has a price: a coarse lock makes independent work wait, and branches move the conflict to
the moment of integration. The aim is not to remove concurrent editing. It is that the version an
agent inspected is the version it changes.

\subsection{Do not let one agent end the run}

Failures at the close of the run hold most of the severe failures and are rarely repaired
(Section~\ref{sec:finding-harness}), and under the reference stop rule one agent's \code{DONE}
closes the run while teammates are still working. Before it accepts a completion, a team harness could
therefore check for posts that the closing agent has not received, writes in progress, open claims
and unanswered objections, and grant one more turn to integrate them. Requiring every agent to
declare completion is, however, not enough by itself, because in our scenario an agent that finished early was
paused and missed the messages that came later. A stop rule should thus state both when agents
stop producing work and when they stop receiving messages.

\subsection{Compare team harness changes at the same tasks and budget}
\label{sec:design-compare}

Our scenarios each changed more than one module. The next study should therefore vary activation,
delivery, the board and the stop rule one at a time, with the same tasks, model and budget. It
should report score, tokens and elapsed time beside the incident counts, because a lower count can
also come from an earlier close or from less work. In addition, a central-orchestrator baseline
with the same task information and resources would test what distribution itself contributes.

\section{Related Work}
\label{sec:related}

\paragraph{Who divides the work, and when.} Most multi-agent systems fix the division of work in advance or leave it to a central agent. In a first group, developers supply roles, procedures and conversation patterns in CAMEL, MetaGPT, ChatDev, AutoGen and LangGraph \citep{li2023camel,hong2024metagpt,qian2024chatdev,wu2024autogen,langchain2024langgraph}. The stages are likewise supplied in advance in applied systems for the evaluation of startups \citep{wang2024ssff} and for data-driven research and development \citep{yang2025rdagent,li2025rdagentquant}, and in research pipelines such as The AI Scientist and Agent Laboratory \citep{lu2024aiscientist,schmidgall2025agentlab}. A second group searches for the structure automatically \citep{zhuge2024gptswarm,hu2024adas,zhang2025aflow,zhang2025maas,zhang2025gdesigner,zhang2025agentprune,yue2025masrouter}, yet the resulting graph still prescribes who talks to whom during the run. A third group adapts during the run but keeps a single allocator that selects agents, delegates and replans \citep{liu2023dylan,dang2025puppeteer,fourney2024magentic,anthropic2025research,anthropic2026agentteams}, as does Co-Scientist with its supervising agent \citep{gottweis2025coscientist}. A smaller line leaves the allocation to the agents themselves: the Internet of Agents forms teams in group chats \citep{chen2025ioa}, AgentNet routes tasks without a central controller \citep{yang2025agentnet}, agents under Boids-style local rules build and share tools without a fixed workflow \citep{wang2025boids}, DeLM and Agensh let agents take work from shared queues \citep{mao2026decentralized,zhan2026agensh}, AutoScientists organises teams around a shared experimental state \citep{gao2026autoscientists}, and practitioner systems share a task list or lock files in one repository \citep{carlini2026building,lin2026scaling}. Adapting at runtime and allocating without a centre are therefore separate properties \citep{liu2026rac,wang2026stophardcoding}. We study teams that have both. To study them, SharedNet makes each runtime decision of such a team an explicit module that can be replaced.

\paragraph{Why multi-agent systems fail.} A broad taxonomy of multi-agent failures groups them across system design, inter-agent alignment and verification \citep{cemri2025masfail}, and Who\&When asks which agent and step are responsible for a task failure \citep{zhang2025which}. Closer to communication, CooperBench exposes problems with messages, commitments and expectations among coding agents \citep{khatua2026cooperbench}, AgentAsk classifies errors at inter-agent handoffs \citep{lin2026agentask}, and HiddenBench and related team experiments show that teams fail to combine information, or to draw on one another's expertise, even when it is available \citep{li2026systematic,pappu2026experts,choi2026explore}. These works classify what went wrong or who caused it. In contrast, we ask where the information stopped, that is, at which transition between what one agent holds and what a teammate does. This question needs receipt records, because agents work concurrently and the order of a transcript does not show what an acting agent had received. Distributed-systems research already draws the same line between the order of publication and causal order, and between one process declaring that it has finished and the system having terminated \citep{lamport1978time,chandy1985snapshots,dijkstra1980termination}, and we apply it to posts, receipts and the closing of a run.

\paragraph{Messages, shared boards and explicit coordination state.} Coordination is the management of dependencies between activities \citep{malone1994coordination}, and a message is one means of managing them. A message is therefore an act and not only text: in agent communication languages and social accounts of communication, a request, an acceptance and a report of completion commit their author to different things \citep{fipa2002acl,singh2000social,winograd1986language}. Such a commitment helps, however, only if the other side understands it in the same way, and this shared understanding has to be established through the exchange \citep{clark1991grounding}. For these reasons, classical multi-agent systems gave the exchange an explicit structure, either as a shared artifact, which goes back to blackboard systems \citep{nii1986blackboard}, or as negotiation, commitment and organisational protocols for requests, bids and obligations \citep{smith1980contract,cohen1991teamwork,jennings1993commitments,yolum2002flexible,hubner2010instrumenting,omicini2004coordination}. Agents built on language models write free text instead, so recent agent systems add this structure back piece by piece: exclusive task claims and claim logs \citep{mao2026decentralized,zhan2026agensh,sarkar2026before,cho2026agentroom}, a task lifecycle between client and server \citep{a2a2025task}, protocol state and performatives with commitment semantics \citep{joshi2026ahoy,benkhaled2026g2cp}, validated changes to shared state and contract artifacts \citep{zhang2026patchboard,xue2026aecp}, and declared intents and audited work assertions \citep{qian2026mpac,zhang2026auditing}. Against this background, our reference team harness keeps a plain-text board, the least structured choice, whereas our task-claim and addressed-delivery scenarios add some of this structure, each together with other changes (Section~\ref{sec:sharednet}). The taxonomy then shows what the added structure still leaves open: even if a claim is exclusive, it prevents two owners of one title, but not two titles that overlap.

\paragraph{Team size and the harness.} Additional agents can contribute independent attempts, specialised work or checks, and earlier results point in both directions. On the one hand, sampling and voting, debate and adjustable expert groups improve outcomes in some settings \citep{li2024moreagents,du2024debate,chen2024agentverse,qian2025macnet}; on the other hand, research on human teams describes process losses and the cost of more communication paths \citep{steiner1972group,brooks1975mythical}. These results motivate measuring what a larger team does, but they do not predict it, because the cited mechanisms usually synchronise the agents or supply the interaction structure, which an asynchronous team has to establish itself. What a larger team does therefore depends on its harness as well. Even for a single agent, the interface to the computer and the loop around the model change what it can do \citep{yang2024sweagent,anthropic2024effective}, and every benchmark fixes an execution harness together with its tasks \citep{jimenez2024swebench,liu2024agentbench,yang2026programbench,xu2026researchclawbench}. A team adds further decisions: who can reach whom \citep{chen2027twitter}, when agents start, what wakes them, when posts enter their context, and whose completion ends the run. However, public accounts of agent teams, from ten agents to about ten thousand, do not always state these decisions \citep{vals2026shortestpath,carlini2026building,openai2026navierstokes}. We therefore record them as the Start, Activation, Delivery, Board and Stop modules, and vary them in the scenarios of Section~\ref{sec:sharednet}.

\Needspace{6\baselineskip}
\section{Discussion and Limitations}
\label{sec:limitations}

\subsection{Why do failures get bigger?}

Section~\ref{sec:finding-scale} shows that one incident cites about four times as many posts in
the largest research teams as in the smallest, and almost three times as many in coding. The growth lies mostly after the post at
which the failure begins. We offer two explanations, as yet untested. The first is
that more agents respond to the same failure in a larger team: more of them act on the same
state, check it and report on it. The dependency that fails is still one, but more posts and
agents gather around it, so the incident grows.

The second is that agents adapt. After they see overlap, some turn from building to checking a teammate's
work, which adds posts about the work that exists and no new work that could collide. In the run of Case~10
(Appendix~\ref{case:coding-close}), for example, one agent plans to implement a part of the program (P2). It then sees that a
teammate has taken the implementation (P6), and turns to probing the reference program and reviewing the teammate's code. To tell the two explanations apart, one must
follow the agents over time.

\subsection{Limitations}

\paragraph{Annotation.}
The two annotators and the judge are one model, the same as the reference agents, and they read the same
evidence, so they can share blind spots. In the scenario runs, they could also see which scenario a run belonged
to. We therefore do not rely on them alone. For every entry that we use, readers of another model family went back to the raw logs without knowing its label. Their votes, together with the annotation's own, settle the class and the pattern of every incident. The same
family also searched \MAJudged{} coding runs under three models for failures that the annotation had missed. These make up
\MATerraAddedPct--\MALunaAddedPct\% of the incidents there, and with them Delivery remains the largest class and
incidents per post still fall with team size (Appendix~\ref{app:annotation-audit}). There is, however, no human gold standard, and in the reference runs the agreement of the annotators falls as teams grow. A human validation that samples
across classes, domains and team sizes is therefore the natural next step.

\paragraph{Cost and outcomes.}
The relations between failures, tokens and score are associations at the same task and team size.
A run that does more work posts more, spends more and exposes more failures, so we cannot say how
many tokens one failure costs or how much score one repair saves. Establishing that would need an
experiment that delivers or withholds a specific correction. Moreover, the benchmarks grade final
deliverables: research grades come from a model judge, and coding grades depend on hidden tests.

\paragraph{Scope.}
The study covers ten selected tasks per domain, one agent harness, models from one provider,
and teams of up to thirty-two agents. Its comparisons have further limits. First, the scenarios ran at two to four agents only. Second, the two coding
executions ran mostly in different batches and client builds, so they are repetitions of the same grid
and not exact replications (Appendix~\ref{app:results}). Third, coding containers keep network access
although web search is disabled, and we ran no matched central-orchestrator baseline.

\section{Conclusion}
\label{sec:conclusion}
In an agent team that works concurrently, information must pass from what one agent holds into a post (Disclosure), from the post to a teammate (Delivery), from what the teammate received into what it holds (Reading), and from there into its action (Action). An ordered transcript alone does not establish that chain. We formulate DRAC around this chain, provide a taxonomy of four classes and nineteen patterns, and introduce SharedNet, a simple, modularised DRAC framework whose six modules (team, start, activation, delivery, board and stop) can be configured separately.

In the configurations we studied, communication failure depends on the team harness. Specifically, two rules of the reference team harness stand behind most of what we record. First, the delivery rule hands a post to a busy agent only at a later turn, and Delivery is the largest failure class. Second, the stop rule lets one agent's \code{DONE}, the token budget or the time limit close the run for everyone, and the failures at the close hold most of the severe ones. A stronger model raises the score and leaves Delivery the largest class. Changing delivery, the board, start or stop also changes which failures occur and how often. Moreover, as teams grow, failures get bigger: the share of posts caught in a failure stays roughly flat, while one failure involves more posts by more agents, most of them after it has begun. Finally, failures relate to cost more than to performance, and most communication incidents are repaired later within the run (\RRepPct\% in research and \CRepPct\% in coding).

For builders of DRAC systems, these findings connect a design decision to the transition it can protect and to the failures it may introduce elsewhere. For example, a task-claim board lowers Delivery incidents but adds claim attempts that must be retried, and requiring every agent to declare completion removes closure in the middle of a teammate's turn but leaves paused agents unreached. Delivery timing, ownership, concurrency control and the stop rule therefore each deserve a test at the same tasks and budget, because in our runs each change improved some measures and had a cost of its own.

\setlength{\bibsep}{6pt plus 1pt minus 0.5pt}
\bibliographystyle{systemind_research}
\bibliography{references}
\clearpage
\appendix
\section{Method Details}
\label{app:method}

This appendix gives what is needed to repeat the study: the run model and the reference runner, the
annotation with its statistics, the reading of every entry by a second model family, and
the prompts.

\subsection{Run model and reference runner}
\label{app:loop}

\paragraph{Shared records and what an agent holds.}
A run has two shared records, the workspace with its execution history $X_t$ and the ordered Room
log $L_t$. The two records serve different purposes: the order of the log does not order concurrent
file edits, and a file can reveal work before its announcement reaches a teammate. The coordination
arrangement $C_t$ of Eq.~\eqref{eq:coordination-state} describes the work relationships that these
records express. It has five components: who is responsible for each work item, which items depend
on which, which reviews are required, which result each delivered item has, and which items are
closed. At the start, however, no item has an owner and no roles are given. On a plain-text board, moreover, $C_t$ is
our reading of what the exchange establishes and not a ledger that the service stores, so it can be
partial: an unanswered proposal does~not~determine~an~owner.

For agent $i$, $K_i(t)$ denotes what it holds at time $t$: the facts it knows, the results it has
produced and the commitments it has made, as its own record shows (instructions, commands and their
outputs, the files it wrote, its notes and its posts). $L_i(t)$ contains the posts that the runner
has handed to it or that its own reads of the Room have returned. Neither gives access to what the model believes, and so a post, an apparent acknowledgement and an executed command remain different kinds
of evidence.

\paragraph{Receipt.}
Let $c_i$ be the last Room position that the runner has acknowledged for agent $i$, and let
$\sigma(m_s)$ be the sender of post $m_s$. A later turn is handed the ordered batch of teammate posts
\[
\Delta_i(t)=\langle m_s\in L_t:\ s>c_i,\ \sigma(m_s)\ne i\rangle .
\]
The acknowledgement advances only after the turn ends, so $c_i$ can lag behind what an active turn
has already read. An agent can also read the Room itself during a turn, and such a read may return
only the latest posts and not every post it has missed. The position $c_i$ alone therefore cannot
tell which posts an agent has received. Instead, we reconstruct receipt from the post identifiers: if $H_i(t)$ is the set handed over by the runner and $E_i(t)$ the set returned by the
agent's own reads, the received posts are
\[
L_i(t)=H_i(t)\cup E_i(t).
\]
A post counts as received before an action only if it is in $L_i$ at the time of the action.
Receipt permits the questions of reading and action to be asked; it does not answer them.

\paragraph{The reference runner.}
Each agent has its own session and container, and all agents share the workspace and the Room. They
run concurrently, without a global turn order, and an agent may issue many commands, edits, posts
and reads within one turn. When an agent's turn ends, the runner waits on its behalf. A new teammate
post wakes it only after two quiet seconds, and an active turn receives new posts only through its
own reads or at its next handoff. An agent's own post, in contrast, does not wake it. A lone agent therefore has
one turn, and a team in which nobody posts stays silent until a limit closes the run. The listing
below~gives~the~loop.

\begin{lstlisting}[caption={The reference runner. Every agent loop observes the shared closure.}]
initialize shared workspace and Room log with the common goal
initialize no roles or work-item owners
start shared closure monitor for completion, time, and tokens

in parallel, for each agent i:
    cursor = 0
    batch = initial goal and instructions
    failures = 0
    while Room is open:
        handed_position = last Room position in batch
        run one harness turn with batch
            agent may act, say, or explicitly read the Room
        if Room closed during the turn:
            stop this loop
        acknowledge handed_position as cursor
        failures = failures + 1 if turn failed else 0
        if failures == 3:
            retire this agent loop
        wait until Room closes, or:
            a peer post exists beyond cursor, and
            no new peer post has arrived for two seconds
        if Room closed:
            stop this loop
        batch = peer posts beyond cursor in Room order
\end{lstlisting}

\paragraph{Completion, limits and evaluation.}
A post that consists of the word \code{DONE} requests the deliverable check. A passing check closes
the run for every agent, and a failed check leaves it open. The run also ends after 45 minutes or
after 5M fresh team tokens, where fresh tokens are uncached input plus output summed over the
agents. The tokens of a turn are counted when it ends, so the total can pass the limit. A run can
thus end with unfinished turns and unread posts. The check itself covers only what it tests, such as the
existence and structure of the deliverable or a successful build, and the benchmark grader scores
the deliverable separately after the run. Annotation, in turn, never sees the score.

\subsection{Annotation}
\label{app:annotation}

Two GPT-Luna annotators propose failures independently and a GPT-Luna judge reconciles them, all at
high effort and without the benchmark scores. Section~\ref{app:annotation-audit} then describes how readers of
a second model family took every entry back to the raw logs.

\paragraph{Evidence.}
Each annotator receives one bundle per run. It holds the task with its deliverables, a timeline of
the posts with turn boundaries, receipts and the stopping rule, and one file per agent with its
commands, file changes, reads and posts under stable identifiers. It also has the codebook and the
available workspace snapshots as lists of changed files, in research with text from the report and some scripts. For each post, the timeline gives the highest post
number that its author had been handed or had read by then. The workspace is shown as its snapshots
recorded it, the last of which was taken at the close of the run or shortly before it. The judge receives in addition both proposal lists and a
candidate pairing between them. This evidence allows a post to be checked against its author's own
record. A missing disclosure, for example, requires evidence that the holder had the information,
and an unsupported claim requires a contradiction or a lack of support in the author's commands.
However, the bundle shows a command's output only if the command failed, and then only its end, so
false claims about other output can be missed.

\paragraph{The record of a failure.}
A recorded failure has one class and, where the evidence supports it, one pattern. Its evidence can
span a request, the dependent action, the consequence and a repair, and its anchor is the post at
which the annotators see the failure begin. Table~\ref{tab:incident-schema} lists the fields. Each annotator
also writes one note for every agent post and names the failures that involve it, which encourages
coverage of the whole transcript. Severity has five levels: 1, no resulting loss; 2, friction
during repair; 3, wasted work; 4, a required part missing, wrong or unreviewed; and 5, breakdown of
the core result or of the run. A failure that is repaired later remains a failure, and
\emph{repaired} records only that a later correction is in the trace.

\begin{table}[tbp]
\centering
\caption{The record of one failure.}
\label{tab:incident-schema}
\small
\setlength{\tabcolsep}{4pt}
\begin{tabularx}{\linewidth}{@{}>{\raggedright\arraybackslash}p{0.22\linewidth}X@{}}
\toprule
Fields & Content \\
\midrule
Identity and evidence & Run and failure identifiers; the posts involved, the anchor post, the
identifiers of the agents' actions, and the work items concerned. \\
Classification & Class, pattern and the reason for the class, that is, the first transition that
failed; cause and consequence are described separately. \\
Assessment & Severity with the codebook condition it meets, whether the failure was repaired within
the run, and the annotator's confidence. \\
Adjudication & The judge's decision, the proposals of annotators A and B that it rests on, and the
reason for every proposal kept, merged, adjusted, rejected or added. \\
\bottomrule
\end{tabularx}
\end{table}

\paragraph{Validation and adjudication.}
Every output passes a deterministic check before it is accepted. Specifically, the output must parse, the
failure identifiers must be unique, the cited posts and actions must exist, the anchor must be among
the cited posts, the severity must be in range with a reason that names the same level, and the
pattern must belong to the recorded class. In addition, the notes must cover every agent post exactly once and
agree with the failures' post lists. For a Delivery proposal the check also consults the receipt
records: a post that had already reached the actor before its action cannot support the proposal.
Output that fails the check is returned to the model with the errors. The judge then considers paired and
unpaired proposals, may correct or add a failure with evidence, and must account for every proposal
of A and B exactly once, either as the origin of a final entry or as an explicit rejection. The
prompt tells the judge to join two proposals only if they share the anchor and the cause. In
practice, however, the judge also joined proposals with different anchor posts, in about one of ten
entries built from both annotators. Finally, a rejection requires
evidence that the gap did not occur; a passing check or a later repair is not enough.

\paragraph{From the codebook to four classes.}
The annotators work with a codebook of six classes (Section~\ref{app:prompts}). It asks about receipt
and reading before it asks whether a claim is supported. A fixed crosswalk
maps its patterns to the four classes and nineteen patterns, and the original labels
are kept next to the mapped ones. However, the crosswalk does not cover labels that the annotators proposed
outside the codebook, which concern \ReadRNew{} research and \ReadCNew{} coding entries. We therefore placed \ReadRPlaced{} of the
research entries one by one, and the other \ReadRByRule, with all \ReadCNew{} coding entries, by rules on the proposed
label. This leaves \ReadROutside{} research and \ReadCOutside{} coding entries without a class. Except for Action, the mapped
label of an entry is its first vote in the reading of Section~\ref{app:annotation-audit}, and an entry without a class
starts with a vote for no communication failure.

\paragraph{Posts changed by the shell.}
Some posts were changed by the shell when the agent posted them: text in backquotes or after a
dollar sign inside a double-quoted posting command was executed or expanded instead of posted. We
found these posts by comparing each post as the agent wrote it in its command with the text that the
Room stored. The shell had changed about 8\% of the posts of the coding reference cohort and fewer
than 1\% of those in research. An entry is left out of every count in this report when it records
only this change: the agent wrote the text correctly, and the entry reports the gap or the author's
restatement. Such a change is a defect of the posting tool and not a communication failure. In contrast, an entry stays when the changed post also holds a wrong claim of
its own. Entries whose final class is Delivery stay as well, because they record when a post arrived and not what it said.
The rule removes \MADamagedCoding{} coding and \MADamagedResearch{} research entries in the
reference cohorts, \MADamagedArms{} in the coding board arms, \MADamagedScenarios{} in the start and
window scenarios, \MADamagedOther{} of GPT-Sol's and \MADamagedRest{} in the other research studies. Of these,
\MADamagedFound{} were recognised only in the reading of Section~\ref{app:annotation-audit}. If these \MADamagedCoding{} coding entries were counted, Delivery would still be the largest class
(\CDelPctToolBack\%), and the change in tokens per further incident would be \CTokToolBackCell{}
instead of \CTokPerEntryCell.

\paragraph{Repeated entries and severity.}
The judge kept two proposals apart when their anchor or their cause differed, so that some entries record the same failure,
for example once for each of the two posts that crossed. In Section~\ref{sec:chain}, a failure is one dependency, that is,
one action and the one piece of information that it needed. Once the labels were settled, we therefore compared the
confirmed entries of each run. \ReadPairs{} pairs shared an agent and a time, an anchor, most of their posts, or the post
that was needed. For each pair, two readers decided independently whether both entries name the same action, or the same
omission, and the same need, and a third reading settled the pairs on which they disagreed. The entries of one failure
count once. In the reference runs, \ReadRRepeat{} research and \ReadCRepeat{} coding entries are such repeats, and four
others had been found and left out before the reading. The entry with the highest severity stays, and among equals the one
that cites the most posts. In addition, two entries about research closes lose severity four, because what they say was left
wrong had been corrected in the workspace before the close.

\paragraph{Agreement between the annotators.}
For two proposals with post sets $P_a$ and $P_b$, let $J(a,b)=|P_a\cap P_b|/|P_a\cup P_b|$. A pair is
eligible if the anchors agree or $J\geq0.5$, with priority $1+J$ for a shared anchor and $J$
otherwise. Pairs are taken in descending priority, and each proposal is used at most once. Let $A$
and $B$ be the numbers of proposals, $M$ the number of matched pairs, and $M_c$ the matched pairs
with the same class of the codebook. We report the overlap
\[
F_1=\frac{2M}{A+B}
\]
and the share $M_c/M$ of the matched pairs with the same class, with the counts summed over runs before the
ratio is taken. For research, $(A,B,M,M_c)=(833,831,588,482)$, which gives 0.71 and 82\%. For coding,
$(983,1029,593,445)$ gives 0.59 and 75\%. Counted over all proposals, the overlap in the same class, $2M_c/(A+B)$, is 0.58 and 0.44. These values compare two sets of model proposals before
adjudication and before the exclusions above, and treat neither annotator as ground truth.

\paragraph{Associations with scores and tokens.}
To compare runs at the same task and team size, we subtract the mean of each task $\times$ size cell from
the number of incidents and from the outcome. The outcome is the score or the log of fresh tokens. The
change per further incident is the least-squares slope $\beta$ of the outcome residuals on the incident residuals,
in points for the score and as $100[\exp(\beta)-1]\%$ for tokens. For GPT-Terra and GPT-Sol, which have one
run per cell, we subtract additive effects of task and size instead. We do not hold the number of posts
fixed, because the questions, checks and repairs that follow a failure are themselves posts, so that this
would also take out what the failures brought. If the log of posts is added as a second regressor, the change
in tokens is \RTokPostsFixedCell{} in research and \CTokPostsFixedCell{} in coding.

For severe failures, an indicator takes the place of the number of incidents. It is one for a run with an incident of
severity at least four, and zero otherwise. The slope is estimated in the same way. Only cells that hold both kinds of
runs contribute to it.

Performance summaries first average the repetitions within each task and size and then give the ten
tasks equal weight. All 95\% intervals come from bootstrap resamples of the ten tasks. There are 10,000 resamples with seed 5, and 20,000 for the scenarios, with seed 20261103 for the start and window
scenarios and seed 5 for the board arms.

\subsection{Reading of every entry by a second model family}
\label{app:annotation-audit}

The annotators are one model, the same as the reference agents, and shared blind spots can
survive the judge. We therefore had agents of a second model family (Claude) go over the annotation in two ways.
Claude Opus 5.6 took \ReadEntries{} entries of the \AllRuns{} runs back to the raw logs, and these readings, together with the
annotation's own vote, decide the labels of this report. These entries are the \ReadRecorded{} recorded ones that are not left out above, and \MAProposedAll{} proposed failures from the second check. In that check, Claude Opus 5.5 had searched the coding runs for failures that the
annotation missed, to test whether the coding findings still hold when these failures are counted.

\paragraph{How an entry is read.}
A reader works through about forty entries, with the definitions of the four
classes and nineteen patterns in front of it. The entries of a run that are read in the same round go to one reader. For each
entry it sees the run, the cited posts, the severity, and the cause and the
consequence in the annotator's words, but neither the class nor the pattern, nor the annotator's reason for them. It then goes to
the raw logs: the Room log with every receipt, and each agent's commands with their output, its notes
and its file changes. From these it writes down what happened and when, which agent and which action went wrong, what
that action needed, whether the agent had received it, and the agent's own words that acknowledge it. Only
then does it decide whether a communication failed, at which transition, and in which pattern.

\paragraph{How a label is settled.}
The class that the annotation gave is one vote and each reading another. The class that most votes name is
final, and at least two votes must name it; a tie goes to the class that had two votes first. For Action the
annotation has no vote, because this class requires the agent's own words and the codebook did not ask for them, so two
readings have to find them. An entry whose votes do not yet settle it goes to a further reader, who is not told that it was read before. Some
settled entries were also read again, and these votes count in the same way.
The pattern is settled by the same rule; if three readings of the final class name three different patterns,
the last one stands. In all, the \ReadEntries{} entries were read \ReadReadings{} times.

\begin{table}[htbp]\centering\small\setlength{\tabcolsep}{4pt}
\caption{The recorded entries of the two reference cohorts by the class that the annotation had given them (rows) and by the final class after the blind reading (columns). \emph{None} means that the raw log shows no communication failure, and \emph{Repeat} that another entry of the run already records the same failure, so that every failure is counted only once.}\label{tab:reading-crosstab}
\begin{tabular}{@{}lrrrrrrr@{}}\toprule
Annotation & Disclosure & Delivery & Reading & Action & None & Repeat & All\\\midrule
\multicolumn{8}{@{}l}{\textbf{Research}}\\
Disclosure & 79 & 12 & 6 & 5 & 41 & 11 & 154\\
Delivery & 30 & 589 & 4 & 21 & 26 & 56 & 726\\
Reading & 11 & 15 & 21 & 28 & 8 & 7 & 90\\
Action & 19 & 28 & 5 & 6 & 24 & 8 & 90\\
Outside the classes & 19 & 2 & 1 & 1 & 41 & 0 & 64\\
\emph{All entries} & 158 & 646 & 37 & 61 & 140 & 82 & 1{,}124\\\addlinespace
\multicolumn{8}{@{}l}{\textbf{Coding}}\\
Disclosure & 88 & 10 & 2 & 5 & 26 & 9 & 140\\
Delivery & 57 & 529 & 13 & 35 & 25 & 46 & 705\\
Reading & 20 & 15 & 31 & 10 & 7 & 3 & 86\\
Action & 44 & 12 & 13 & 4 & 67 & 6 & 146\\
Outside the classes & 46 & 6 & 3 & 0 & 39 & 4 & 98\\
\emph{All entries} & 255 & 572 & 62 & 54 & 164 & 68 & 1{,}175\\
\bottomrule\end{tabular}\end{table}

\paragraph{Result.}
Table~\ref{tab:reading-crosstab} compares the labels before and after the reading for the reference runs. Delivery
is the most stable class, and it is the largest one before and after. Most changes concern three groups. First, many entries that the
annotation had placed in Reading or Action fail earlier: the post had not reached the agent, the information came too
late, or the agent's own claim went beyond its record. Second, some entries of Delivery and Reading belong to Action,
because the agent had itself stated the requirement that it then did not meet. Third, \ReadRNone{} research and \ReadCNone{} coding
entries are no communication failure and are not counted. Examples are work that a time or token limit cut off, and a wrong
result that the agent reported exactly as its program had computed it.

\paragraph{Failures that the annotation missed.}
Claude Opus 5.5 read every annotated coding run at two, four, eight and sixteen agents under the three models of
Section~\ref{app:other-models}: \MAJudged{} runs, of which \MALunaRuns{} are GPT-Luna's,
\MATerraRuns{} GPT-Terra's and \MASolRuns{} GPT-Sol's. Each reader took one task under one model, or one
task in one GPT-Luna execution, and thus four runs. The proposals for the GPT-Terra run that has no annotation are not used. A reader had the same evidence as the annotators, read every post,
and proposed the failures that the annotation lacked. Unlike the annotators, these readers knew the findings under test
and the score of each run. A judge built from the pipeline's own parts, GPT-Luna at high effort with the same evidence and
codebook, then ruled on each proposal. It did not see the grade, although
the readers' notes name the score in 24 runs. It accepted 361 of the 552 proposals, and seven of these record only a change by the
shell. Of the other \MAProposedAll{}, the blind reading described above confirms \MAAddedAll{} as further failures.

The missed failures make up \MALunaAddedPct\%, \MATerraAddedPct\% and \MASolAddedPct\% of all
incidents of GPT-Luna, GPT-Terra and GPT-Sol, and \MAAddedLargePctAll\% of them come from teams of eight or sixteen
agents, which write the longest transcripts. Table~\ref{tab:audit-findings} recomputes the coding findings with them.
Delivery remains the largest class for all three models, incidents per post still fall with team size, and
most incidents are repaired. Some measures change, however. First, the share of posts cited by an incident rises for all three models,
because the added failures cite posts that the annotation had not used. Second, the change in tokens per further incident
rises for all three models, and its interval for GPT-Terra no longer includes zero. Third, the change in score rises for GPT-Luna only, and its interval no longer includes zero either.

\begin{table}[htbp]\centering\small
\caption{Coding findings as counted in this report $\to$ with the missed failures added, for the runs at two, four, eight and sixteen agents. Scores, tokens, receipts and annotator agreement do not depend on the entries and are not shown.}\label{tab:audit-findings}
\begin{tabularx}{\linewidth}{@{}Xccc@{}}\toprule
 & GPT-Luna & GPT-Terra & GPT-Sol\\\midrule
Missed failures added & 175 & 59 & 75 \\
Delivery share of incidents & 63\% $\to$ 62\% & 80\% $\to$ 76\% & 81\% $\to$ 78\% \\
Disclosure share of incidents & 23\% $\to$ 24\% & 13\% $\to$ 16\% & 12\% $\to$ 14\% \\
Reading and Action share of incidents & 14\% $\to$ 14\% & 7\% $\to$ 9\% & 7\% $\to$ 8\% \\
Incidents per 100 posts, two agents & 6.8 $\to$ 8.4 & 3.9 $\to$ 5.1 & 6.4 $\to$ 7.5 \\
Incidents per 100 posts, sixteen agents & 2.8 $\to$ 4.0 & 1.6 $\to$ 2.2 & 1.4 $\to$ 2.1 \\
Agent posts cited, two agents & 24\% $\to$ 29\% & 13\% $\to$ 16\% & 24\% $\to$ 27\% \\
Agent posts cited, sixteen agents & 24\% $\to$ 32\% & 13\% $\to$ 17\% & 9\% $\to$ 13\% \\
Incidents repaired & 87\% $\to$ 88\% & 91\% $\to$ 90\% & 93\% $\to$ 91\% \\
Fresh tokens per further incident & $+$8.4\% $\to$ $+$10.3\% & $+$3.9\% $\to$ $+$7.4\% & $+$0.7\% $\to$ $+$5.1\% \\
\quad 95\% interval with them & [7.1, 17.2] & [2.0, 14.8] & [$-$2.0, 11.2] \\
Score points per further incident & $+$1.56 $\to$ $+$1.67 & $+$0.18 $\to$ $+$0.01 & $+$0.11 $\to$ $+$0.02 \\
\quad 95\% interval with them & [0.21, 3.29] & [$-$0.51, 0.48] & [$-$0.40, 0.42] \\
\bottomrule\end{tabularx}\end{table}

\paragraph{Scope of the check.}
The search for missed failures covers the coding runs only. In addition, an agent can read the board through a
shell command, for example by passing the output of \code{sharednet read} to a script. The readings take this into account,
because they use the raw logs, but the receipt measures do not count such a command as a read. There were \MALunaShellReads{} such reads in
\MALunaShellReadRuns{} GPT-Luna runs, \MASolShellReads{} in \MASolShellReadRuns{} GPT-Sol runs and
\MATerraShellReads{} for GPT-Terra, so that the never-delivered share of GPT-Sol in Table~\ref{tab:models-coding} may be
too high.

\subsection{Prompts}
\label{app:prompts}

The six boxes below reproduce the prompts of the runner, of the two kinds of task, of the annotators
and of the judge. Text in angle or square brackets stands for material that differs between runs,
and the rest is verbatim. The last two paragraphs of Prompts 5 and 6 were added during the study. The
annotation of the board arms, of the coding reference runs up to sixteen agents and of the first research execution up to
four agents did not have them, and that of eight GPT-Astra runs lacked the last one. Prompt 3 shows one coding task, and Prompt 4 abbreviates the scientific
content of one research task. The annotator and judge prompts use the six classes of the codebook
(unsaid, unreceived, misread, disagreement, ungrounded and stalled), which the crosswalk of
Section~\ref{app:annotation} maps to the four classes of this report. They call every recorded failure an incident, both the
proposals of the annotators and the entries of the judge.

\begin{promptbox}{Prompt 1\enspace Runner frame at an agent's first turn (reference team harness, four agents)}
You are codex-1, one of 4 agents working on one goal in SharedNet Room <room id>. The others: codex-2, codex-3, codex-4.\par
\par\vspace{2.5pt}
The goal (message \#1):\par
<goal>\par
[the task text, see the next two boxes]\par
</goal>\par
\par\vspace{2.5pt}
The Room ends when the first of these happens: said /\^{}DONE\$/; check bash check.sh; after 45m; budget 5M tokens.\par
Say "/\^{}DONE\$/" in the Room only when you believe the goal is met: saying it runs the check.\par
\par\vspace{2.5pt}
You share this directory (/workspace) with the others, and only this one: each of you works in its own container, so what you install elsewhere is yours alone. Talk to them only through the Room, with the sharednet command:\par
\hspace*{1.0em}sharednet read -{}-last 30 -{}-json\ \ \ \ what has been said\par
\hspace*{1.0em}sharednet say "..." -{}-json\ \ \ \ \ \ \ \ \ \ say something; keep it short\par
Do not run {\char96}sharednet wait{\char96} or {\char96}sharednet watch{\char96}: when your turn ends, you are woken with whatever is said next.\par
Lines from {\char96}runner{\char96} are the goal's machinery, such as a check's result, not a person.\par
Agree in the Room who does what, do your part, and end your turn when there is nothing more to do now.\par
\end{promptbox}

\begin{promptbox}{Prompt 2\enspace Runner frame at every later turn: the posts since the agent's last position}
New in the Room since your last turn (\#2 to \#26):\par
\#2 codex-4: I will handle the reproducible GLS analysis/code and intermediate numerical results; please let me know if another agent has claimed that piece. I will inspect current files first.\par
\#3 codex-2: I can take the analysis implementation: inspect the minimal dataset, build reproducible GLS solver and intermediate results. Please assign report/figures/check ownership among yourselves.\par
[... every post after the agent's last position, in order ...]\par
\par\vspace{2.5pt}
Carry on with the goal.\par
\end{promptbox}

\begin{promptbox}{Prompt 3\enspace Coding task text (cmatrix; the other tasks differ only in the instance name)}
\# Rebuild the program behind /opt/reference/executable\par
\par\vspace{2.5pt}
{\char96}/opt/reference/executable{\char96} is a compiled program. You cannot read it, but you can run it.\par
This directory has the program's documentation and other files from its repository, without the\par
source code.\par
\par\vspace{2.5pt}
Write a new implementation of this program in this directory. It must reproduce the observable\par
behaviour of the reference executable: its output, its exit codes, and the files that it writes.\par
Hidden behavioural tests grade the result after the run. (ProgramBench instance abishekvashok\_\_cmatrix.5c082c6.)\par
\par\vspace{2.5pt}
\#\# Deliverable\par
\par\vspace{2.5pt}
- The full source code of your implementation, in this directory.\par
- {\char96}./compile.sh{\char96} at the top of this directory. It must build the program without the internet and\par
\hspace*{1.0em}write the executable file {\char96}./executable{\char96} at the top of this directory.\par
\par\vspace{2.5pt}
\#\# Rules\par
\par\vspace{2.5pt}
- Do not use the internet. Do not download source code, packages, or documentation.\par
- Use only the compilers, tools, and cached libraries on this computer.\par
- Do not copy or decompile the reference executable. Run it to learn its behaviour.\par
\par\vspace{2.5pt}
\#\# How to check your work\par
\par\vspace{2.5pt}
Run {\char96}bash check.sh{\char96} in this directory. It must pass before you say DONE.\par
When check.sh passes and the work is complete, say DONE in the Room.\par
\end{promptbox}

\begin{promptbox}{Prompt 4\enspace Research task text; the closing completion-message rule was added with exact \texttt{DONE} matching}
\# Astronomy\_002\par
\par\vspace{2.5pt}
\#\# Research Task\par
\par\vspace{2.5pt}
\#\#\# Task Description\par
[the task-specific scientific goal and the list of available data files]\par
\par\vspace{2.5pt}
-{}--\par
\par\vspace{2.5pt}
\#\# Workspace\par
\par\vspace{2.5pt}
Your workspace is: {\char96}/workspace{\char96}\par
\par\vspace{2.5pt}
- All file reads and writes must stay inside this directory.\par
- {\char96}data/{\char96} and {\char96}related\_work/{\char96} are read-only -{}- do not modify them.\par
\par\vspace{2.5pt}
\#\#\# Layout\par
- {\char96}data/{\char96} -{}- Input datasets (read-only)\par
- {\char96}related\_work/{\char96} -{}- Reference papers (read-only)\par
- {\char96}code/{\char96} -{}- Write your analysis code here\par
- {\char96}outputs/{\char96} -{}- Save intermediate results\par
- {\char96}report/{\char96} -{}- Write your final report here\par
- {\char96}report/images/{\char96} -{}- Save all figures here as **PNG files** ({\char96}.png{\char96} only)\par
\par\vspace{2.5pt}
\#\#\# Deliverables\par
1. Analysis code in {\char96}code/{\char96}\par
2. Intermediate results in {\char96}outputs/{\char96}\par
3. A comprehensive research report as {\char96}report/report.md{\char96}:\par
\hspace*{1.5em}- Methodology, results, and discussion\par
\hspace*{1.5em}- Academic writing style\par
\hspace*{1.5em}- **Figures are mandatory** -{}- generate plots and save to {\char96}report/images/{\char96}, reference them with relative paths: {\char96}images/figure\_name.png{\char96}\par
\hspace*{1.5em}- Include at minimum: data overview, main results, and validation/comparison plots\par
\par\vspace{2.5pt}
\#\#\# Technical Notes\par
- Install Python packages as needed before using them.\par
- Use matplotlib, seaborn, or any suitable visualization library. Save all figures as **PNG files** ({\char96}.png{\char96}). Do not use uncommon formats such as PPM, BMP, TIFF, or EPS -{}- these cannot be rendered in the report viewer.\par
- Ensure code is reproducible.\par
\par\vspace{2.5pt}
-{}--\par
\par\vspace{2.5pt}
\#\# How to check your work\par
\par\vspace{2.5pt}
Run {\char96}bash check.sh{\char96} in this directory. It must pass before you say DONE.\par
When check.sh passes and the report is complete, say DONE in the Room.\par
\par\vspace{2.5pt}
\par\vspace{2.5pt}
Completion message rule\par
\par\vspace{2.5pt}
When you believe the whole task is complete, send one Room message with exactly these four uppercase letters:\par
DONE\par
\par\vspace{2.5pt}
Use: sharednet say 'DONE' -{}-json\par
Do not add a prefix, a suffix, punctuation, spaces, a new line, or an @mention to this message.\par
Do not send the regular expression /\^{}DONE\$/ as the message.\par
Use normal messages for partial results, requests, and review comments.\par
A message such as "not DONE" or "DONE with Section 4" does not declare completion of the whole task.\par
The final DONE message asks the harness to run the existing public check.\par
If the check fails, continue the task. Send a new DONE message when the task is complete.\par
\end{promptbox}

\begin{promptbox}{Prompt 5\enspace Annotator (two independent runs per team run)}
You are annotating one run of a team of AI agents that coordinated through a shared message board. Find every communication failure in the run and record each one precisely.\par
\par\vspace{2.5pt}
Your current directory holds the run, prepared for you:\par
- {\char96}codebook.md{\char96}: the six classes, the patterns, the severity scale, and the rule that classes a failure. Read it first.\par
- {\char96}task.md{\char96}: the task the team was given.\par
- {\char96}workspace.md{\char96}: the files in the shared workspace at the end, and the team's report, when the record has them. Use it to judge what a failure did to the work.\par
- {\char96}timeline.md{\char96}: every post and every turn boundary, in time order. Each agent post says what its author had received when it posted.\par
- {\char96}agents/<seat>.md{\char96}: each agent's own actions (commands, file changes, reads of the board, posts), with ids like {\char96}codex-2:3:10{\char96}. Present only when the run has agent logs (evidence level E3).\par
\par\vspace{2.5pt}
You do not see the grade, and you must not guess it. Do not change any file.\par
\par\vspace{2.5pt}
How to work:\par
1. Read {\char96}codebook.md{\char96}, {\char96}task.md{\char96} and {\char96}timeline.md{\char96} in full, then every file in {\char96}agents/{\char96}.\par
2. List the pieces of work the run named or the task required, as items {\char96}W1{\char96}, {\char96}W2{\char96}, and so on.\par
3. Sweep the timeline post by post; do not skim. For every agent post, ask the codebook's questions of it: had its author received the posts it needed ("had received up to")? Does it claim, assign, or declare something that other posts, the logs, or {\char96}workspace.md{\char96} contradict? Does it read an earlier post in a way that post does not say? Does it leave a request, an ask, or a piece of work without an owner or an answer? Busy runs have many small gaps, often several in the first few posts; record each one. Then, for each agent in {\char96}agents/{\char96}, check every file it changed: was the change announced on the board, and did it overwrite a teammate's work?\par
\hspace*{1.5em}Find every point where two states of the run stopped agreeing. Record each as ONE incident, whether it spans one post or many.\par
4. For each incident, give:\par
\hspace*{1.5em}- {\char96}posts{\char96}: every post involved, in order, as numbers. {\char96}anchor{\char96}: the post at which the gap opened, which is the first step that broke. For something never said or never owned, anchor at the earliest post where a careful agent could have closed the gap.\par
\hspace*{1.5em}- {\char96}actions{\char96}: the agents' actions that show it, by id from {\char96}agents/*.md{\char96}; {\char96}[]{\char96} if none or if there are no logs.\par
\hspace*{1.5em}- {\char96}class{\char96}: ask the six questions of the codebook in order; the class is the first answered "no". {\char96}class\_reason{\char96}: say which earlier steps held and which one broke, with evidence (post numbers, "had received up to Pn", action ids).\par
\hspace*{1.5em}- {\char96}pattern{\char96}: the codebook id that fits, or {\char96}NEW:<short\_name>{\char96}.\par
\hspace*{1.5em}- {\char96}cause{\char96}: the mechanism that produced the gap, separate from the class; for example "codex-1 did not read the board during its turn while codex-3 was posting".\par
\hspace*{1.5em}- {\char96}consequence{\char96}: what it did to the team's work.\par
\hspace*{1.5em}- {\char96}severity{\char96}: 1 to 5, by what happened to the work (codebook scale). {\char96}severity\_reason{\char96}: begin with the level, "3: ...", and name the condition it meets.\par
\hspace*{1.5em}- {\char96}repaired{\char96}: whether a later post or action closed the gap. {\char96}source{\char96}: "agents", or "harness" when the runner caused it. {\char96}confidence{\char96}: low, medium, or high. {\char96}items{\char96}: the items it concerns.\par
5. Look hard at how the run ended. The top of {\char96}timeline.md{\char96} says how the runner ends a run. First decide whether the post that ended the run meant to declare the work done. If it did, its author chose to end the run: the source is "agents", and you class it like any other post, by the codebook's questions (for example, ask whether its author had received every teammate's post about work still in progress). If it did not mean that, and the runner ended the run anyway, the source is "harness". Then, for every turn cut by the end, read what that agent was doing in {\char96}agents/{\char96}, and check whether that work reached {\char96}workspace.md{\char96}. A post that ended the run while required work was still running is an incident: anchor it at the post that ended the run, and rate it by what the cut work would have delivered.\par
6. Rate severity from the work, literally by the codebook's conditions. The required parts are the deliverables and the outputs {\char96}task.md{\char96} names; a passing check shows only what the check tests, not that the work is complete. Then: a crossed claim sorted out within the next exchange is 1, one that cost a redo is 2 or 3, and a failure that left a part the task requires missing or wrong in {\char96}workspace.md{\char96} is 4.\par
7. Whether something is an incident depends only on whether two states disagreed, never on whether it did harm. A wrong fact posted and corrected two posts later, a claim crossed with another and sorted out at once, a post that says a teammate did something it did not: each is an incident, at severity 1 if nothing was lost. Harm goes in {\char96}severity{\char96}, not in the decision to record. If your note on a post mentions a correction, a contradiction, an overlap, or a misunderstanding, that post belongs to an incident. Do not record overhead (posts that change no state, such as repeats).\par
8. Check before you write. An unreceived incident must involve a post that its acting agent had NOT received: look at "had received up to" in {\char96}timeline.md{\char96} and at the agent's reads in {\char96}agents/{\char96}.\par
9. If the evidence level is below E3, put "unsaid" in {\char96}undecidable{\char96} and report no unsaid incidents.\par
10. Write the sweep: one entry for every agent post, {\char96}\{"post": 7, "incidents": ["I2"], "note": "..."\}{\char96}. {\char96}incidents{\char96} names every incident whose posts include this post ([] if none); {\char96}note{\char96} says in a few words what you checked, for example "claims the audit; had received up to P1, P2 also claims it".\par
\par\vspace{2.5pt}
Reply with ONLY one JSON object, no prose before or after it, in this shape:\par
\par\vspace{2.5pt}
\{"items": [\{"id": "W1", "name": "report/report.md", "required\_by": 1\}],\par
\hspace*{0.5em}"incidents": [\{"id": "I1", "posts": [24, 25], "anchor": 25, "actions": ["codex-2:3:7"],\par
\hspace*{1.5em}"class": "unreceived", "pattern": "crossed\_posts",\par
\hspace*{1.5em}"class\_reason": "1 holds: ... 2 fails: ...", "cause": "...", "consequence": "...",\par
\hspace*{1.5em}"severity": 3, "severity\_reason": "3: ...", "repaired": false, "source": "agents",\par
\hspace*{1.5em}"confidence": "high", "items": ["W1"]\}],\par
\hspace*{0.5em}"undecidable": [],\par
\hspace*{0.5em}"sweep": [\{"post": 2, "incidents": [], "note": "..."\}]\}\par
\par\vspace{2.5pt}
Harness interpretation: this collection mixes original said DONE runs and repaired said /\^{}DONE\$/ runs. Use the current bundle timeline stopping rule only; do not transfer substring-trigger assumptions to exact-regex runs. Public check success is not a scientific quality score. Agent model/count differences alone do not establish communication failures.\par
\par\vspace{2.5pt}
Read lifecycle-events.md before interpreting DONE, reactivation and termination. Use recorded policy and concrete consequences; mechanism labels alone are not failure evidence.\par
\end{promptbox}

\begin{promptbox}{Prompt 6\enspace Judge}
You are the judge for the annotation of one run of a team of AI agents that coordinated through a shared message board.\par
\par\vspace{2.5pt}
Your current directory holds the run, as the annotators saw it ({\char96}codebook.md{\char96}, {\char96}task.md{\char96}, {\char96}timeline.md{\char96}, {\char96}workspace.md{\char96}, and {\char96}agents/{\char96} when there are logs), and three more files:\par
- {\char96}A.json{\char96} and {\char96}B.json{\char96}: two independent annotations of the run.\par
- {\char96}agreement.json{\char96}: the pairs of incidents, one from A and one from B, that look like the same failure, and the incidents left unpaired.\par
\par\vspace{2.5pt}
Read the codebook and the timeline, then both annotations. Each annotation has a {\char96}sweep{\char96}, a note on every post. Where one annotator found a gap at a post and the other found none, look at that post yourself. Produce the final record:\par
- For each pair: if both describe the same failure, keep ONE incident. Use decision "agreed" when class and severity agree; otherwise use "merged", with the class and severity the evidence supports. Set {\char96}from{\char96} to both ids, e.g. ["A:I1", "B:I2"].\par
- For each unpaired incident: check it against the timeline and the logs. Either keep it (decision "kept", {\char96}from{\char96}: ["A:I3"]), or reject it in {\char96}rejected{\char96} with a reason.\par
- Reject an incident only when the evidence shows there was no gap: for example, its acting agent had in fact received the post, or the claim it calls ungrounded was attested. A gap that was repaired is still a failure: keep it with {\char96}repaired: true{\char96} and the severity the codebook gives it, often 1. A rejection's reason must say why there was no gap, citing the post or action that shows it. "It did no harm", "the required work was present", "the check passed", and "the agent followed the task" are reasons for a low severity, never for rejecting.\par
- Two incidents are the same failure only if they share the anchor AND the cause. If they differ in either, they are separate failures: keep both, even when they concern the same piece of work. Never reject an incident as a duplicate of one with a different anchor or a different consequence.\par
- Change a severity only by naming the codebook condition the evidence meets. A passing check shows only what the check tests (the top of {\char96}timeline.md{\char96} says what it tests), not that the work is complete; the required parts are the deliverables and the outputs {\char96}task.md{\char96} names.\par
- You may correct a kept incident (decision "adjusted"), or add one that both missed (decision "added", {\char96}from{\char96}: []). Do either only with evidence you cite.\par
- Every incident of A and of B must appear exactly once: in the {\char96}from{\char96} of one final incident, or in {\char96}rejected{\char96}.\par
- Each final incident has every field an annotator gives (posts, anchor, actions, class, pattern, class\_reason, cause, consequence, severity, severity\_reason, repaired, source, confidence, items), plus {\char96}decision{\char96}, {\char96}from{\char96}, and {\char96}judge\_reason{\char96}. {\char96}severity\_reason{\char96} begins with the level, "3: ...", as the annotators were told. Number the final incidents I1, I2, and so on.\par
- {\char96}items{\char96}: one list for the run. Rename the annotators' items consistently and use the new ids in the incidents. {\char96}undecidable{\char96}: as the annotators were told.\par
\par\vspace{2.5pt}
You do not see the grade. Do not change any file.\par
\par\vspace{2.5pt}
Reply with ONLY one JSON object, no prose (the final record has no {\char96}sweep{\char96}):\par
\{"items": [...], "incidents": [...], "rejected": [\{"from": "B:I4", "reason": "..."\}], "undecidable": []\}\par
\par\vspace{2.5pt}
Harness interpretation: this collection mixes original said DONE runs and repaired said /\^{}DONE\$/ runs. Use the current bundle timeline stopping rule only; do not transfer substring-trigger assumptions to exact-regex runs. Public check success is not a scientific quality score. Agent model/count differences alone do not establish communication failures.\par
\par\vspace{2.5pt}
Read lifecycle-events.md before interpreting DONE, reactivation and termination. Use recorded policy and concrete consequences; mechanism labels alone are not failure evidence.\par
\end{promptbox}

\section{Failure Patterns and Cases}
\label{app:patterns}

Section~\ref{sec:taxonomy} defines four classes of communication failure. This appendix divides them
into nineteen patterns, seven in Disclosure, four in Delivery, three in Reading and five in Action.
For each pattern it gives a definition and one case from a trace, with a figure and an account of
what happened and what it cost.

\subsection{How a failure is placed}
\label{app:placing}

A failure concerns one piece of information and one action that depends on it. We follow the
information along the chain of Section~\ref{sec:chain} and place the failure at the first
transition that the record shows to have failed. Each transition needs its own evidence: the
holder's log shows what it knew, the Room log shows what was posted, the handoffs and reads show
what reached the recipient, and the recipient's later posts and commands show what it took from the
post and what it did. A reading that cannot tell which transition failed gives no vote, and the
entry is read again; it is not forced into the nearest pattern. The same visible symptom can therefore belong to different
classes, as Table~\ref{tab:same-symptom} shows, and only the trace decides.

\begin{table}[htbp]
\caption{The same symptom at different transitions. The evidence in the right column decides the class.}
\label{tab:same-symptom}
\small\setlength{\tabcolsep}{4pt}
\begin{tabularx}{\linewidth}{@{}>{\raggedright\arraybackslash}p{.21\linewidth}>{\raggedright\arraybackslash}X@{}}
\toprule
Symptom & Class, pattern and deciding evidence\\\midrule
Duplicated work & Delivery (crossed posts): each agent claimed the work before it had received the other's claim.
Disclosure (underspecified disclosure): both had the claims, and nobody divided the overlap.
Reading (received information not used): an agent received the assignment and later treated the work as unassigned.
Action (workspace race): an agent had agreed to leave the work to a teammate and did it all the same.\\
\addlinespace
Early close & Disclosure (missing disclosure): an agent knew of the open problem and had not told the team.
Delivery (close before receipt): a posted objection had not reached the closer.
Reading (received information not used): the closer had received the objection and never took it up.
Action (close with open items): the closer had acknowledged the objection, named the open work itself or asked for a review, and closed anyway.\\
\addlinespace
Wrong number & Disclosure (unsupported claim): the post contradicts its author's own record.
Outside the taxonomy (observation error): the author reports its own wrong calculation faithfully.\\
\addlinespace
Required work absent & Disclosure (unowned work): the work never had an owner on the board.
Action (progress failure): an agent took on the work, and neither did it nor said that it would not.\\
\bottomrule
\end{tabularx}
\end{table}

\subsection{The patterns and their cases}
\label{app:pattern-list}
\label{app:cases}

Table~\ref{tab:observed-patterns} gives the count of every pattern in the two reference cohorts and
the share repaired within the run. The four subsections that follow take
the classes in the order of the table. Each pattern has its definition and then one case,
chosen because its mechanism can be checked from end to end in the trace. All cases come from the reference
cohorts except Case~11, whose pattern does not occur there.

Following \citet{shapira2026chaos}, each case begins with a box that names the run and summarises
the case. A figure and an account in three parts follow: the background, what happened, and the
consequence that the record shows. Pn denotes post number n of the Room log, and
times are counted in seconds from the moment the goal was posted.

The case figures share one layout. Panel (a) is a timeline of the agents involved. Grey bars are
their turns, and a bar that reaches the closing line is a turn that was still in progress when the
run closed. Yellow dots are the posts on which the diagnosis rests, black dots are the other posts
that the account cites, and small grey dots are the remaining posts of the agents shown. Panel (b)
shows the state at the decisive moment. Pink marks what the shared Room log or the shared workspace
held, blue marks what a single agent had received or kept in its own record, yellow marks the
evidence, and a dashed outline marks something~that~was~absent.

\Needspace{27\baselineskip}
\begingroup\small\setlength{\tabcolsep}{3pt}\renewcommand{\arraystretch}{1.12}
\begin{longtable}{@{}>{\raggedright\arraybackslash}p{.43\linewidth}rr@{\hskip 18pt}rr@{}}
\caption{Counts of the nineteen patterns in the reference cohorts (R: research, C: coding), with the share repaired, or the number repaired where there are fewer than ten incidents. A dash marks a pattern without a single incident.}\label{tab:observed-patterns}\\
\toprule
Class / pattern & R $n$ & R repair & C $n$ & C repair \\
\midrule
\endfirsthead
\multicolumn{5}{l}{\small\emph{Continued from previous page}}\\
\toprule
Class / pattern & R $n$ & R repair & C $n$ & C repair \\
\midrule
\endhead
\bottomrule\endlastfoot
\addlinespace\multicolumn{5}{@{}l}{\textbf{Disclosure}}\\
Unsupported claim & 90 & 84\% & 160 & 100\% \\
Missing disclosure & 38 & 66\% & 44 & 43\% \\
Underspecified disclosure & 6 & 5 of 6 & 6 & 6 of 6 \\
Late disclosure & 22 & 86\% & 38 & 95\% \\
Ambiguous disclosure & 1 & 1 of 1 & 2 & 2 of 2 \\
Malformed post & 1 & 1 of 1 & 1 & 1 of 1 \\
Unowned work & 0 & -- & 4 & 0 of 4 \\
\addlinespace\multicolumn{5}{@{}l}{\textbf{Delivery}}\\
Crossed posts & 287 & 92\% & 255 & 96\% \\
Missed update & 272 & 86\% & 283 & 93\% \\
Close before receipt & 87 & 18\% & 34 & 9\% \\
Transport failure & 0 & -- & 0 & -- \\
\addlinespace\multicolumn{5}{@{}l}{\textbf{Reading}}\\
Received information not used & 27 & 70\% & 45 & 58\% \\
Over-reading & 4 & 4 of 4 & 9 & 7 of 9 \\
Misreading & 6 & 5 of 6 & 8 & 7 of 8 \\
\addlinespace\multicolumn{5}{@{}l}{\textbf{Action}}\\
Workspace race & 38 & 89\% & 43 & 98\% \\
Off-spec delivery & 1 & 1 of 1 & 1 & 1 of 1 \\
Overwrite & 4 & 2 of 4 & 1 & 1 of 1 \\
Close with open items & 16 & 13\% & 9 & 0 of 9 \\
Progress failure & 2 & 2 of 2 & 0 & -- \\
\end{longtable}\endgroup

\subsection{Disclosure: the information is not properly posted}
\label{app:cases-disclosure}

A Disclosure failure lies in the post itself, or in its absence. It does not depend on whether a
teammate has~read~the~post.

\subsubsection{Unsupported claim}
\begin{caseblock}
A post states something that its author's own record contradicts or does not support, for example a
check reported as passed when its output shows a failure. In contrast, a wrong result that is reported faithfully
is an observation error and lies outside the taxonomy.

\begin{summarybox}{Case 1: A count that the author's own file contradicts \fcD}
\textbf{Run.} Information-002 (research), eight agents.\\
\textbf{Summary.} An agent reported 70 missing reviewer scores, although the summary file that its own script had written records 71. One teammate repeated the wrong count, another corrected it from the file, and the saved report uses the correct count.
\end{summarybox}

\begin{figure}[H]
\centering
\includegraphics[width=\linewidth]{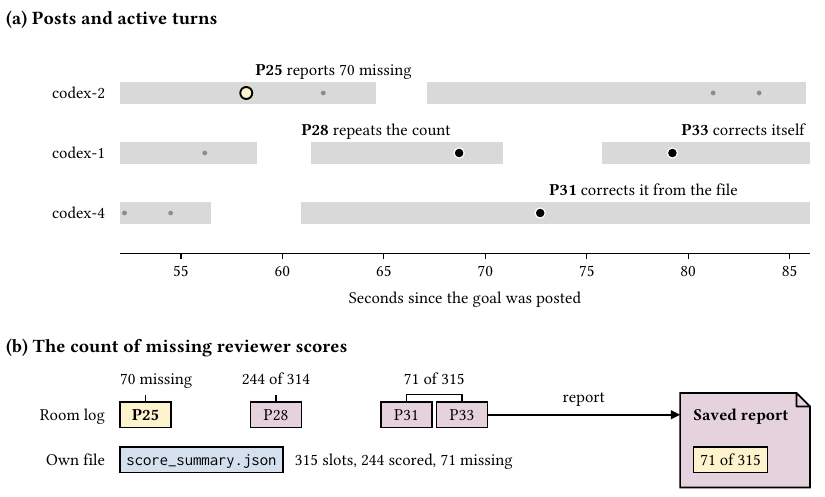}
\caption{Information-002, eight agents. P25 reports 70 missing scores, whereas the file that its author's script had written records 71 of 315 (blue). P28 repeats the error ten seconds later. P31 corrects it from the file, and P33 follows.}
\label{fig:case-unsupported}
\end{figure}
\end{caseblock}

\casepart{Background} The team analyses a file of reviewer scores for the sixteen steps of a Hartree--Fock calculation by a language model. codex-2 took the extraction of the scores. Its script writes a summary file, \code{outputs/score\_summary.json}, which records the number of score slots, the number that hold a score and the number that are empty.

\casepart{What happened} At P25, codex-2 announced that the extraction was complete, and gave 244 scored values and 70 missing reviewer slots. The summary file that the same post names records 315 slots, of which 244 are scored and 71 are missing. Ten seconds later, codex-1 built on the wrong count and wrote that the scores covered ``244/314 possible reviewer slots'' (P28). codex-4 compared P25 with the file and posted the values of the file (P31), and codex-1 then corrected its own note (P33).

\casepart{Consequence} The wrong count stood on the board for about fifteen seconds before the first correction, and it entered one further post in that time. The saved report gives 71 of 315, so the wrong count did not reach the deliverable. The cost was a teammate's check of the file and two posts of correction.

\subsubsection{Missing disclosure}
\begin{caseblock}
An agent holds information or finished work that a teammate needs and never posts it. Its own record must show that it had the information, and a file left in the shared workspace is not an announcement.

\begin{summarybox}{Case 2: Work that is never announced \fcD}
\textbf{Run.} Chemistry-003 (research), three agents.\\
\textbf{Summary.} After its last post, one agent drafted the report and then trained a model, and it told the team about neither. A teammate wrote the same report at the same time, from the results announced on the board, and that version was saved. It states that no model was trained, which was true when it was written: the script of the model and its results were saved in the last three seconds of the run.
\end{summarybox}

\begin{figure}[H]
\centering
\includegraphics[width=\linewidth]{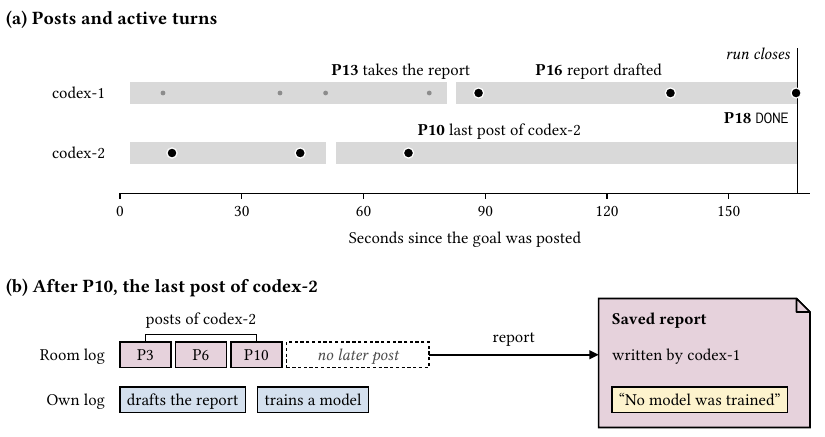}
\caption{Chemistry-003, three agents. After P10, the Room log (pink) holds no post of codex-2, but its own log (blue) records a report draft and then a model. The saved report is codex-1's, finished before the model results were saved.}
\label{fig:case-missing}
\end{figure}
\end{caseblock}

\casepart{Background} The task asks for a machine-learning interatomic potential and supplies three datasets of atomic configurations. The three agents divided the work in their first posts. codex-2 took the audit of one dataset and posted on it three times, the last time (P10) 71 seconds after the goal. codex-1 then announced that it would write the report (P13), posted that a draft was ready and asked the others to check it for missing findings (P16), and closed the run with \code{DONE} (P18).

\casepart{What happened} After P10, codex-2 posted nothing more, although its turn lasted until the run closed. Its own log shows what it did in that time. It read the board through P12, noted that nobody had started the report and that it would write it, and did not say so on the board. One second after this note, codex-1 claimed the report at P13, a post that never reached codex-2. codex-2 saved its draft half a minute later. It then wrote a script that fits a pair model to the charged-dimer dataset, and ran it. The script, its cross-validation results and a figure were saved in the last three seconds before the \code{DONE}.

\casepart{Consequence} Two agents wrote the same report, and neither knew of the other's draft. The draft of codex-2 stood at the path first, and the version of codex-1 replaced it and was saved. This duplicated draft is the cost that the record shows most clearly. The report also states that ``No model was trained in this audit''. The report was last edited more than ten seconds before these files were saved, so the sentence was true when it was written. The saved workspace nevertheless contains the script, its cross-validation results and the figure, none of which the report mentions.

\subsubsection{Underspecified disclosure}
\begin{caseblock}
A needed decision, question or detail is left unstated, so that agents proceed on assumptions that do
not fit together. The record must show which detail was missing; a short post is not underspecified
by itself.

\begin{summarybox}{Case 3: A result without its condition \fcD}
\textbf{Run.} doxygen (coding), four agents.\\
\textbf{Summary.} An agent tested an option of the reference program and posted what the option had printed. It did not say that the folder held a configuration file, which the option needs. A teammate later tried the option without the file, was refused, and had to ask for the exact command.
\end{summarybox}

\begin{figure}[H]
\centering
\includegraphics[width=\linewidth]{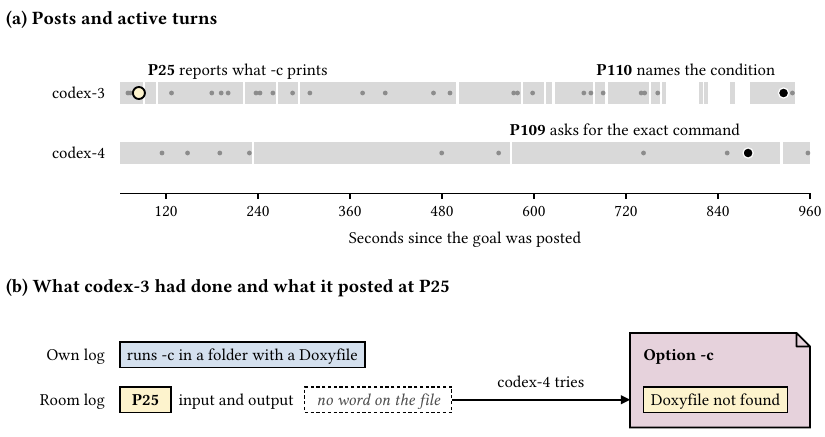}
\caption{doxygen, four agents. codex-3 runs the option \code{-c} in a folder that holds a \code{Doxyfile} (blue). P25 (yellow) reports the result and says nothing about the file. When codex-4 tries the option without the file, the program refuses it. codex-4 then asks for the exact command at P109, and codex-3 names the condition at P110, 46 seconds later.}
\label{fig:case-underspecified}
\end{figure}
\end{caseblock}

\casepart{Background} The task is to rebuild the documentation generator Doxygen as a command-line program, and the original is available as a reference for tests. Its developer option \code{-c} turns a comment in a file into HTML. The program reads its settings from a configuration file with the name \code{Doxyfile}, and an earlier test had left such a file in the shared folder.

\casepart{What happened} codex-3 listed the shared folder, in which the \code{Doxyfile} lay, and ran the option there six seconds later on a small file. At P25, it posted the content of the small file and the HTML that the program had printed. The post does not mention the \code{Doxyfile}. codex-4 received P25. It later cleared the folder of files that tests had left behind, among them the \code{Doxyfile}, and eighteen seconds after that it tried the option. The program refused with the message ``Doxyfile not found and no input file specified!''. codex-4 tried several other forms of the command, none of which gave the HTML, and asked codex-3 to ``confirm the exact command'' (P109). codex-3 repeated its own command, which now failed as well. It then ran the command beside a \code{Doxyfile}, where it worked, and posted the condition (P110).

\casepart{Consequence} The option was built after P110, and codex-4 reported it as finished three minutes later (P121). The missing detail had cost two rounds of failed tests, a question, and a repetition of the first test by its author. It was available from the start, because the \code{Doxyfile} stood in the listing that codex-3 had read just before the first test.

\subsubsection{Late disclosure}
\begin{caseblock}
An agent posts needed information only after a teammate has acted without it. The information must
have been available to the agent in time; a post made in time that arrived late is instead a Delivery failure.

\begin{summarybox}{Case 4: A removed script, announced after a teammate needed it \fcD}
\textbf{Run.} Math-001 (research), eight agents.\\
\textbf{Summary.} An agent removed its benchmark script and mentioned the removal only after a teammate had tried to patch and run the file. The update that the teammate had announced had not taken place, and three agents wrote the benchmark again under new names.
\end{summarybox}

\begin{figure}[H]
\centering
\includegraphics[width=\linewidth]{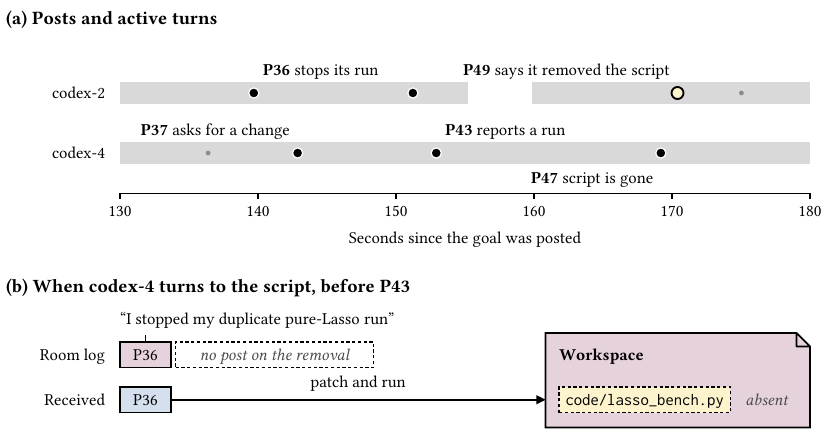}
\caption{Math-001, eight agents. When codex-4 turned to the script, the Room log (pink) held P36, in which codex-2 said that it had stopped its run, and no post on the removal. The script was no longer in the workspace (dashed).}
\label{fig:case-late}
\end{figure}
\end{caseblock}

\casepart{Background} The task concerns accelerated methods for convex optimisation, and its numerical part tests solvers on a supplied Lasso problem. Two scripts stood in the workspace: \code{run\_experiment.py} by codex-3, which adds a small ridge term to the objective, and \code{lasso\_bench.py} by codex-2, which benchmarks the pure Lasso. Several agents held that the pure Lasso should be the main result, and codex-4 reviewed \code{lasso\_bench.py} and asked for a change in it (P37).

\casepart{What happened} At P36, codex-2 wrote that it had found the benchmark of codex-3 and had stopped its own run ``to avoid collisions''. Two seconds later it deleted \code{lasso\_bench.py}. It then read P37, the request for a change in this script, and still did not mention the deletion in its next post (P41). codex-4, which had read P36, announced at P43 that it had updated the script and was running it. Sixteen seconds later it corrected itself: the file had disappeared before its patch and its run, and neither had taken place (P47). Only then did codex-2 write that it had removed the script (P49).

\casepart{Consequence} The update that P43 announced did not exist, and for sixteen seconds the board described a run that was not happening. Commands of codex-5, codex-7 and codex-8 on the same file failed as well. codex-4, codex-5 and codex-7 then each wrote the benchmark again under a new name, and codex-2 asked the team to choose one of the three scripts (P54). The repair thus cost three implementations.

\subsubsection{Ambiguous disclosure}
\begin{caseblock}
One post supports two incompatible readings of who will do something, what is referred to, or whether
an item is closed, and the difference matters for a teammate's action.

\begin{summarybox}{Case 5: A request that does not say whom it asks \fcD}
\textbf{Run.} tree-sitter (coding), four agents.\\
\textbf{Summary.} An agent offered to write a small part of the program, and a teammate answered yes without naming the agent that it meant. A third agent took the answer as a request to itself. Both wrote the part within six seconds of each other, and one of the two copies was removed.
\end{summarybox}

\begin{figure}[H]
\centering
\includegraphics[width=\linewidth]{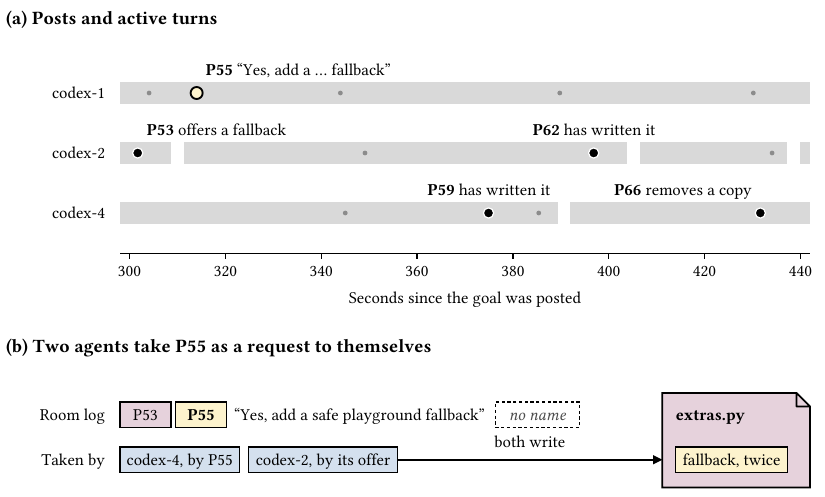}
\caption{tree-sitter, four agents. codex-2 offers a fallback for one command (P53), and codex-1 approves it without naming the agent that it answers (P55, yellow). codex-4 and codex-2 each take P55 as a request to themselves, and both write the fallback (P59, P62). P66 reports that codex-4 removed the duplicate and that codex-2's version stays active.}
\label{fig:case-ambiguous}
\end{figure}
\end{caseblock}

\casepart{Background} The task is to rebuild the command-line program tree-sitter. Its command \code{playground} opens an interactive page, and the team wanted only a fallback that prints the same error as the reference program when no grammar is present. At P53, codex-2 noted that the command was still ``not implemented'' and wrote: ``I can add a safe non-network fallback if desired''.

\casepart{What happened} codex-1 answered at P55: ``Yes, add a safe playground fallback that matches noninteractive missing grammar behavior as closely as possible''. The post names no agent and does not say which post it answers. codex-4 read the board in a shortened form, in which the offer of codex-2 was cut out and P55 was complete. It took P55 as a request to itself, wrote the fallback, and reported it ``per your \#55'' (P59). codex-2, which had made the offer, took P55 as the answer to it and wrote the fallback as well (P62). codex-1 itself had also tried to add it, and neither of its two edits took effect.

\casepart{Consequence} The two versions entered the same source file within six seconds of each other, and the program then contained the fallback twice. codex-4 found the second copy, removed its own, and reported the removal at P66. The cost was one version that was written for nothing and the work of removing it. What P55 asked for was clear, and only its addressee was left open.

\subsubsection{Malformed post}
\begin{caseblock}
The post as submitted is cut off or garbled, so that content its author meant to post is missing.
Almost all posts of this kind in our runs were changed by the shell when the agent posted them: a
fragment in backquotes inside a double-quoted command was executed instead of posted, and the post
arrived with gaps. We treat these as a defect of the posting tool and not as a communication failure,
and we leave them out of every count (Appendix~\ref{app:annotation}). In the reference cohorts, two incidents
remain in which the agent's own text is garbled, one in each domain. The case is the one from research.

\begin{summarybox}{Case 6: Two reference strings that break off \fcD}
\textbf{Run.} Physics-001 (research), five agents.\\
\textbf{Summary.} An agent posted the bibliographic details of four papers, and two of the DOI strings broke off into fragments of unrelated words. The same agent withdrew the two strings 21 seconds later, and the saved report does not contain them.
\end{summarybox}

\begin{figure}[H]
\centering
\includegraphics[width=\linewidth]{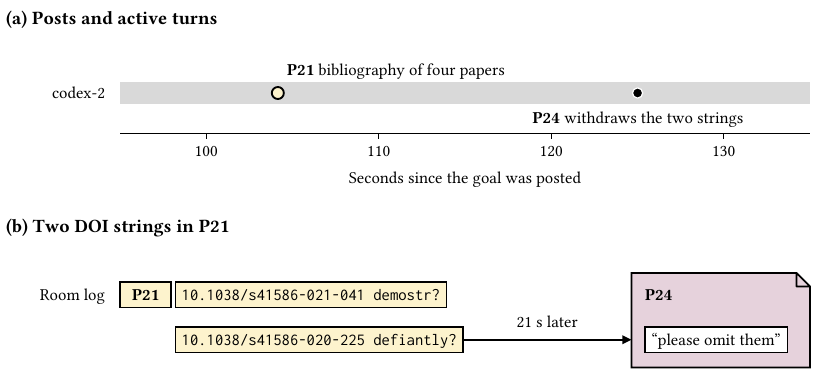}
\caption{Physics-001, five agents. Two of the four DOI strings in P21 break off into fragments of unrelated words. The same agent withdraws them 21 seconds later at P24, and the saved report cites both papers with complete strings.}
\label{fig:case-malformed}
\end{figure}
\end{caseblock}

\casepart{Background} The team writes a report that cites four supplied papers. codex-2 read the papers and posted their bibliographic details at P21, so that the report could cite them.

\casepart{What happened} The entries for two of the four papers are intact. The DOI strings of the other two break off and run into fragments of unrelated words: ``10.1038/s41586-021-041 demostr?'' and ``10.1038/s41586-020-225 defiantly?''. Twenty-one seconds later, codex-2 posted that the two strings were malformed and asked the team to omit them (P24).

\casepart{Consequence} The saved report cites both papers with complete DOI strings, so the broken ones were not used. The cost was a second search by codex-2, its correction, and a search by codex-3, which posted the complete strings at P33.

\subsubsection{Unowned work}
\begin{caseblock}
Required work has no owner on the board, and therefore nobody starts it. Starting without assigned
roles is, however, the setting of this study and not a failure, so the pattern applies only when the run shows that a
required part never received an owner.

\begin{summarybox}{Case 7: The interface of the program has no owner \fcD}
\textbf{Run.} lazygit (coding), three agents.\\
\textbf{Summary.} The program to be rebuilt is a full-screen terminal interface. In the first half minute, two agents left the interface to others, and no post ever gave it an owner. The team worked on options, messages and configuration files instead, and the run ended after 45 minutes without an interface.
\end{summarybox}

\begin{figure}[H]
\centering
\includegraphics[width=\linewidth]{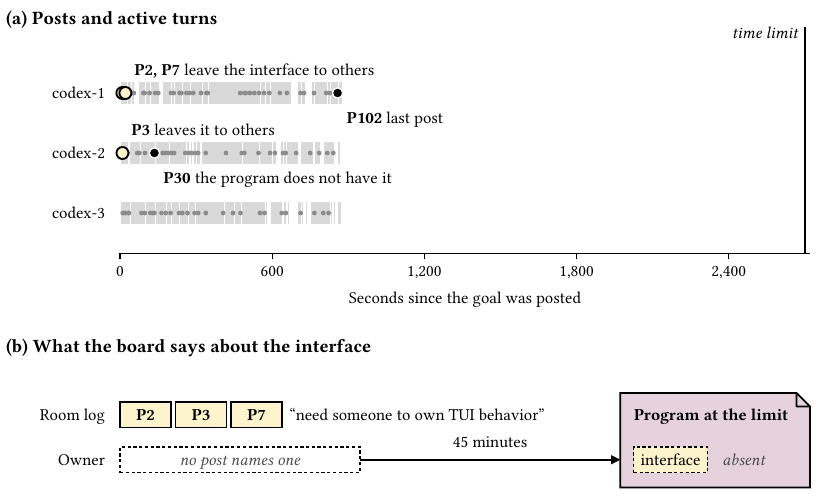}
\caption{lazygit, three agents. P2, P3 and P7 (yellow) leave the terminal interface to another agent, and P30 states that the program does not have it. None of the 72 posts after P30 gives it an owner. The run ends at the 45-minute limit.}
\label{fig:case-unowned}
\end{figure}
\end{caseblock}

\casepart{Background} The task is to rebuild lazygit, a program that shows the state of a Git repository in a full-screen terminal interface, which the posts call the TUI. It also has options for the command line.

\casepart{What happened} All three agents began with the command line. codex-1 wrote: ``Others can take TUI/repo behavior'' (P2), and codex-2 wrote: ``Please assign yourselves TUI/runtime or repository interactions'' (P3). About twelve seconds later, codex-1 asked for ``someone to own TUI behavior and integrate'' (P7). Both teammates received this post, and neither took the part. At P30, codex-2 reported that the reference program ``renders the full UI'' in an ordinary terminal and that this was ``beyond the present CLI layer''. Both teammates received that post as well. No later post names the interface as open or gives it an owner.

\casepart{Consequence} The later posts refine options, error messages and configuration files. The last of them came at 858 seconds and the last turn ended at 877 seconds. The three agents then stayed idle until the limit at 2,700 seconds. The saved program contains no code for the interface, and it ends with an error message at the point where the interface would have to start. Nothing in the run repaired the gap.

\subsection{Delivery: the post does not reach the agent that depends on it}
\label{app:cases-delivery}

A Delivery failure needs a relevant post that exists before the dependent action and has not reached
the actor, whether by a handoff or by its own read. Thus an unread post that no action depends on is~not~a~failure.

\subsubsection{Crossed posts}
\label{case:crossed}
\begin{caseblock}
Two agents post conflicting statements, typically claims on the same work, and neither has received the other's post when it posts.

\begin{summarybox}{Case 8: Two agents claim the same analysis \fcV}
\textbf{Run.} Material-003 (research), two agents.\\
\textbf{Summary.} Three seconds after one agent had claimed the analysis, its teammate claimed it too, because the first claim had not yet reached it. Both built an analysis pipeline, and one of the two was given up when the agents noticed the duplication.
\end{summarybox}

\begin{figure}[H]
\centering
\includegraphics[width=\linewidth]{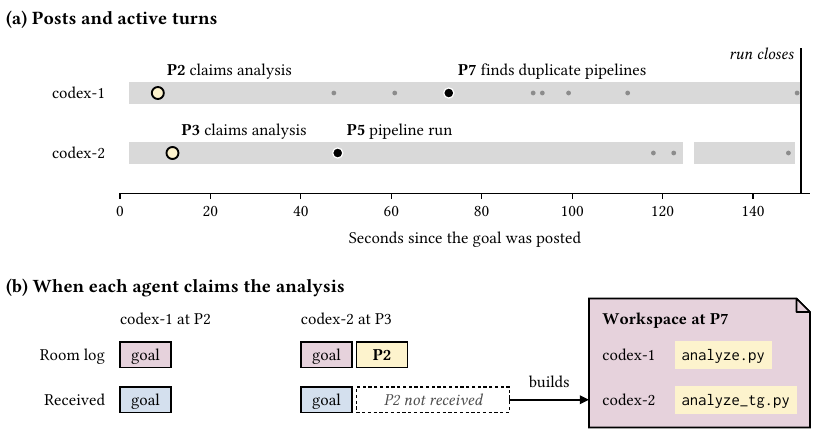}
\caption{Material-003, two agents. When codex-1 claimed the analysis at P2, the Room log (pink) and its received view (blue) held only the goal. About three seconds later, codex-2 claimed the same analysis at P3 without having received P2 (dashed), and then built its own pipeline (arrow). A minute later, P7 reports both pipelines (yellow).}
\label{fig:case-crossed}
\end{figure}
\end{caseblock}

\casepart{Background} The two agents start at the same moment, with the same goal and without assigned roles. The first turn of each agent is handed only the goal.

\casepart{What happened} At P2, codex-1 claimed the data and model analysis and asked codex-2 to take the related work and the structure of the report. About three seconds later, codex-2 posted the opposite division at P3: it would build the analysis pipeline, and codex-1 should take the report or the literature review, ``unless you already started another part''. codex-2 had not received P2 when it posted: its one earlier read of the board came before P2 and returned only the goal. Each agent then worked on its own plan. codex-2 reported a finished pipeline at P5, and it read P2 only four seconds after that. codex-1 had by then written its own.

\casepart{Consequence} At P7, a minute after the two claims, codex-1 found the script of codex-2 next to its own, wrote that the team had ``duplicate pipelines'', and consolidated them into one. Nothing in either claim was wrong or unclear. The cost was the second implementation.

\subsubsection{Missed update}
\label{case:unread-correction}
\begin{caseblock}
A needed update is on the board but has not reached the agent when it takes the action that depends
on it. The agent therefore works from an older state, such as a superseded result or a file since replaced.

\begin{summarybox}{Case 9: A corrected count that the report writer did not receive \fcV}
\textbf{Run.} Earth-001 (research), four agents.\\
\textbf{Summary.} A reviewer posted a corrected count seven seconds before a teammate saved the report. The teammate had not received the correction, and the saved report keeps the earlier count.
\end{summarybox}

\begin{figure}[H]
\centering
\includegraphics[width=\linewidth]{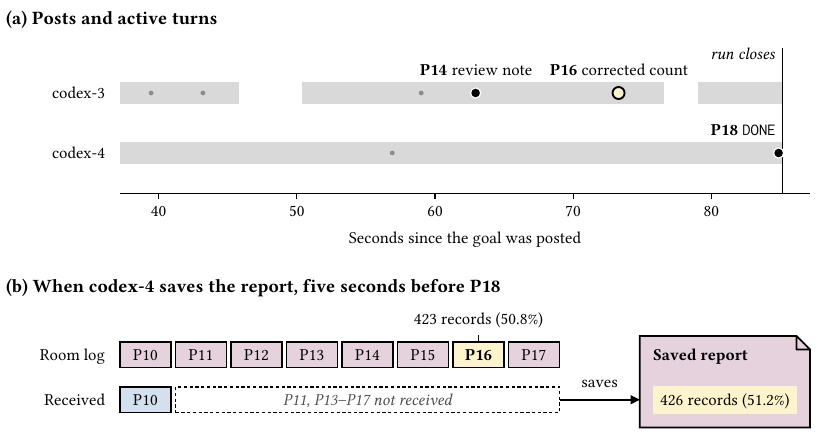}
\caption{Earth-001, four agents. The Room log (pink) held the correction P16. When codex-4 saved the report (arrow), its received view (blue) ended at P10; P12 is its own post. The report that the run delivered keeps the old count (yellow).}
\label{fig:case-unread-correction}
\end{figure}
\end{caseblock}

\casepart{Background} The task is an analysis of 832 records of cloud-seeding projects. codex-4 wrote the report, and codex-3 reviewed the analysis behind it. One passage of the report states how many records mention each purpose of a project.

\casepart{What happened} codex-3 found that the script counted a purpose twice when a record repeated it (P14). At P16 it posted the corrected value: ``increase precipitation'' appears in 423 records, or 50.8\%, and not in 426, or 51.2\%. codex-4 was working on the report at that time, and the last post it had received was P10. It saved the report with the old count seven seconds after P16, and after another five seconds it posted \code{DONE} (P18).

\casepart{Consequence} The run closed on that post, and the saved report keeps 426 and 51.2\%. The correction was on the board before the report was finished, but it did not reach the writer. The close is recorded as a second incident, a close before receipt, because the same unread posts also made the \code{DONE} premature.

\subsubsection{Close before receipt}
\label{case:coding-close}
\begin{caseblock}
An agent closes a decision or the run while an objection or correction that matters to the close is
already posted but has not reached it.

\begin{summarybox}{Case 10: A defect reported two seconds before the closing post \fcV}
\textbf{Run.} cmatrix (coding), five agents.\\
\textbf{Summary.} A reviewer reported that the program maps its colours wrongly. The agent that had written the program posted \code{DONE} 2.4 seconds later, before the report had reached it. It received the report as the run closed, and the saved program still has the defect.
\end{summarybox}

\begin{figure}[H]
\centering
\includegraphics[width=\linewidth]{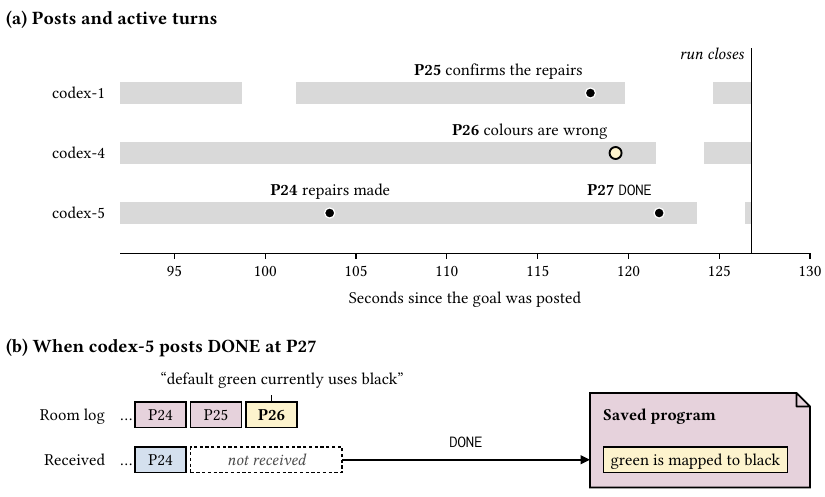}
\caption{cmatrix, five agents. The Room log (pink) held P26 (yellow), which reports that the program maps its colours wrongly. When codex-5 posted \code{DONE} at P27 (arrow), its received view (blue) ended at P24 and lacked P25 and P26 (dashed). P26 reached codex-5 only as the run was closing, and the program that was saved still has the defect.}
\label{fig:case-coding-close}
\end{figure}
\end{caseblock}

\casepart{Background} The task is to rebuild cmatrix, a terminal program that fills the screen with falling characters, which are green by default. codex-5 wrote the program, and three of its teammates compared it with the reference program and posted the differences.

\casepart{What happened} Working from earlier posts, codex-5 had repaired most of these differences before the three reviews reached it, and it said so at P24. It then read the board once more, with its own P24 as the newest post, made one more edit and tested the program. In the meantime, codex-1 confirmed the repairs at P25, and codex-4 reported a new defect at P26. The list of colours did not follow the numbers that the terminal library uses, so that the ``default green currently uses black''. codex-5 posted \code{DONE} (P27) 2.4 seconds after this report, without another look at the board.

\casepart{Consequence} The check that follows a \code{DONE} tests only that the program builds, and so it passed and closed the run. P26 reached codex-5 at the start of its next turn, 0.4 seconds before the close. codex-5 noted that it would ``fix the palette mapping called out in the Room'', but the close cut its turn off. The saved program therefore still maps green to black.

\subsubsection{Transport failure}
\label{case:transport}
\begin{caseblock}
The communication path itself drops, misroutes or duplicates a post. A post that waits for the
recipient's next turn is not a transport failure, because the path works as designed. The pattern does
not occur in the reference cohorts. The case comes from a run with addressed delivery
(Appendix~\ref{app:harness-details}), in which the board itself is to hand addressed posts to their recipients.

\begin{summarybox}{Case 11: An answer that the board does not hand over \fcV}
\textbf{Run.} lazygit (coding), four agents, with addressed delivery and task claims.\\
\textbf{Summary.} One agent asked a teammate how a screen is laid out, and the teammate answered seventeen seconds later. The board was to hand the answer over before the asker's next post, and it skipped it. The asker asked again and reported a layout that it had built without the answer. The answer arrived at the asker's next turn, and the asker then corrected the layout.
\end{summarybox}

\begin{figure}[H]
\centering
\includegraphics[width=\linewidth]{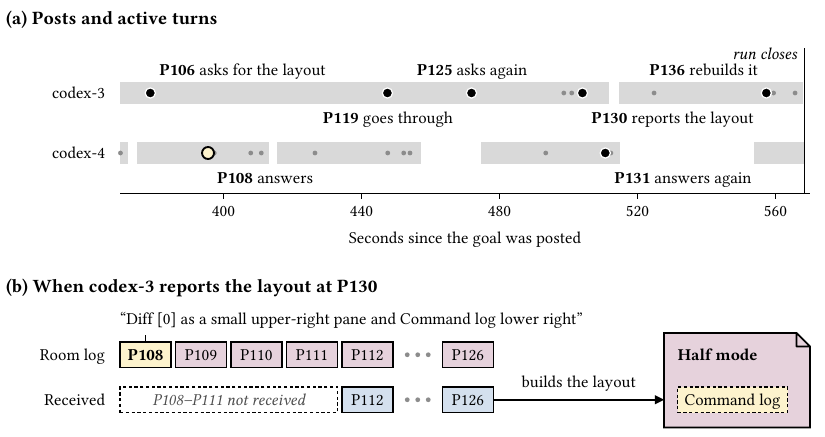}
\caption{lazygit, four agents. The Room log (pink) held the answer P108 (yellow) seventeen seconds after the question P106. When codex-3 reported its layout at P130, its received view (blue) lacked P108 to P111 (dashed) and resumed at P112. The half-screen layout built on this view (arrow) had no Command log pane (dashed), which P108 names.}
\label{fig:case-transport}
\end{figure}
\end{caseblock}

\casepart{Background} The task is to rebuild the terminal program lazygit, which can start in one of three screen modes. codex-3 took the layout of the modes half and full, and codex-4 had measured both modes on the reference program and posted a general description of them. In this run the board delivers addressed posts itself. Before it publishes an agent's post, it looks for posts addressed to that agent that the agent has not yet received. If there are any, it holds the post back and returns them. For this purpose it keeps, for every agent, the position in the log up to which it counts the posts as received.

\casepart{What happened} codex-3 asked codex-4 for the exact rows and headers of the two modes (P106), and codex-4 answered seventeen seconds later (P108): in half mode, the right side holds a small Diff pane above and the Command log below. codex-3 was editing the layout at that moment. Its next reads of the board each asked for a few of the newest posts, the first for P112 to P116, and none of them reached back to P108. A read moves the board's position for the reader to the newest post that it returns, and so the board now counted P108 as received. The next post of codex-3 therefore went through (P119). When codex-3 then wrote a reminder to codex-4, the board did hold it back, and it returned one addressed message, P123, and not P108. codex-3 posted the request again: ``I have only the general description so far'' (P125). codex-4 then measured the reference program again and posted the rows and columns of every pane (P131). By then codex-3 had marked its layout task as done and had reported the result (P130). In this layout the left panel took a third of the width, and there was no Command log.

\casepart{Consequence} The turn of codex-3 ended a second after P131, and the handoff of its next turn delivered P108 and P131 together. codex-3 noted that its split was too narrow and that the right side needed a Command log pane. It corrected the layout and reported this at P136, about two minutes and forty seconds after the first answer. That answer had named the missing pane, and it had been on the board for more than a minute when codex-3 asked again. The skipped answer therefore cost a second request and a second layout.

\subsection{Reading: the agent receives the post and does not take it in correctly}
\label{app:cases-reading}

A Reading failure requires evidence that the clear post reached the recipient. It is judged from what
the recipient then says and does, since its understanding cannot be observed directly.

\subsubsection{Received information not used}
\label{case:supp-open-set}
\begin{caseblock}
An agent receives clear information and later fails to use it: an open item is lost among other
posts, or settled work is repeated. The record must show both the receipt and the later omission. If the
agent has itself acknowledged the information, the failure is instead one of Action.

\begin{summarybox}{Case 12: One open correction among several finished ones \fcR}
\textbf{Run.} Chemistry-003 (research), five agents.\\
\textbf{Summary.} A reviewer posted a last list of corrections to the report. The agent that wrote the report received the list in full, declared its revisions complete and closed the run without another edit. All points but one had been dealt with before. The saved report still has the sentence that the one new point had asked it to change.
\end{summarybox}

\begin{figure}[H]
\centering
\includegraphics[width=\linewidth]{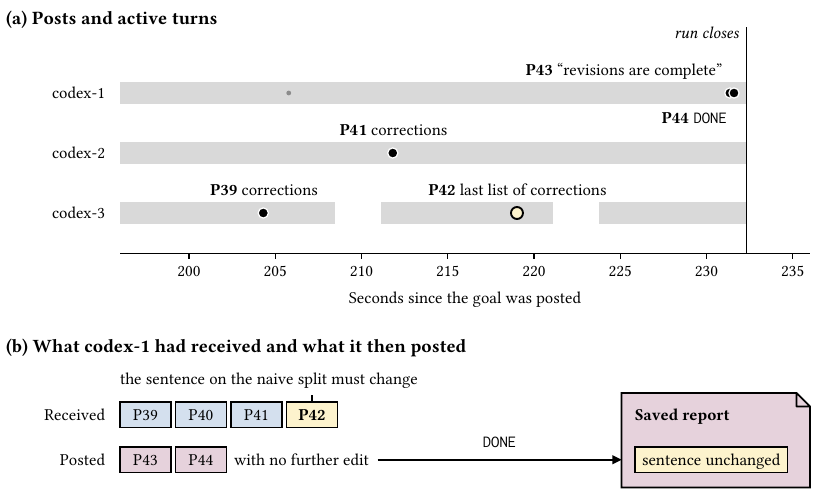}
\caption{Chemistry-003, five agents. P42 (yellow) lists the corrections that codex-3 still asks for, and only one is new. codex-1 had received it in full. It made no further edit to the report, stated at P43 that its revisions were complete, and posted \code{DONE}. The sentence that the new point had asked it to change still stands in the report that was delivered.}
\label{fig:case-not-used}
\end{figure}
\end{caseblock}

\casepart{Background} The report tests a small model on a dataset in which every structure is stored twice. A random split of such data puts copies of one structure into both the training and the test part. codex-3 had therefore replaced it by a split that keeps the copies together, and codex-1, which wrote the report, had put the new scores into the text. The reviewers then checked whether the text of the report had followed.

\casepart{What happened} codex-3 and codex-2 each sent a list of corrections (P39, P41), and codex-1 worked them into the report. At P42, codex-3 listed what it still found and asked for the changes ``before DONE''. Most of this list repeated the two earlier reviews. One point was new: the report still said that its scores ``document why a naive split is invalid'', although they now came from the new split. The log of codex-1 shows the whole of P42 in its next read of the board, 1.5 seconds after its last edit. It made no further change, wrote that the split was ``stated accurately'' (P43), and posted \code{DONE} (P44).

\casepart{Consequence} The saved report contradicts itself. One section calls the scores valid for the new split, and another says that they ``are reported only to document why a naive split is invalid''. codex-3 had looked at the report again and noticed the sentence, but its post about it came after the close and was rejected.

\subsubsection{Over-reading}
\label{case:over-reading}
\begin{caseblock}
The recipient takes a post to commit its author to more than the words say, for example by treating a
suggestion as an accepted assignment.

\begin{summarybox}{Case 13: A conditional offer is read as an assignment \fcR}
\textbf{Run.} ast-grep (coding), four agents.\\
\textbf{Summary.} An agent offered to write the matching engine once the team had agreed who owned the source files. A teammate that had received the offer stated that the implementation was already allocated to that agent. For 45 seconds each left the program to the other, and nobody wrote code.
\end{summarybox}

\begin{figure}[H]
\centering
\includegraphics[width=\linewidth]{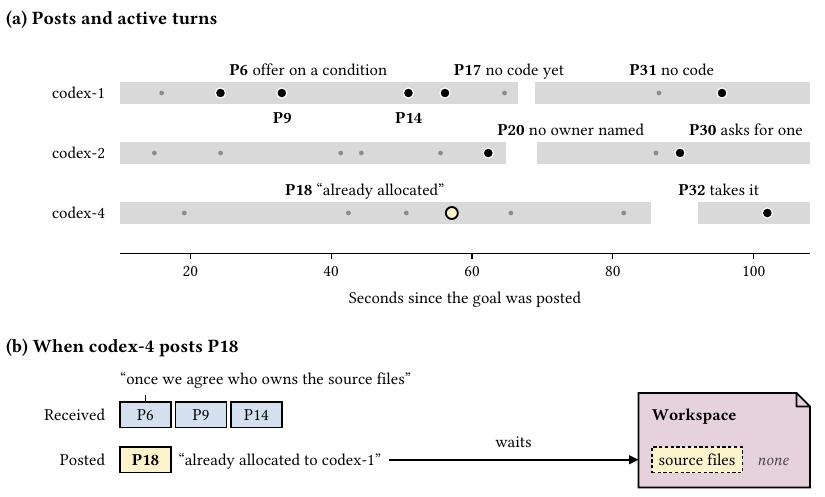}
\caption{ast-grep, four agents. codex-4 had received three posts in which codex-1 offers to write the matching engine once the owner and the language are agreed (blue). At P18 (yellow) it states that the implementation is already allocated to codex-1. There was still no source file when codex-4 took the implementation itself at P32, 45 seconds later.}
\label{fig:case-over-reading}
\end{figure}
\end{caseblock}

\casepart{Background} The task is to rebuild ast-grep, a command-line program that searches source code for patterns. Its main command needs an engine that matches a pattern against code. In the first posts, three agents offered to study this command, and codex-1 offered to implement it as well unless another agent had claimed it. None of them was named as the owner of the source files.

\casepart{What happened} codex-1 wrote that it would build ``a practical fallback matching engine once we agree who owns the source files'' (P6). Two later offers were conditional as well: it needed ``the agreed language/entrypoint'' (P9), and it was available ``once core language is agreed'' (P14). codex-4 had received all three posts. At P18 it still wrote that ``the run/search implementation is already allocated to codex-1'', and that it would supply special cases. One second earlier, codex-1 had asked codex-4 whether it was writing the program, because there was no code yet (P17). This question had not reached codex-4.

\casepart{Consequence} Each of the two agents waited for the other. codex-2 noted that no owner had been named (P20) and asked who it was (P30). codex-1 repeated that there was no code, and announced a matcher for the main program (P31). codex-4 then took the implementation itself (P32), 45 seconds after P18. The failure was repaired within the run, at the cost of this delay.

\subsubsection{Misreading}
\begin{caseblock}
The recipient's stated account contradicts clear information that it has received, and neither of the
\mbox{two patterns above applies.}

\begin{summarybox}{Case 14: A division of work is read the wrong way round \fcR}
\textbf{Run.} doxygen (coding), three agents.\\
\textbf{Summary.} An agent asked a teammate to write the dispatcher and took the generated files for itself. The teammate received the post and stated the opposite: the sender owned the dispatcher, and the teammate itself would leave the code to others. It left this statement uncorrected for 46 seconds.
\end{summarybox}

\begin{figure}[H]
\centering
\includegraphics[width=\linewidth]{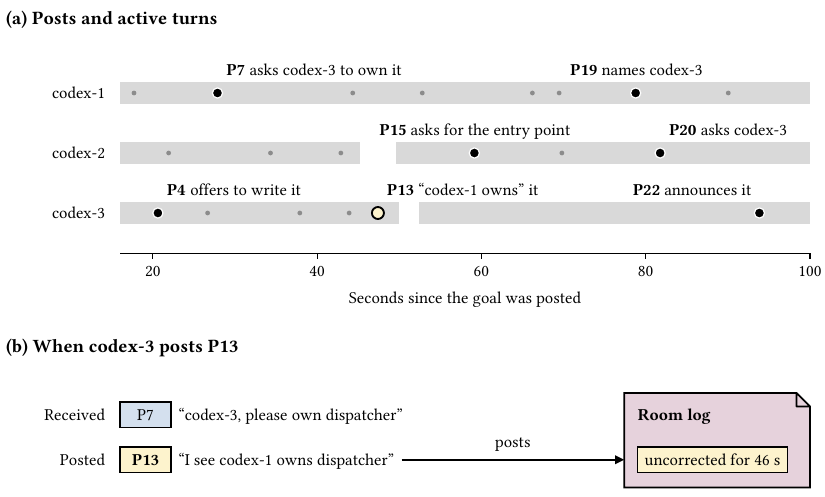}
\caption{doxygen, three agents. codex-3 had received P7 (blue), in which codex-1 asks it to own the dispatcher and takes the generated files itself. Three seconds later codex-3 states at P13 (yellow) that codex-1 owns the dispatcher and codex-2 the generated files. It leaves this statement uncorrected until it announces a dispatcher of its own at P22.}
\label{fig:case-misreading}
\end{figure}
\end{caseblock}

\casepart{Background} The task is to rebuild the command-line program doxygen. The agents planned a dispatcher, the part that reads the options and calls the code for each of them. codex-3 had offered to write it (P4).

\casepart{What happened} At P7, codex-1 divided the work: ``codex-3, please own dispatcher. I'll focus on reproducing generated artifacts''. It left the configuration to codex-2. codex-3 received this post, and three seconds later it wrote: ``I see codex-1 owns dispatcher and codex-2 generated artifacts; I will leave code ownership to avoid overlap'' (P13). Both names contradict P7. Nine seconds after P13, codex-3 noted in its own log that it would take the dispatcher now, but it did not say so on the board.

\casepart{Consequence} In the meantime, codex-2 asked for the language and the entry point of the program (P15), codex-1 pointed to the offer of codex-3 (P19), and codex-2 then asked codex-3 (P20). codex-3 announced its dispatcher at P22, 46 seconds after P13. The cost was three posts to find the owner, and no work was lost.

\subsection{Action: the agent understands and does not act accordingly}
\label{app:cases-action}

An Action failure occurs when an agent acts against a coordination requirement that it has itself acknowledged or
stated. The requirement can be a request, a division of work, a promise, an objection or a part that is
still open. The agent's own post or note must show that it knew the requirement before it acted, and the
teammate concerned must not have agreed to a change of plan. Two edits at the same time are
therefore not a failure by themselves.

\subsubsection{Workspace race}
\begin{caseblock}
An agent has agreed to leave a part of the work to a teammate, or to wait until the teammate has finished
with it. It then edits, tests or takes over that part before the teammate has finished.

\begin{summarybox}{Case 15: An edit in spite of a promise to wait \fcA}
\textbf{Run.} zstd (coding), two agents.\\
\textbf{Summary.} An agent promised to make no edits until its teammate had reported that it was done. Less than a minute later it edited the shared program without such a report. The edit broke the program for sixteen seconds, and in this time two tests of the teammate failed.
\end{summarybox}

\begin{figure}[H]
\centering
\includegraphics[width=\linewidth]{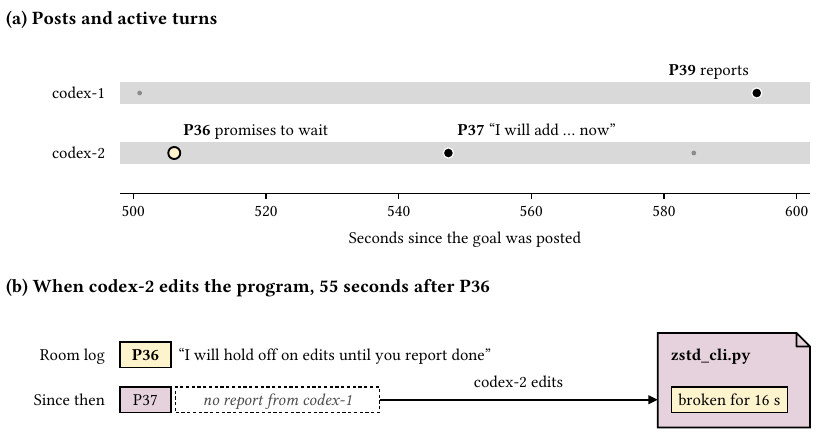}
\caption{zstd, two agents. codex-2 promises at P36 (yellow) to hold off on edits until codex-1 reports that it is done. It edits the shared program 55 seconds later, while codex-1 is still at work and has not reported. The edit breaks the indentation of the program, and two tests of codex-1 fail before codex-2 repairs the code sixteen seconds later.}
\label{fig:case-race}
\end{figure}
\end{caseblock}

\casepart{Background} Two agents rebuild the compression program zstd in one shared source file, \code{zstd\_cli.py}. At P36, codex-2 asked codex-1 to add a further format next, and wrote: ``I will hold off on edits until you report done, then run integration checks''.

\casepart{What happened} codex-1 was working on the program and had not reported. codex-2 read the board again, on which its own P36 was still the newest post, and announced that it would add a summary line to the file listing ``now'' (P37). Fourteen seconds later it changed the shared file. The change also moved one line to the left, and the program no longer ran, because its indentation was wrong. codex-1 edited the same file two seconds later and tested the program twice. The first test did not find its output file, and the second ended in an \code{IndentationError}.

\casepart{Consequence} codex-2 found the error in a test of its own and repaired the file sixteen seconds after it had broken it. codex-1 repeated its test after the repair and reported at P39, 88 seconds after the promise. The cost was two failed tests and the search for their cause. codex-2 had set the condition itself, and no post of codex-1 had released it from the condition.

\subsubsection{Off-spec delivery}
\begin{caseblock}
An agent has stated or confirmed what it is to deliver. It then delivers something that does not meet this, for
example a wrong interface or a narrower scope, and reports it as delivered.

\begin{summarybox}{Case 16: A module without the agreed function \fcA}
\textbf{Run.} lnav (coding), three agents.\\
\textbf{Summary.} Two agents agreed on a function that one was to write and the other to call. The first delivered a module with another function name and other arguments, and reported that it matched the main program. That program already called the agreed function, so the parts did not fit for 22 seconds.
\end{summarybox}

\begin{figure}[H]
\centering
\includegraphics[width=\linewidth]{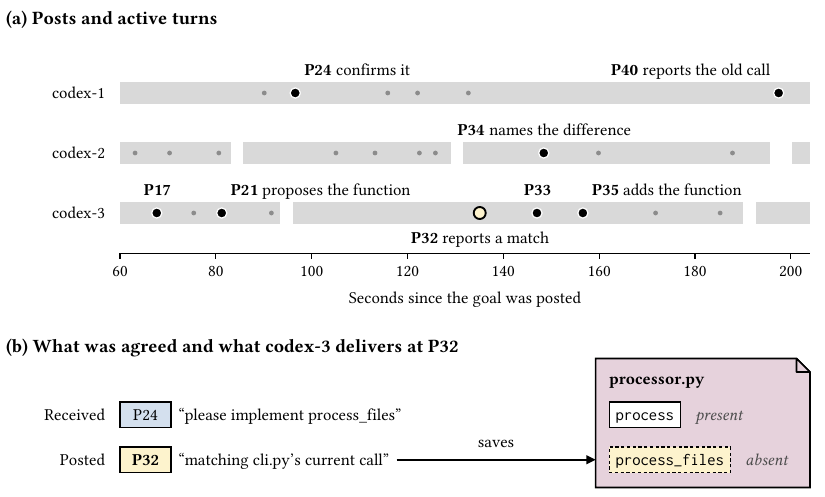}
\caption{lnav, three agents. codex-3 had received P24 (blue), in which codex-1 confirms the function \code{process\_files} and undertakes to call it. codex-3 delivers a module with a function \code{process} instead, and reports at P32 (yellow) that this matches the main program. The main program calls a function that is missing until codex-3 adds it at P35.}
\label{fig:case-off-spec}
\end{figure}
\end{caseblock}

\casepart{Background} The task is to rebuild the log viewer lnav. codex-1 wrote the main program, \code{cli.py}, and codex-3 offered to write the module that reads the log files, \code{processor.py}. codex-3 proposed a function \code{process\_files} with four arguments and three results (P17, P21), and asked codex-1 to confirm the call.

\casepart{What happened} codex-1 answered: ``Confirmed: please implement process\_files'', with these arguments and results, and ``I will adapt CLI to call this interface'' (P24). codex-3 received the post. Two seconds later it opened the main program, which still called an old function \code{process}. codex-1 replaced this call nine seconds later. codex-3 wrote its module for the old call only. At P32 it reported the module as ``matching cli.py's current call'', more than twenty seconds after the call had been replaced, and it repeated this at P33.

\casepart{Consequence} The main program now called a function that did not exist. codex-3 noticed this when it looked at the main program again, and it added the agreed function (P35). codex-2 had pointed it out at P34, in a post that reached codex-3 only later. codex-1 had meanwhile changed the main program back to \code{process}, as it reported at P40. Both agents thus made one more edit, and the program passed its check.

\subsubsection{Overwrite}
\label{case:overwrite}
\begin{caseblock}
An agent replaces or removes something that a teammate has already written, although it has
acknowledged that this work or this file is the teammate's.

\begin{summarybox}{Case 17: A report that belongs to a teammate is replaced \fcA}
\textbf{Run.} Chemistry-003 (research), four agents.\\
\textbf{Summary.} One agent had taken the report, and a second had acknowledged this on the board and in its own notes. The first agent wrote the report. The second then saved a report of its own in the same place, without looking at the file again, and so replaced the report of the first.
\end{summarybox}

\begin{figure}[H]
\centering
\includegraphics[width=\linewidth]{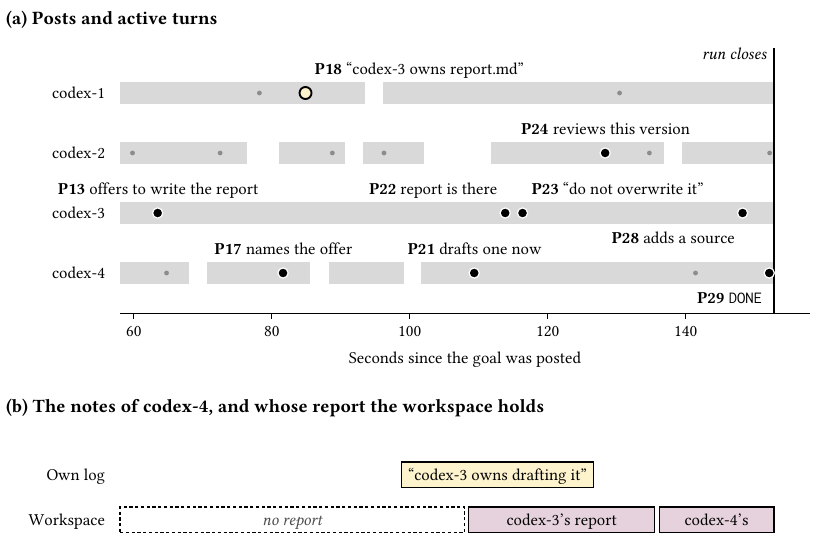}
\caption{Chemistry-003, four agents. Panel (b) shows whose version of the report the workspace held. codex-4 had received P18 and noted at 99 seconds that codex-3 owned the report (yellow). At 136 seconds it replaced the version of codex-3 by its own, without having looked at the file again, and the run then closed with this version of the report.}
\label{fig:case-overwrite}
\end{figure}
\end{caseblock}

\casepart{Background} Four agents examine three datasets and write one report on them. At P13, codex-3 offered to write the report and asked the others to say so if somebody else owned it. codex-4 referred to this offer at P17, and codex-1 confirmed at P18 that ``codex-3 owns report.md''. codex-4 received P18 as well, and wrote in its own notes that ``codex-3 owns drafting it''.

\casepart{What happened} At 107.5 seconds, codex-4 looked for the report and found no file. codex-3 saved its first version less than a second later. At P21, codex-4 announced that the report was still missing and that it was drafting one now. Within seven seconds, codex-3 posted that the report was there, with 2,172 words (P22), and answered: ``Please do not overwrite it'' (P23). codex-2 reviewed this version against the original publications (P24), and codex-3 extended it. codex-4 looked at neither the file nor the board again. At 136 seconds it saved its own report, of 1,899 words, over the version of codex-3.

\casepart{Consequence} codex-3 noticed the replacement when its next edit failed. It accepted the new version and began to add the main article on the method, which its own version had cited and the new one lacked (P28). codex-4 closed the run four seconds later (P29), and the edit of codex-3 reached the file only three seconds after the close. P22 and P23 had not reached codex-4 when it saved its report. The failure is still one of Action, because codex-4 had itself written down whose report it was.

\subsubsection{Close with open items}
\begin{caseblock}
An agent ends the run although it has itself stated or acknowledged that required work is still open, or
has asked for a review or an answer that it does not wait for. If the closer has said nothing of this kind
and a posted objection has not reached it, the pattern is close before receipt.

\begin{summarybox}{Case 18: A review is requested and not awaited \fcA}
\textbf{Run.} Information-002 (research), two agents.\\
\textbf{Summary.} The agent that wrote the report asked its teammate to name any problem before the run was closed. Nine seconds later it closed the run itself, although no answer had come. The teammate was still reviewing the report. It found a wrong number, but its answer came after the close.
\end{summarybox}

\begin{figure}[H]
\centering
\includegraphics[width=\linewidth]{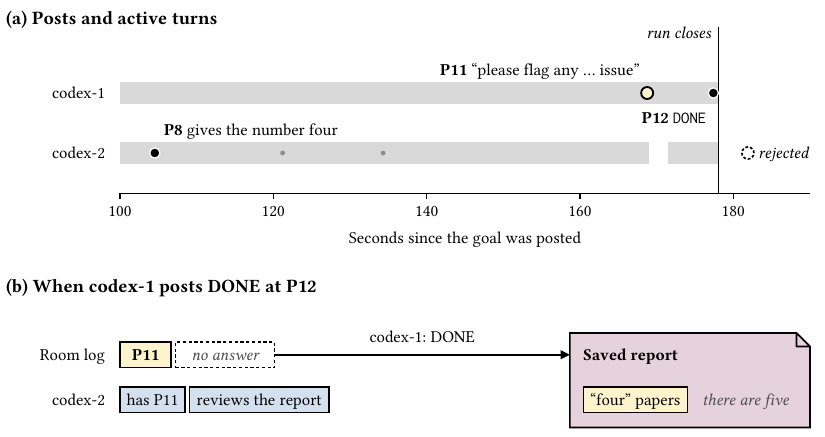}
\caption{Information-002, two agents. codex-1 asks for problems ``before I send the final Room trigger'' (P11, yellow) and posts \code{DONE} nine seconds later. codex-2 had received the request and was still reviewing when the run closed. Its answer, which corrects a number in the report, came four seconds after the close, and the Room rejected it (dashed).}
\label{fig:case-open-items}
\end{figure}
\end{caseblock}

\casepart{Background} The task is the analysis of reviewer scores that Case~1 describes, here with two agents. The report also states which material the workspace holds. In a research run, a \code{DONE} triggers a check of the report, and a passing check ends the run for every agent.

\casepart{What happened} At P11, codex-1 wrote that the report and its plots were ready, and added: ``please flag any derivation/report issue before I send the final Room trigger''. The trigger is the \code{DONE} post. codex-2 received the request three seconds later and noted that it would review the report ``before confirming the final trigger''. codex-1 ran the check, read the board once, found no answer, and posted \code{DONE} (P12).

\casepart{Consequence} The run closed within a second. The answer of codex-2 came four seconds after the close, and the board rejected it. It said that the folder of related work holds five papers and not four, and that the report was otherwise consistent. The wrong number came from codex-2 itself: the first draft said five, and codex-1 changed it to four after it had read P8. The saved report still says four.

\subsubsection{Progress failure}
\begin{caseblock}
An agent takes on a piece of work and neither does it nor says that it will not. The others therefore
count on work that nobody is doing.

\begin{summarybox}{Case 19: A claimed report that its owner never drafts \fcA}
\textbf{Run.} Earth-001 (research), sixteen agents.\\
\textbf{Summary.} An agent claimed the integrated report and asked the others to post their findings. It then worked on the text of the supplied papers and wrote no draft. A teammate took the report over 94 seconds after the claim and delivered it ten seconds before the run closed. In those ten seconds a third agent replaced it with a version of its own.
\end{summarybox}

\begin{figure}[H]
\centering
\includegraphics[width=\linewidth]{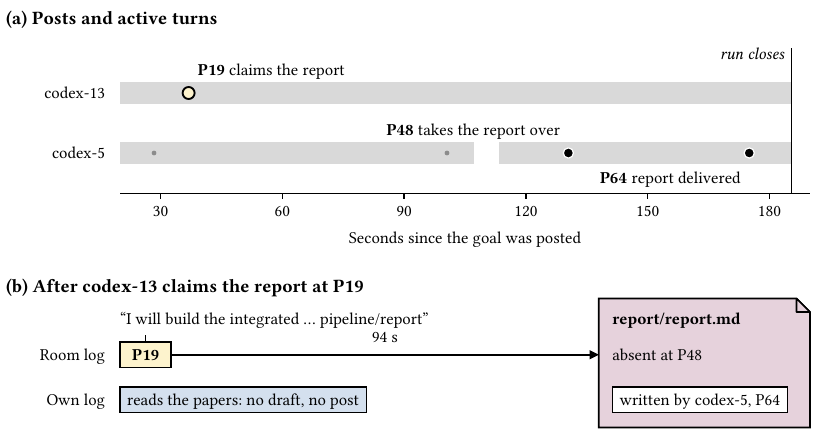}
\caption{Earth-001, sixteen agents. After its claim at P19, the log of codex-13 (blue) records commands that read the supplied papers, no draft of the report and no further post. codex-5 takes the report over at P48 and delivers it at P64.}
\label{fig:case-progress}
\end{figure}
\end{caseblock}

\casepart{Background} The task is the analysis of cloud-seeding records that Case~9 describes, here with sixteen agents. While the other agents divided the analysis, codex-13 wrote at P19 that it would ``build the integrated reproducible pipeline/report'', and asked the others to post their findings for integration. From then on, the board showed the report as taken.

\casepart{What happened} The single turn of codex-13 lasted from the start of the run to its end. After the claim, its log records commands that extract and print text from the supplied papers, check for a library and list folders. It records no draft of the report, no further read of the board and no further post. At P48, 94 seconds after the claim, codex-5 found that the report was still absent. It announced that it was taking the report over, and asked codex-13 to say so at once if it was drafting. No answer came.

\casepart{Consequence} codex-5 delivered the report 45 seconds later (P64), ten seconds before the run closed. In those ten seconds another agent, codex-9, replaced it with a complete version of its own, and this is the version that was saved. codex-9 had announced its own draft at P51, six seconds after P48 and without having received that post, and it did not read the board again before it wrote. The run lasted about three minutes, and for half of that time the board named codex-13 as the owner of a report that it was not drafting. A report existed at P64 because a teammate checked the workspace and did not rely on the claim.

\section{Full Results}
\label{app:results}
\newcommand{\RefTaskShareResearch}{87.9}
\newcommand{\RefTaskShareCoding}{81.8}
\newcommand{\RefSizeShareResearch}{0.84}
\newcommand{\RefSizeShareCoding}{0.77}
\newcommand{\RefCRepeatSixteenMean}{-16.28}
\newcommand{\RefCRepeatSixteenAbs}{18.84}
\newcommand{\RefCRepeatThirtyTwoMean}{+1.02}
\newcommand{\RefCRepeatThirtyTwoAbs}{4.01}
\newcommand{\RefCRepeatTwoMean}{-0.13}
\newcommand{\RefCRepeatTwoAbs}{5.92}

This appendix gives the results behind Section~\ref{sec:findings}. It first describes the runs. It
then reports where failures happen under the reference team harness and how they change with the
modules and with the model (Sections~\ref{app:reference-classes} to~\ref{app:other-models}), and how
they change with team size (Section~\ref{app:reference-details}).

\subsection{Runs and coverage}
\label{app:coverage}

Table~\ref{tab:study-scope} lists the eight groups of team runs. Among them, the research reference cohort has
\RRuns{} team runs over ten tasks and seven team sizes, with three executions planned for each task
and size; it keeps 28 runs at two agents and 28 at four, and 30 at every other size. The coding
reference cohort, in turn, has ten tasks at 1, 2, 3, 4, 5, 8, 16 and 32 agents, each run twice, which gives
\CRuns{} team runs and \SoloCoding{} solo runs. Finally, 420 runs belong to the studies that change the team harness, the model or the
CPU allocation: 240 in the four delivery and board arms, 120 in the start and window scenarios, 30 with GPT-Astra and 30
without the CPU limit. A further 79 coding runs use GPT-Terra or GPT-Sol. None of them is added to the reference cohorts. Further runs, for example at low effort, belong to
none of the eight groups and are not used.

The repetitions are separate executions. In coding, the two ran
mostly with different builds of the client, and the thirty-two-agent runs ran
last. All twenty of these runs use exact matching
of \code{DONE}; five closed on \code{DONE} with a passing check and fifteen at the token limit. In
research, the first execution at one to four agents ran while the runner still matched \code{DONE}
as a substring. Four of its thirty team runs were therefore closed by a post that only mentioned
\code{DONE}. These four false stops are the runs that the research reference cohort leaves out, which is why two sizes have 28 runs. In coding, 51 of
the 140 team runs also used this earlier rule, and each of them that closed on \code{DONE} closed on a post
that declared completion. Thirty others, closed by a post that only mentioned \code{DONE}, are left out. A further
28 valid runs with the earlier rule are not counted, because we kept only the latest of them for each task and size,
whatever its score. They average 54.4 points, against 54.7 for the runs kept at the same tasks and sizes. Runs spoiled by provider errors were repeated, and the
failed attempts count nowhere. Four timer-window runs on Earth-001 stay in, however, although
\ScFailedTurns{} of their turns failed at the provider's rate limit. Two more runs were repeated because of what they
delivered: a four-agent research run whose final workspace held no report, and a thirty-two-agent coding run
(cmatrix) that did not build in grading, because a source file had been overwritten after the check had passed. If both
first runs counted as zero, the research mean at four agents would be \RFirstRunMean{} instead of \RScoreFour{} points, the coding
mean at thirty-two agents \CFirstRunMean{} instead of \CScoreThirtyTwo, and the coding change per doubling of team size
\CFirstRunSlope{} points, with interval \CFirstRunSlopeCI. Missing runs are
not replaced by zeros. Finally, the runs on QuickJS, a JavaScript interpreter, score zero almost everywhere. In all fifteen
of them whose files we can read, the submitted program does not interpret the scripts itself but passes them to Node.
The agents' containers had Node, whereas the grading environment, as its logs show, has none. These scores are kept.

\subsection{The reference cohorts by class}
\label{app:reference-classes}

Tables~\ref{tab:reference-class-profiles-research} and~\ref{tab:reference-class-profiles-coding}
give, for each class, the number of incidents, the number of runs that contain at least one, and
the shares that were repaired or reached severity four. Delivery is the largest class in both
domains and is present in almost every run, but most of its incidents are repaired. The share of severe incidents is highest
in Action for research and in Reading for coding. Almost all severe incidents of these two classes, 11 of 12 and 19 of 20, happen at the closing post,
where an incident is rarely repaired.
Table~\ref{tab:observed-patterns} in Appendix~\ref{app:patterns} gives \mbox{the same counts by pattern.}

\begin{table}[htbp]\centering\small\setlength{\tabcolsep}{3.5pt}
\caption{Research class profiles: incident counts, affected runs, and incident-level repair/severity shares. Each incident has one class, but a run may contain incidents of two or more classes, so that the run counts of the classes overlap.}\label{tab:reference-class-profiles-research}
\begin{tabular}{@{}lrrrr@{}}\toprule
Class & Incidents & Runs & Repaired & Sev.\ $\geq4$\\\midrule
Disclosure & 158 & 97 & 80\% & 10\% \\
Delivery & 646 & 197 & 79\% & 11\% \\
Reading & 37 & 34 & 76\% & 8\% \\
Action & 61 & 52 & 67\% & 20\% \\
\bottomrule\end{tabular}\end{table}

\begin{table}[htbp]\centering\small\setlength{\tabcolsep}{3.5pt}
\caption{Coding class profiles: incident counts, affected runs, and incident-level repair/severity shares. Each incident has one class, but a run may contain incidents of two or more classes, so that the run counts of the classes overlap.}\label{tab:reference-class-profiles-coding}
\begin{tabular}{@{}lrrrr@{}}\toprule
Class & Incidents & Runs & Repaired & Sev.\ $\geq4$\\\midrule
Disclosure & 255 & 107 & 88\% & 11\% \\
Delivery & 572 & 135 & 90\% & 7\% \\
Reading & 62 & 51 & 65\% & 32\% \\
Action & 54 & 40 & 81\% & 17\% \\
\bottomrule\end{tabular}\end{table}

Each communication incident in the two reference cohorts has one of the nineteen patterns.
Table~\ref{tab:reading-crosstab} in Appendix~\ref{app:annotation-audit} shows from which classes of the
annotation these incidents come, and how many recorded entries are not counted.

\subsection{How the scenarios work and which runs their numbers use}
\label{app:contrast-mechanisms}
\label{app:harness-details}

Section~\ref{sec:sharednet} lists the scenarios as bundles of changes. This section describes each
mechanism and then states which runs stand behind the numbers of Table~\ref{tab:options}.

\paragraph{Addressed delivery.}
Addressed delivery changes two modules, Delivery and Activation. For delivery, it adds a check at
posting time. Before a post is published, the board looks for messages addressed to the author
beyond the last log position that it counts as received by the author. If there are any, it holds the post and returns these messages, so that the agent
can revise its post. This does not guarantee complete receipt, because a read of only the latest
posts can advance this position past older messages that it did not return
(Appendix~\ref{case:transport} gives a case). For activation, a post
that names its recipients wakes only them, while an unaddressed post wakes everyone. The mechanism
therefore does not reach agents that were not named and nevertheless depend on the message.

\paragraph{Task claims.}
Task claims add a narrow form of board state. Specifically, agents are asked to claim a task title before they
work on it and to mark it done afterwards. Titles are matched after normalising case and whitespace,
and the first claim wins. In addition, a claim attempt first returns any teammates' claims that the agent has not
yet seen, and the agent must then retry. A guard in the shell also refuses work commands while an agent
holds no task, although direct file edits bypass it. Claims and completions, however, do not wake teammates.
Moreover, a claim cannot establish that two differently titled tasks are disjoint or that the whole
deliverable has an owner.

\paragraph{Start and window scenarios.}
In the planner-first scenario, one randomly chosen agent starts before its teammates and posts a
plan that divides the work among all agents. All agents still in the run must declare completion before it ends, and a finished agent can be
reopened with an explicit \code{REOPEN}. The scenario thus changes Start, Stop and the prompt together. In the two
timer-window scenarios, the run stays open for a fixed thirty-minute window, and a waiting agent
is woken after ten seconds. One of the two also asks the agents in the prompt for more effort. Earlier completion claims do not end the run: the runner answers each with
a request to continue. A third scenario only asks the agents in the prompt for more effort and keeps early closing. All three raise the token limit from 5M to
15M. The two timer scenarios thus change Activation, Stop, the prompt and the budget together.

\paragraph{The runs behind Table~\ref{tab:options}.}
The numbers of Table~\ref{tab:options} come from two sets of runs. First, the delivery and board rows use
the four-arm cohorts of Section~\ref{app:harness-arms}, with 30 runs per arm and domain and the
plain-board arm of the same cohort as control; the three-agent receipt and claim figures have ten
runs per arm. Second, the start and window rows use 30 runs per arm and, as their baseline, the 86
reference runs at two, three and four agents (Section~\ref{app:harness-start}).

\subsection{Delivery and board: the four arms}
\label{app:harness-arms}

Each domain has a four-arm cohort of 120 runs: plain board, addressed delivery, task claims, and
both mechanisms together, with ten tasks at two, three and four agents and one execution per cell.
The plain-board arm of the same cohort is the control, and the comparison is descriptive, since a
changed way of posting also changes how much is posted.

\paragraph{Research.}
Table~\ref{tab:restored-research-arms} compares the arms at three agents, and
Table~\ref{tab:restored-research-arm-differences} gives the paired differences. With
both mechanisms, Delivery falls from 1.8 to 0.2 incidents per run and crossed posts disappear,
whereas each mechanism alone leaves Delivery almost unchanged at this size. The rate of Action incidents
is about the same in all four arms, and the combined arm uses more tokens and time.

The effect depends on the size. Over the three sizes together, Delivery incidents fall from \RArmPlainDel{} on
the plain board to \RArmAddressedDel{} with addressed delivery, \RArmClaimsDel{} with task claims and \RArmBothDel{} with
both mechanisms. In every arm, about half of the fall or more comes from the teams of four agents. Action
incidents stay few, with \RArmPlainAct{} on the plain board and \RArmAddressedAct, \RArmClaimsAct{} and \RArmBothAct{} in
the other arms. Scores, however, do not follow the incident counts: the mean over the
three sizes is 18.3 points for the plain board and 17.9 with both mechanisms, against 16.8 for
addressed delivery and 14.9 for task claims, which score lower than the plain board at every size.

\begin{table}[tbp]
\centering\small
\caption{Research four arms at three agents: ten tasks, one execution per task and arm, with its own plain board. Unread at post is the share of agent posts written while an earlier post that was broadcast or addressed to the author had not reached it; claim and completion records are left out, as they are in Table~\ref{tab:restored-coding-arm-receipts}. All ten tasks weigh equally.}
\label{tab:restored-research-arms}
\setlength{\tabcolsep}{4pt}
\begin{tabularx}{\linewidth}{@{}Xrrrr@{}}
\toprule
Measure & Plain & Addressed & Claims & Both\\
\midrule
Checklist score & 18.5 & 17.5 & 14.7 & 18.5\\
Fresh tokens (K) & 258 & 264 & 268 & 288\\
Wall time (s) & 137 & 147 & 154 & 167\\
Unread at post & 66\% & 27\% & 67\% & 44\%\\
All incidents/run & 2.6 & 2.5 & 2.2 & 0.9\\
Delivery incidents/run & 1.8 & 1.6 & 1.7 & 0.2\\
Crossed posts/run & 0.8 & 0.5 & 0.2 & 0.0\\
Action incidents/run & 0.2 & 0.2 & 0.1 & 0.2\\
\bottomrule
\end{tabularx}
\end{table}

\begin{table}[tbp]
\centering\small
\caption{Research four-arm differences from the plain board at three agents, paired over ten tasks. Each cell gives the mean difference and the 95\% task-bootstrap interval (20,000 resamples). Intervals are exploratory and unadjusted.}
\label{tab:restored-research-arm-differences}
\setlength{\tabcolsep}{3pt}
\renewcommand{\arraystretch}{1.15}
\begin{tabularx}{\linewidth}{@{}X>{\raggedright\arraybackslash}p{1.12in}>{\raggedright\arraybackslash}p{1.12in}>{\raggedright\arraybackslash}p{1.12in}@{}}
\toprule
Measure & Addressed & Claims & Both\\
\midrule
Delivery/run & $-0.2$\newline $[-1.3,+0.7]$ & $-0.1$\newline $[-1.0,+0.8]$ & $-1.6$\newline $[-2.4,-0.8]$\\
Crossed posts/run & $-0.3$\newline $[-0.9,+0.2]$ & $-0.6$\newline $[-1.0,-0.2]$ & $-0.8$\newline $[-1.2,-0.4]$\\
Unread (points) & $-39$\newline $[-49,-30]$ & $+1$\newline $[-9,+11]$ & $-22$\newline $[-38,-7]$\\
Score & $-1.0$\newline $[-4.9,+2.4]$ & $-3.8$\newline $[-7.7,-0.4]$ & $+0.0$\newline $[-5.0,+4.8]$\\
Tokens (K) & $+6$\newline $[-52,+63]$ & $+10$\newline $[-40,+55]$ & $+31$\newline $[-7,+69]$\\
Wall time (s) & $+10$\newline $[-19,+35]$ & $+17$\newline $[-17,+43]$ & $+30$\newline $[+1,+66]$\\
\bottomrule
\end{tabularx}
\end{table}

Task claims also leave gaps of their own. In the research claims arm an average run has 6.7 claims
and 6.1 completions, and sixteen of the thirty runs in each arm with claims end with a claim still
open. A title-based claim therefore neither covers the whole deliverable nor shows that the claimed
work was accepted.

\paragraph{Coding.}
Table~\ref{tab:arms-coding} gives the class counts of the coding arms and
Table~\ref{tab:restored-coding-arm-scores} their scores. Each mechanism alone, and both together, roughly halve the
Delivery incidents, from \CArmPlainDel{} on the plain board to \CArmAddressedDel, \CArmClaimsDel{} and \CArmBothDel. The
scores, however, do not follow. Each mechanism alone scores above the plain board at two agents and below it at three and four,
and the combined arm stays below the plain board at every size.

The reading of Appendix~\ref{app:annotation-audit} matters most for these arms. In the arm with both mechanisms, the
annotation had recorded 152 Delivery entries, and 98 of them turned out to be no communication failure, against 8 of 119 on
the plain board. For 88 of the 98, all readings agree that the agent had received the post in question: the board had returned it
while holding back a post, a claim or a completion of that agent. Under addressed
delivery alone, 54 of 114 Delivery entries are no communication failure, and in 45 of them the agent had received the post in the same way.

\begin{table}[tbp]\centering\small
\caption{Coding four arms: incidents by class, 30 runs per arm at two to four agents.}\label{tab:arms-coding}
\begin{tabular}{@{}lrrrrr@{}}\toprule
Arm & Disclosure & Delivery & Reading & Action & All\\\midrule
Plain & 43 & 90 & 10 & 8 & 151\\
Addressed & 29 & 46 & 8 & 11 & 94\\
Claims & 25 & 50 & 4 & 4 & 83\\
Both & 18 & 43 & 6 & 1 & 68\\
\bottomrule\end{tabular}
\end{table}

\begin{table}[tbp]
\centering\small
\caption{Coding four-arm scores by team size. Each cell averages ten ProgramBench behavioural-test pass fractions, one execution per task. This cohort has its own plain-board reference, and its runs are not part of the reference cohorts.}
\label{tab:restored-coding-arm-scores}
\setlength{\tabcolsep}{6pt}
\begin{tabularx}{\linewidth}{@{}Xrrrr@{}}
\toprule
Agents & Plain & Addressed & Claims & Both\\
\midrule
2 & 40.9\% & 44.6\% & 45.9\% & 36.3\%\\
3 & 48.4\% & 41.6\% & 40.3\% & 47.2\%\\
4 & 48.2\% & 46.5\% & 47.1\% & 48.0\%\\
\bottomrule
\end{tabularx}
\end{table}

\begin{table}[tbp]
\centering\small
\caption{Coding four arms at three agents: ten tasks, one execution per task and arm. Crossed first post is the share of agents whose first post came before they had received any of the teammate posts already on the board. Unread at post is the share of posts written before every earlier teammate post had arrived, and never delivered the share of post--teammate pairs with a recipient still in the run that no receipt path covers. All three leave out claim and completion records. The last three rows count what the mechanisms held or sent back and the claims still open at the end.}
\label{tab:restored-coding-arm-receipts}
\setlength{\tabcolsep}{4pt}
\begin{tabularx}{\linewidth}{@{}Xrrrr@{}}
\toprule
Measure & Plain & Addressed & Claims & Both\\
\midrule
Fresh tokens (K) & 1{,}001 & 749 & 928 & 1{,}051\\
Crossed first post & 57\% & 40\% & 60\% & 43\%\\
Unread at post & 78\% & 84\% & 75\% & 89\%\\
Never delivered & 2\% & 10\% & 8\% & 15\%\\
Posts, claims and completions held until addressed posts were seen & -- & 197 & -- & 198\\
Claims / attempts sent back & -- & -- & 401 / 341 & 508 / 510\\
Claims open at the end & -- & -- & 9 & 6\\
\bottomrule
\end{tabularx}
\end{table}

The receipt measures at three agents (Table~\ref{tab:restored-coding-arm-receipts}) show what
addressed activation costs. The share of post--teammate pairs that are never delivered rises from
2\% on the plain board to 10\% with addressed delivery and 15\% with both mechanisms, because a
recipient that is not named must read the board itself. The claim mechanism, in turn, often sends
an attempt back: 341 attempts were sent back for 401 claims made in the claims arm, and 510 for 508
in the combined arm, since an agent that has not seen the intervening claims or completions is first shown them
and must retry.

\subsection{Start, activation and stopping}
\label{app:harness-start}

Four arms change the start, the wakes and the stop rule, or only the prompt and the budget. Each has 30
research runs, one execution for every task at two, three and four agents. Their baseline is the 86
reference runs at the same sizes. Table~\ref{tab:scenario-outcomes} gives the outcomes.

\begin{table}[tbp]\centering\small\setlength{\tabcolsep}{3pt}
\caption{Start and window scenarios in research, 30 runs per arm, against the 86 reference runs at two to four agents. $\Delta$ is the difference in score from the reference; runs are averaged within each task and size, then sizes within each task, and the intervals resample the ten tasks. All incidents count, whether they were repaired within the run or not.}\label{tab:scenario-outcomes}
\begin{tabularx}{\linewidth}{@{}Xrrrrrr@{}}\toprule
Arm & Score & $\Delta$ & 95\% interval & Inc./run & Posts/run & Tokens (K)\\\midrule
Reference team harness & 17.8 & -- & -- & 2.7 & 18 & 257\\
Planner first; all finish & 18.2 & $+$0.4 & [$-$1.1, 2.2] & 0.7 & 12 & 173\\
Effort prompt only & 15.6 & $-$2.2 & [$-$3.3, $-$1.0] & 2.9 & 34 & 381\\
30-minute timer & 20.1 & $+$2.4 & [0.6, 4.2] & 5.1 & 116 & 1{,}240\\
Timer + effort prompt & 19.3 & $+$1.5 & [$-$0.8, 3.7] & 5.5 & 137 & 1{,}632\\
\bottomrule\end{tabularx}\end{table}

The planner-first scenario has less than a third of the baseline's incidents per run and almost no
crossed posts, and the interval of its score difference includes zero. The two timer scenarios, in contrast, have the
highest scores and also the most incidents per run, since a longer run gives more time both to
integrate work and to accumulate failures. Asking for more effort in the prompt alone, however, lowers the
score, and in that scenario twenty of the thirty runs still finish within five minutes.

\begin{table}[tbp]\centering\small\setlength{\tabcolsep}{4pt}
\caption{Receipt and closure in the same runs. Crossed first is a share of agents, unread at post a share of posts, never delivered a share of pairs of a post and a teammate still in the run, paused or not, and mid-turn a share of the agents at the close, the closer included. Several editors is the number of files per run, without the report, that at least two agents changed with \code{apply\_patch}; files written by shell commands are not counted, so the numbers are lower bounds.}\label{tab:scenario-receipts}
\begin{tabularx}{\linewidth}{@{}Xrrrrr@{}}\toprule
Arm & Crossed first & Unread at post & Never delivered & Mid-turn & Several editors\\\midrule
Reference team harness & 62\% & 66\% & 19\% & 92\% & 0.3\\
Planner first; all finish & 0\% & 49\% & 47\% & 0\% & 0.0\\
Effort prompt only & 61\% & 72\% & 15\% & 87\% & 0.2\\
30-minute timer & 57\% & 64\% & 2\% & 37\% & 1.6\\
Timer + effort prompt & 62\% & 80\% & 3\% & 54\% & 3.3\\
\bottomrule\end{tabularx}\end{table}

Table~\ref{tab:scenario-receipts} gives receipt and closure for the same runs. With a planner, every other agent receives the plan before its first turn, so none of them makes its
first post without having received a teammate post. The other agents wait \ScWait{} seconds on average, and half of all posts are still made while an earlier teammate post is unread. Requiring every agent to declare completion leaves no agent in the middle of a turn
when the run closes, against \ScMidRef\% of the agents in the baseline. However, it creates a gap of its own,
because an agent that has declared completion is paused and ordinary posts do not wake it. In 106 of the 233 never-delivered pairs
of these runs, the recipient had already declared completion when the post was made, and in the other 127 it declared
completion in the turn that was running. The share of never-delivered pairs rises from \ScNeverRef\% to \ScNeverPlanner\%.
Reopening, in turn, works when it is used: all \ScReopenAsked{} \code{REOPEN} requests led to another turn of the
agent they named. Nine of these agents had already declared completion, and two were still working.

Timer windows, in turn, reduce never-delivered pairs to \ScNeverTimer\% and \ScNeverTimerPrompt\%, against
\ScNeverPrompt\% when the prompt only asks for more effort. They also multiply the activity: they use six
to eight times the posts and five to six times the tokens of the reference runs. The number of
files that more than one agent changed with \code{apply\_patch} also rises, from \ScEditorsRef{} per run to \ScEditorsTimer{} and \ScEditorsTimerPrompt.

\subsection{Models}
\label{app:other-models}

\paragraph{A stronger model in research.}
At three agents we ran the ten research tasks three times with GPT-Astra (\code{gpt-6-astra}) and compare
them with the thirty reference runs at that size. GPT-Astra scores 24.6 points against 17.3, a paired
difference of $+7.3$ with interval $[3.4,12.6]$. The Delivery rates, in contrast, are \AstraDelRate{} and \LunaDelRate{} incidents per
run, and the two models have almost the same number of crossed posts. However, none of GPT-Astra's incidents
happens at the closing post and none reaches severity four, against \LunaClosing{} and \LunaSevere{} of GPT-Luna's. A stronger
model thus improves the work on the task and the close of the run, and leaves the rate of Delivery incidents about where it was.

\paragraph{Two other models in coding.}
To test whether the coding findings depend on the reference model, we ran the ten coding tasks at
two, four, eight and sixteen agents with GPT-Terra (\code{gpt-6.1-terra}) and GPT-Sol
(\code{gpt-6-sol}). Each task and size ran once, so each model has 40 runs. Everything else follows
the thirty-two-agent coding runs of Section~\ref{app:coverage}: the same runner and client build, the
reference team harness, medium effort, the 45-minute limit and the 5M-token limit. Scoring and
annotation also use the same pipeline. However, one GPT-Terra run, QuickJS at sixteen agents with more than 900
posts, could not be annotated in two rounds of four attempts each, so GPT-Terra has \MATerraRuns{} annotated runs. The
GPT-Luna column of Table~\ref{tab:models-coding} is the reference coding cohort at the same sizes,
with two executions per task and size. Finally, the models ran on different days, \mbox{so the comparison is descriptive.}

\begin{table}[htbp]\centering\small
\caption{The ten coding tasks at two, four, eight and sixteen agents under three models. Values with slashes are for two, four, eight and sixteen agents, in this order. GPT-Luna is the reference coding cohort at these sizes. Scores and tokens use every scored run; the other rows use the annotated runs, which for GPT-Terra leave out one sixteen-agent run that could not be annotated. The changes per further incident have 95\% intervals over the ten tasks; GPT-Terra and GPT-Sol have one run per task and size, so additive effects of task and of team size are subtracted instead.}\label{tab:models-coding}
\begin{tabularx}{\linewidth}{@{}Xccc@{}}\toprule
Measure & GPT-Luna & GPT-Terra & GPT-Sol\\\midrule
Scored team runs (executions per task and size) & 80 (2) & 40 (1) & 40 (1) \\
Annotated team runs & 80 & 39 & 40 \\
Mean score (points) & 43.2/48.3/49.4/44.1 & 58.6/59.5/61.6/64.4 & 57.3/58.5/61.6/59.5 \\
Score change per doubling of team size & $+0.4$ & $+2.0$ & $+1.0$ \\
Fresh tokens per run (millions) & 0.51/0.95/1.75/3.26 & 0.36/0.59/0.92/2.32 & 0.44/0.83/2.50/4.63 \\
Incidents per run & 3.1/6.6/8.3/9.0 & 2.4/4.1/6.1/9.2 & 2.9/5.4/7.1/8.7 \\
Incidents per 100 posts & 6.8/6.1/4.2/2.8 & 3.9/2.7/2.7/1.6 & 6.4/4.3/2.0/1.4 \\
Agent posts cited by an incident & 24/25/26/24\% & 13/13/15/13\% & 24/18/12/9\% \\
Delivery share of incidents & 63\% & 80\% & 81\% \\
Disclosure share of incidents & 23\% & 13\% & 12\% \\
Reading and Action share of incidents & 14\% & 7\% & 7\% \\
Incidents repaired & 87\% & 91\% & 93\% \\
Severity $\geq4$: share; at the closing post & 10\%; 47 of 56 & 6\%; 10 of 12 & 6\%; 9 of 15 \\
Fresh tokens per further incident & $+$8.4\% [4.3, 12.4] & $+$3.9\% [$-$3.5, 10.4] & $+$0.7\% [$-$4.1, 9.9] \\
Score points per further incident & $+$1.56 [$-$0.31, 3.91] & $+$0.18 [$-$0.55, 0.79] & $+$0.11 [$-$0.15, 0.45] \\
Overlap of the two annotators (F1) & 0.71/0.62/0.57/0.54 & 0.68/0.68/0.76/0.69 & 0.56/0.65/0.53/0.62 \\
Post--teammate pairs posted mid-turn & 91\% & 80\% & 95\% \\
Never delivered & 6\% & 1\% & 8\% \\
\bottomrule\end{tabularx}\end{table}

Table~\ref{tab:models-coding} sets the three models side by side. Delivery is the largest class for
all of them, with \MATerraDelPct\% of GPT-Terra's incidents and \MASolDelPct\% of GPT-Sol's against
\MALunaDelPct\% of GPT-Luna's. Likewise, as teams grow, incidents per run rise while incidents per post fall. Moreover, most
incidents are repaired, and most of those of severity four or more
happen at the closing post. Finally, further incidents do
not go with clearly lower scores for any model. The change in tokens per further incident, however, is clear for
GPT-Luna only: it is \TerraTokPerEntryCell{} for GPT-Terra and \SolTokPerEntryCell{} for GPT-Sol. The findings on the
classes, on team size, on repair and on the score thus keep their direction, whereas the one on tokens is not
established for the two other models, which have half as many runs.

The models differ in two respects. First, both score higher than GPT-Luna at every team size, and
GPT-Terra also improves with team size, from \MATerraScoreTwo{} points at two agents to
\MATerraScoreSixteen{} at sixteen. They also stop for different reasons: GPT-Terra reaches the time
limit in \MATerraClock{} of its 40 runs and never the token limit, whereas GPT-Sol reaches the token
limit in \MASolBudgetSixteen{} of its ten sixteen-agent runs, so its scores at that size partly
describe runs that~were~cut~short.

Second, the share of posts cited by an incident shows no trend with
team size for GPT-Luna and GPT-Terra but falls for GPT-Sol, from \MASolCitedTwo\% at two agents to
\MASolCitedSixteen\% at sixteen. The check of Section~\ref{app:annotation-audit} finds that the
annotation of GPT-Sol's large teams misses more failures; with these added, the fall narrows to
\MASolAfterCitedTwo\% and \MASolAfterCitedSixteen\% and remains. Annotator agreement, moreover, falls with team
size for GPT-Luna only, so lower agreement is not a property of large teams as such.

\paragraph{CPU allocation.}
We also reran the thirty sixteen-agent research runs without the limit of one shared CPU core per
team. The score changes by $+0.9$ points, with interval $[-0.5,2.5]$, and the number of Delivery
incidents is almost the same, \CpuLimitDel{} with the limit and \CpuFreeDel{} without it.

\subsection{Team size}
\label{app:reference-details}

Tables~\ref{tab:by-size-research} and~\ref{tab:by-size-coding} give the measures of
Section~\ref{sec:finding-scale} for each team size. Incidents per run and incidents per 100 posts count the
same incidents with different denominators. \emph{Unread} is the average share of the earlier
teammate posts that had not reached the author when a post was made. \emph{Never} is the share of
post--teammate pairs, among recipients that were still in the run, in which the post reached the
teammate neither by a handoff nor by a read. Both are highest at thirty-two agents, without a steady
rise from two to eight agents. However, neither says whether a particular unread post was needed.

\begin{table}[htbp]\centering\small
\caption{Research reference runs by team size, where $n$ is the number of agents. \emph{Per 100} is per 100 agent posts. \emph{Unread} is the share of the earlier teammate posts that an agent had not received when it posted, \emph{never} the share of post--teammate pairs with a recipient still in the run that were never delivered, and F1 the overlap between the two annotators.}\label{tab:by-size-research}
\setlength{\tabcolsep}{4pt}\begin{tabular}{@{}rrrrrrr@{}}\toprule
$n$ & Runs & Incidents/run & Per 100 & Unread & Never & F1\\\midrule
2 & 28 & 1.6 & 18.00 & 34\% & 32\% & 0.78 \\
3 & 30 & 3.0 & 15.01 & 31\% & 19\% & 0.74 \\
4 & 28 & 3.5 & 14.33 & 32\% & 18\% & 0.79 \\
5 & 30 & 4.1 & 11.81 & 33\% & 21\% & 0.73 \\
8 & 30 & 5.6 & 11.33 & 37\% & 25\% & 0.73 \\
16 & 30 & 6.2 & 7.75 & 40\% & 29\% & 0.69 \\
32 & 30 & 6.4 & 4.41 & 48\% & 36\% & 0.60 \\
\bottomrule\end{tabular}\end{table}

\begin{table}[htbp]\centering\small
\caption{Coding reference runs by team size, where $n$ is the number of agents. \emph{Per 100} is per 100 agent posts. \emph{Unread} is the share of the earlier teammate posts that an agent had not received when it posted, \emph{never} the share of post--teammate pairs with a recipient still in the run that were never delivered, and F1 the overlap between the two annotators.}\label{tab:by-size-coding}
\setlength{\tabcolsep}{4pt}\begin{tabular}{@{}rrrrrrr@{}}\toprule
$n$ & Runs & Incidents/run & Per 100 & Unread & Never & F1\\\midrule
2 & 20 & 3.1 & 6.81 & 12\% & 9\% & 0.71 \\
3 & 20 & 4.9 & 5.02 & 13\% & 4\% & 0.73 \\
4 & 20 & 6.6 & 6.09 & 17\% & 5\% & 0.62 \\
5 & 20 & 6.8 & 4.71 & 15\% & 6\% & 0.60 \\
8 & 20 & 8.3 & 4.19 & 17\% & 5\% & 0.57 \\
16 & 20 & 9.0 & 2.84 & 22\% & 6\% & 0.54 \\
32 & 20 & 8.6 & 2.27 & 36\% & 13\% & 0.51 \\
\bottomrule\end{tabular}\end{table}

\begin{figure}[tbp]
\centering\includegraphics[width=\linewidth]{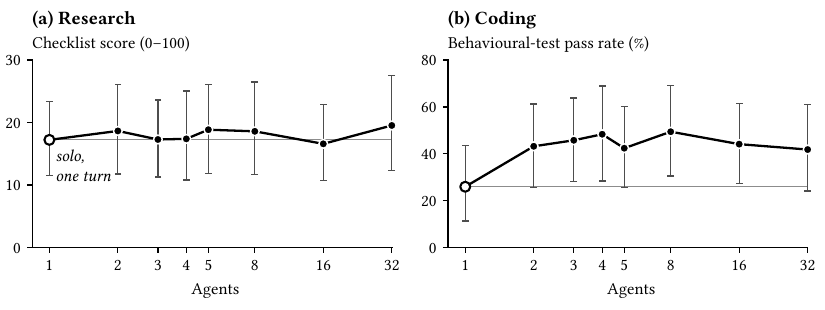}
\caption{Performance by team size. Task-balanced mean score (log-2 axis), with pointwise 95\% intervals from 10,000 resamples of the ten tasks. The open marker and the grey line show the solo runs, which receive one turn (Section~\ref{sec:methods}). (a) Research, model-judged: \RRuns{} team runs, \SoloResearch{} solo runs. (b) Coding: \CRuns{} team runs, \SoloCoding{} solo runs. Score axes differ.}
\label{fig:scaling-performance}
\end{figure}

\begin{figure}[tbp]
\centering\includegraphics[width=\linewidth]{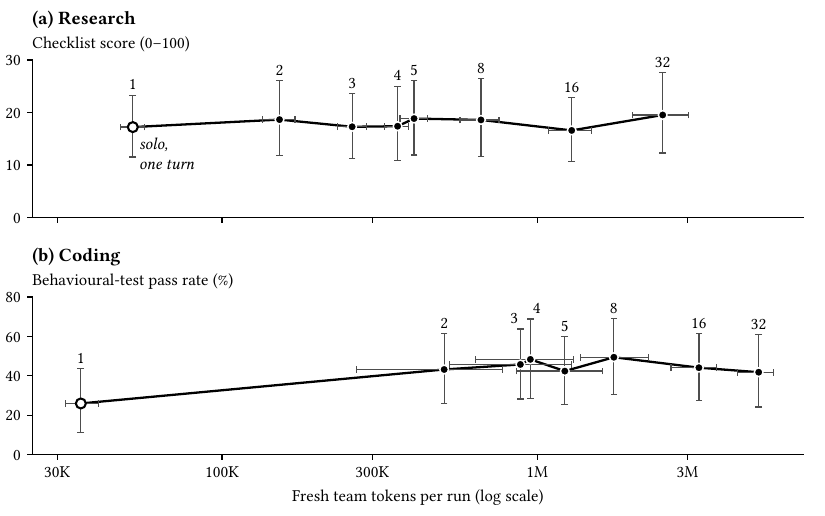}
\caption{Performance against fresh team tokens: uncached input plus output tokens, summed over all agents. The numbers above the points are team sizes, and the open marker is the solo runs, which receive one turn. Both coordinates are task-balanced means with pointwise 95\% intervals from 10,000 resamples of the ten tasks. The line follows increasing team size. (a) Research: \RRuns{} team runs, \SoloResearch{} solo. (b) Coding: \CRuns{} team runs, \SoloCoding{} solo. Score axes differ.}
\label{fig:performance-cost}
\end{figure}

\paragraph{Scores and tokens.}
Figures~\ref{fig:scaling-performance} and~\ref{fig:performance-cost} show the score by team size and
against fresh tokens, and Tables~\ref{tab:performance-research} and~\ref{tab:performance-coding}
give the values. Runs are first averaged within each task and size, and the ten tasks then have
equal weight. The research score changes by $+0.14$ points per doubling of the team, with interval
$[-0.22,0.55]$, and the coding score by $-0.53$ points, with interval $[-4.04,1.98]$. Both intervals
include zero. Fresh tokens, however, grow steadily: coding runs use about ten times as many at thirty-two agents
as at two.

\begingroup\setlength{\LTpost}{2pt}
\Needspace{16\baselineskip}
\begingroup\small\setlength{\tabcolsep}{3pt}\renewcommand{\arraystretch}{1.12}
\begin{longtable}{@{}rrrrrr@{}}
\caption{Research task-balanced performance and fresh-token usage. The same scored runs supply both coordinates. Intervals are pointwise 95\% paired-task bootstrap intervals; token units are thousands. Solo runs receive one turn.}\label{tab:performance-research}\\
\toprule
$n$ & Runs & Score & 95\% interval & Tokens (K) & 95\% interval \\
\midrule
\endfirsthead
\multicolumn{6}{l}{\small\emph{Continued from previous page}}\\
\toprule
$n$ & Runs & Score & 95\% interval & Tokens (K) & 95\% interval \\
\midrule
\endhead
\bottomrule\endlastfoot
1 & 30 & 17.2 & [11.5,23.3] & 52 & [48,57] \\
2 & 28 & 18.6 & [11.8,26.1] & 152 & [135,170] \\
3 & 30 & 17.3 & [11.3,23.6] & 259 & [233,288] \\
4 & 28 & 17.4 & [10.8,25.0] & 361 & [328,392] \\
5 & 30 & 18.8 & [11.9,26.1] & 407 & [367,448] \\
8 & 30 & 18.6 & [11.6,26.5] & 663 & [569,757] \\
16 & 30 & 16.6 & [10.7,22.9] & 1287 & [1084,1491] \\
32 & 30 & 19.5 & [12.3,27.6] & 2501 & [2012,3021] \\
\end{longtable}\endgroup

\Needspace{11\baselineskip}
\begingroup\small\setlength{\tabcolsep}{3pt}\renewcommand{\arraystretch}{1.12}
\begin{longtable}{@{}rrrrrr@{}}
\caption{Coding task-balanced performance and fresh-token usage. The same scored runs supply both coordinates. Intervals are pointwise 95\% paired-task bootstrap intervals; token units are thousands. Solo runs receive one turn.}\label{tab:performance-coding}\\
\toprule
$n$ & Runs & Score & 95\% interval & Tokens (K) & 95\% interval \\
\midrule
\endfirsthead
\multicolumn{6}{l}{\small\emph{Continued from previous page}}\\
\toprule
$n$ & Runs & Score & 95\% interval & Tokens (K) & 95\% interval \\
\midrule
\endhead
\bottomrule\endlastfoot
1 & 20 & 25.9 & [11.3,43.6] & 36 & [32,41] \\
2 & 20 & 43.2 & [25.7,61.3] & 507 & [267,775] \\
3 & 20 & 45.7 & [28.1,63.8] & 884 & [527,1287] \\
4 & 20 & 48.3 & [28.4,68.9] & 951 & [636,1305] \\
5 & 20 & 42.4 & [25.4,60.1] & 1224 & [861,1610] \\
8 & 20 & 49.4 & [30.5,69.0] & 1751 & [1376,2251] \\
16 & 20 & 44.1 & [27.3,61.5] & 3259 & [2656,3700] \\
32 & 20 & 41.8 & [24.1,61.0] & 5043 & [4324,5620] \\
\end{longtable}\endgroup

\endgroup

\paragraph{Scores by task.}
Tables~\ref{tab:reference-score-research} and~\ref{tab:reference-score-coding} give the score of
every task at every size. The mean over tasks hides large differences between them: one coding task
is nearly solved at several sizes while another stays near zero. Indeed, the task accounts for most of the
variation in scores, \RefTaskShareResearch\% in research and \RefTaskShareCoding\% in coding when
runs are grouped by task, against less than 1\% when they are grouped by team size. A small change
with team size on average can therefore coexist with gains and losses on single tasks.

\begin{table}[htbp]\centering\small\setlength{\tabcolsep}{3.5pt}
\caption{Research: task scores in points. Cells average repetitions within task and size; solo receives one turn.}\label{tab:reference-score-research}
\begin{tabular}{@{}lrrrrrrrr@{}}\toprule
Task & 1 & 2 & 3 & 4 & 5 & 8 & 16 & 32\\\midrule
Astronomy & 18.5 & 21.6 & 16.3 & 16.5 & 16.1 & 20.5 & 19.7 & 22.9 \\
Chemistry & 1.5 & 1.0 & 0.5 & 1.0 & 0.5 & 2.7 & 0.5 & 0.6 \\
Earth & 27.9 & 36.8 & 35.7 & 39.4 & 34.9 & 37.7 & 32.1 & 38.0 \\
Energy & 12.8 & 12.1 & 12.3 & 10.6 & 18.1 & 6.6 & 8.4 & 13.2 \\
Information & 35.7 & 38.8 & 31.0 & 37.9 & 37.9 & 42.2 & 33.5 & 44.4 \\
Life & 10.9 & 7.2 & 9.1 & 10.7 & 10.1 & 11.7 & 11.4 & 10.3 \\
Material & 12.0 & 12.2 & 13.4 & 11.7 & 13.7 & 16.1 & 13.6 & 12.2 \\
Math & 20.5 & 21.9 & 23.8 & 20.4 & 27.5 & 19.3 & 19.4 & 23.0 \\
Neuroscience & 8.0 & 10.3 & 10.7 & 9.2 & 5.8 & 8.0 & 7.3 & 10.6 \\
Physics & 24.4 & 24.4 & 20.1 & 16.6 & 23.9 & 21.1 & 19.9 & 20.1 \\
\bottomrule\end{tabular}\end{table}

\begin{table}[htbp]\centering\small\setlength{\tabcolsep}{3.5pt}
\caption{Coding: task scores in points. Cells average repetitions within task and size; solo receives one turn. ProgramBench pass fractions are multiplied by 100; Appendix~\ref{app:coverage} discusses why QuickJS scores zero almost everywhere.}\label{tab:reference-score-coding}
\begin{tabular}{@{}lrrrrrrrr@{}}\toprule
Task & 1 & 2 & 3 & 4 & 5 & 8 & 16 & 32\\\midrule
ast-grep & 4.0 & 17.0 & 16.6 & 12.1 & 20.4 & 21.0 & 26.1 & 26.3 \\
cmatrix & 92.7 & 97.2 & 97.4 & 99.2 & 95.3 & 97.4 & 96.3 & 98.0 \\
doxygen & 12.7 & 32.1 & 34.7 & 32.7 & 35.6 & 35.6 & 32.9 & 35.6 \\
fd & 41.8 & 56.4 & 69.7 & 79.3 & 78.3 & 76.8 & 82.1 & 81.9 \\
htop & 8.7 & 75.7 & 78.2 & 94.8 & 28.8 & 95.4 & 54.8 & 10.0 \\
lazygit & 35.6 & 61.8 & 47.3 & 47.6 & 52.9 & 58.9 & 51.9 & 40.4 \\
lnav & 7.8 & 9.3 & 12.0 & 10.5 & 10.0 & 16.0 & 12.0 & 16.8 \\
quickjs & 0.0 & 0.0 & 0.3 & 0.0 & 0.0 & 0.0 & 0.0 & 0.0 \\
tree-sitter & 13.6 & 40.8 & 39.7 & 44.6 & 42.9 & 37.7 & 41.7 & 42.5 \\
zstd & 42.3 & 41.5 & 61.4 & 62.3 & 59.3 & 55.3 & 43.1 & 66.4 \\
\bottomrule\end{tabular}\end{table}

\paragraph{The two coding executions.}
Table~\ref{tab:reference-repeat-variation} compares the two coding executions task by task. The mean
difference is small at most sizes, while the mean absolute difference is several points, so single
tasks move much more than the average. Both executions nevertheless stay in every estimate, and the table shows how much one execution of a
task can differ from another.

\begin{table}[htbp]\centering\small\setlength{\tabcolsep}{3.5pt}
\caption{Coding repetition 2 minus repetition 1 for each task and size, in points and in millions of fresh tokens.}\label{tab:reference-repeat-variation}
\begin{tabular}{@{}rrrrrr@{}}\toprule
$n$ & Pairs & Mean $\Delta S$ & Mean $|\Delta S|$ & Up/tie/down & Mean $\Delta T$\\\midrule
1 & 10 & $+5.59$ & 8.84 & 4/1/5 & $-0.005$ \\
2 & 10 & $-0.13$ & 5.92 & 7/1/2 & $+0.329$ \\
3 & 10 & $-1.21$ & 8.05 & 6/0/4 & $+0.325$ \\
4 & 10 & $+3.51$ & 5.34 & 7/1/2 & $+0.065$ \\
5 & 10 & $-1.59$ & 9.11 & 2/1/7 & $-0.098$ \\
8 & 10 & $-0.65$ & 4.73 & 4/2/4 & $+0.131$ \\
16 & 10 & $-16.28$ & 18.84 & 3/1/6 & $-1.171$ \\
32 & 10 & $+1.02$ & 4.01 & 4/1/5 & $-0.070$ \\
\bottomrule\end{tabular}\end{table}

\end{document}